\documentclass[11pt]{article}
\pdfoutput=1
\usepackage{jheppub}
\usepackage[usenames,dvipsnames,table]{xcolor}
\usepackage{graphicx,amsmath,amssymb,multirow,array,bm,booktabs}
\usepackage[mathscr]{eucal}
\usepackage[numbers,sort&compress]{natbib}
\usepackage{tikz}
\usetikzlibrary{arrows.meta, calc, decorations.pathreplacing}
\usepackage[breakable]{tcolorbox}
\usepackage{mathtools}
\usepackage{enumerate}

\definecolor{figO}{HTML}{BD511C}
\definecolor{figT}{HTML}{03836F}
\definecolor{figB}{HTML}{2D62B5}
\definecolor{figG}{HTML}{798187}
\colorlet{figfloor}{black!6}
\colorlet{figshade}{black!14}
\tikzset{
	figaxis/.style={-{Stealth[length=3.9pt,width=3.1pt]},figG,line width=.45pt},
	figaux/.style={figG,line width=.42pt},
	figpt/.style={circle,fill=black,inner sep=0pt,minimum size=3.6pt},
	figcorner/.style={circle,fill=black!55,inner sep=0pt,minimum size=3.2pt},
	figdot/.style={circle,fill=figO,inner sep=0pt,minimum size=3.4pt},
	figsample/.style={circle,inner sep=0pt,draw=white,fill=figO!85!black,
		minimum size=4.3pt,line width=.35pt},
	figlab/.style={font=\scriptsize,text=black},
	figlabg/.style={font=\scriptsize,text=black!73},
	figimag/.style={dash pattern=on 3pt off 2pt},
	figflow/.style={-{Stealth[length=3.6pt,width=3pt]}},
}
\newcommand{\figpaneltext}[2]{{\small\textbf{(#1)}\if\relax\detokenize{#2}\relax\else\enspace#2\fi}}
\newcommand{\figpanel}[2]{\par\vspace{4pt}\figpaneltext{#1}{#2}}

\makeatletter
\def\@fpheader{\phantom{Prepared for submission to JHEP}}
\makeatother

\newif\ifboard \boardtrue

\DeclareMathOperator{\dx}{d\!}                   %upright d for differential
\newcommand{\dxn}[1][2]{\ensuremath{\mathrm{d}^{#1}}}%This means that the command has an optional argument whose default value is 2.
\renewcommand{\Re}{\ensuremath{\operatorname{Re}}}%\ensuremath{} allows you to use the command in text mode
\renewcommand{\Im}{\ensuremath{\operatorname{Im}}}

\DeclarePairedDelimiter{\absv}{\lvert}{\rvert}    %they make life sooo much easier. Add them to your TeX editor's
\DeclarePairedDelimiter{\sets}{\lbrace}{\rbrace}  %prediction list and boom. Productivity +100!
\DeclarePairedDelimiter{\pts}{(}{)}              %On a more serious note, this macro defines two commands:- starred
\DeclarePairedDelimiter{\avg}{\langle}{\rangle}  %and unstarred(default) versions where the starred versions provide
\DeclarePairedDelimiter{\ketv}{\lvert}{\rangle}   %version the default. But I am sure it is doable. #updaye: I found out that
\DeclarePairedDelimiter{\sq}{\lbrack}{\rbrack}   %fixes the size as per your liking

\DeclarePairedDelimiterX\Sets[1]\{\}{
	
	#1
}
\DeclarePairedDelimiterX{\inner}[2]{\langle}{\rangle}{%For inner products where the separator is the pipe(|)
	#1\,\delimsize\vert\,\mathopen{}#2
}
\DeclarePairedDelimiterX{\innerx}[2]{\langle}{\rangle}{%For inner products where the separator is the pipe(|)
	#1\,,\,#2
}
\DeclarePairedDelimiterX{\braketv}[3]{\langle}{\rangle}{%For braket notation inner products when an operator is involved
	#1\delimsize\vert\mathopen{}#2\delimsize\vert\mathopen{}#3
}                                                 

\newcommand{\bbZ}{\ensuremath{\mathbb{Z}}}

\newcommand{\bbR}{\ensuremath{\mathbb{R}}}

\newcommand{\pd}[2]{\ensuremath{\frac{\partial #1}{\partial #2}}}

\allowdisplaybreaks[4] %this command allows multi-line equations to break automatically

\usepackage{cleveref}
\crefname{figure}{figure}{figures}

\usepackage{placeins}
\newtcolorbox{resultframe}{unbreakable,colback=white,colframe=black!55,boxrule=0.45pt,arc=0pt,left=6pt,right=6pt,top=3pt,bottom=4pt}

\AddToHook{cmd/appendix/before}{\crefalias{section}{appendix}\crefalias{subsection}{appendix}}

\title{Emergent Spacetime from Bilocal Fields beyond the Vacuum}

\author[a]{Vatsal Garg,}
\author[a,b]{Euihun Joung,}
\author[c]{Kyung-Sun Lee,}
\author[d]{Nohhyun Myung}
\author[a,b,e]{and Junggi Yoon}

\affiliation[a]{Department of Physics, College of Science, Kyung Hee University,\\ 26 Kyungheedae-ro, Dongdaemun-gu, Seoul 02447, Republic of Korea}
\affiliation[b]{Research Institute for Basic Sciences, Kyung Hee University,\\ 26 Kyungheedae-ro, Dongdaemun-gu, Seoul 02447, Republic of Korea}
\affiliation[c]{School of Physics, Korea Institute for Advanced Study,\\ 85 Hoegiro, Dongdaemun-gu, Seoul 02455, Republic of Korea}
\affiliation[d]{Institute for Theoretical and Mathematical Physics,
Lomonosov Moscow State University,\\ Leninskie Gory, GSP-1, Moscow, 119991, Russia}
\affiliation[e]{International Research Institute for Quantum Materials, Kyung Hee University,\\ 26 Kyungheedae-ro, Dongdaemun-gu, Seoul 02447, Republic of Korea}

\emailAdd{vatsal\_garg@khu.ac.kr}
\emailAdd{euihun.joung@khu.ac.kr}
\emailAdd{kyungsun.cogito.lee@gmail.com}
\emailAdd{nokhen.men@math.msu.ru}
\emailAdd{junggi.yoon@khu.ac.kr}

\abstract{
In bilocal holography the higher-spin dual of a large-$N$ vector model is reconstructed from the boundary theory by a change of variables from the bilocal collective field to bulk fields. For a two-dimensional boundary it carries a bilocal wave packet at two points to a bulk wave packet at one point, and so locates the reconstructed field in AdS$_3$. It is fixed by the conformal group and not by the state, so it can be carried beyond the vacuum, to other geometries and to excited states. We write it in global AdS$_3$, conical defects, BTZ black holes and patches of dS$_3$, in the coordinates and momenta of each geometry. For a bilocal whose image has zero spin it takes the same form in every chart of AdS$_3$, with the image given by the null vectors of the two points weighted by their masses. Such a bilocal goes to the geodesic that ends on its two points, which gives the entanglement entropy on the circle, around a defect and at finite temperature. The horizon of the black hole and the worldline of a defect emerge as images of bilocals at the fixed points of the identification, and a pair with one point on each boundary goes to the geodesic through the Einstein--Rosen bridge. For the state created by a local operator, we find in closed form the equal-time bilocal that carries its six conformal charges. Its image is the infalling particle of the momentum/complexity correspondence, and for a scalar operator on the line it follows the maximum of the exact bulk wavefunction. On the line, on the circle and at finite temperature, the proper radial momentum of the particle is a difference of two corner energies of the bilocal measured at the particle, and the rate of the spread complexity is exactly $-2\hat\alpha$ times this momentum, with $\hat\alpha$ the hopping scale of the Lanczos coefficients. The complexity itself is the size of the bilocal, with each endpoint weighted by its energy.
}

\begin{document}
\maketitle

%%%%%%%%%%%%%%%%%%%%%%%%%%%%%%%%%%%%%%%%%%%%%%%%%%%%%%%%%%%
\section{Introduction}
\label{sec:intro}
%%%%%%%%%%%%%%%%%%%%%%%%%%%%%%%%%%%%%%%%%%%%%%%%%%%%%%%%%%%

The bulk dual of a large-$N$ vector model can be constructed from the boundary theory. The singlet sector of the model is described by the bilocal collective field, whose action has $N$ as an overall factor, so that $\frac1N$ is the coupling of the collective theory~\cite{Jevicki:1979mb,Das:2003vw}. Bilocal holography rewrites this collective theory as a theory of higher-spin fields on anti-de Sitter space by a change of variables from the bilocal field to bulk fields~\cite{Das:2003vw,deMelloKoch:2010wdf,deMelloKoch:2012vc,Das:2012dt,deMelloKoch:2014mos,deMelloKoch:2014vnt,Jevicki:2015sla,Jevicki:2015pza,deMelloKoch:2018ivk,Aharony:2020omh,deMelloKoch:2021cni,deMelloKoch:2023ngh,deMelloKoch:2024juz,deMelloKoch:2024nfj,deMelloKoch:2026csf}. The fields of the bulk, their action and their interactions are obtained in this way from the boundary theory, and the $\frac1N$ expansion of the collective theory is the expansion of the bulk theory about the $\operatorname{AdS}$ background.

To read the reconstructed theory as a theory in spacetime, one has to know where in the bulk the field built from a given bilocal is located. For a two-dimensional boundary we answered this question in the companion paper~\cite{PaperI}. In position space the change of variables defines an integral transform whose semiclassical canonical map matches the boundary conformal generators with the bulk isometry generators. A wave packet of the bilocal field concentrated near two boundary points, with given momenta, is carried to a wave packet of the bulk field concentrated near one bulk point, with a given momentum and spin. The relation between the two is a canonical transformation, the bilocal map, obtained by matching the conformal generators of the bilocal with those of a spinning particle in $\operatorname{AdS}_3$. For bilocals of free constituents the matching has two kinds of solutions. Under the on-shell map a pair of opposite chiralities goes to a null ray of a bulk scalar, and under the higher-spin map a pair of the same chirality goes to a chiral field of higher spin on the boundary. For the off-shell bilocal field the matching gives the covariant map, under which a bilocal whose image has zero spin goes to a point of the geodesic that ends on its two points, at a position set by a rapidity of the boundary momenta. The entanglement entropy of an interval, the holographic cutoff and the entanglement wedge are then expressed in terms of bilocals. For a single scalar family the map of fields is known exactly, and for the state created by a local operator the image of the bilocal with the same conformal charges lies at the maximum of the exact bulk wavefunction.

Those results were obtained on the Poincar\'e patch of $\operatorname{AdS}_3$ and on the planar patch of $\operatorname{dS}_3$, which correspond to the vacuum on the line. Two questions were left open, and they are the subject of this paper. The first is whether the same map reconstructs the bulk in geometries with a horizon or a defect. The second is whether the map can be applied to a definite state of the boundary theory, and not only to a wave packet prepared for the purpose. Both answers rest on one property of the map. It is built from the conformal generators alone and does not depend on the state.

Global $\operatorname{AdS}_3$, the conical defects and the BTZ black hole~\cite{Banados:1992wn,Banados:1992gq} are locally $\operatorname{AdS}_3$. They are obtained from the Poincar\'e patch by a change of coordinates, which on the boundary is a conformal map, and for the defect and the compact black hole by an identification. Under a change of boundary conformal frame, the bilocal transforms as a product of two primaries, and the canonical map is transported by the corresponding boundary and bulk cotangent lifts. In \cref{sec:otherbackgrounds} we obtain in this way the on-shell map and the covariant map in each of these backgrounds, written in its own coordinates and momenta. For a bilocal whose image has zero spin the covariant map takes the same form in every chart. The image is the sum of the null vectors of the two boundary points weighted by the masses of their momenta, and its momentum is the difference of the null vectors of the other two corners of the diamond weighted by the corner masses. In all of these backgrounds such a bilocal goes to the geodesic that ends on its two points, and the regulated length of that geodesic gives the entanglement entropy and the timelike entanglement entropy~\cite{Doi:2022iyj,Doi:2023zaf} of an interval on the circle, around a defect and at finite temperature. The new features come from the identifications. A bilocal on a quotient has several lifts to the covering space, one for each winding, and their images are the winding geodesics. The horizon of the black hole and the worldline of the defect are themselves images of bilocals, placed at the fixed points of the identification. A pair with one point on each boundary of the two-sided black hole~\cite{Maldacena:2001kr} goes to the geodesic through the Einstein--Rosen bridge~\cite{Hartman:2013qma}, and the image of a one-sided bilocal continues smoothly across the horizon, because the Poincar\'e coordinates in which the map is written are regular there. In \cref{sec:dS} the same transport gives the images in global $\operatorname{dS}_3$, in the static patch and in Schwarzschild--de Sitter space~\cite{Deser:1983nh}, where the deficit angle enters the imaginary part of the pseudo entropy and the length of the horizon.

Bilocal fields at finite temperature have been studied before. The thermofield double of the vector model and the bulk fields built from its bilocals were considered in~\cite{Jevicki:2015sla,Jevicki:2021ddf}, and the thermofield realization of higher-spin gravity on Rindler $\operatorname{AdS}$ in~\cite{Jevicki:2015pza}. In three-dimensional higher-spin gravity conical defects and black holes are solutions of the Chern--Simons theory~\cite{Castro:2011iw,Gutperle:2011kf}, and the geodesics of a conical defect were organized in kinematic space in~\cite{Cresswell:2017mbk}. The maps of this paper are written in all four coordinates of the bilocal and for every sign of its momenta, directly in Lorentzian signature, so that a bilocal with given momenta goes to a definite point of the black hole or defect geometry. The construction uses the conformal group and not the dynamics of the collective theory. For the planar black hole the thermal state on the line is conformal to the vacuum, so the collective background is carried along with the map. For the compact black hole it is not, and a bilocal theory whose thermal saddle is the BTZ black hole is required, which a free model is not expected to provide.

The second part of the paper applies the map to a state. A primary operator $O$ of dimension $\Delta$, smeared over a scale $\epsilon$, acts on the vacuum on the line, on the vacuum on the circle or on the thermofield double. When $O$ is a singlet bilinear, the resulting state contains one quantum of the bilocal field at leading order in $\frac1N$. In holographic theories this local quench is described by a particle that falls into the bulk~\cite{Nozaki:2013wia}. The relation between the momentum of an infalling particle and complexity~\cite{Susskind:2018tei} is precise for the spread complexity~\cite{Balasubramanian:2022tpr}, the mean position of the state on its Krylov chain~\cite{Parker:2018yvk}. The rate of the spread complexity is the proper radial momentum of the particle divided by $\epsilon$~\cite{Caputa:2024sux}, and the complexity plus $\Delta$ is the energy of the particle measured by a bulk observer~\cite{Li:2025fqz}. In these works the particle is introduced on the bulk side, as a probe in the dual geometry. Here it is the image of a bilocal. The state is an $SL(2,\bbR)$ coherent state~\cite{Caputa:2021sib} whose six conformal charges are known exactly, and we find in closed form the equal-time bilocal that carries them. Its image under the covariant map is the infalling particle, with its position, its energy and its momentum. For a scalar operator on the line the image is more than a representative of the charges. At every time it sits at the maximum of the exact bulk wavefunction of the family of $O$, and its momentum is the local momentum of the wave, for every $\Delta$.

The bilocal description adds three results to the known relations (\cref{sec:spreadcomplexity}). The proper radial momentum of the particle is the difference of the energies of the two corner momenta of the bilocal, measured at the particle. Once the energy of the particle is matched to that of the state, the rate of the complexity is the proper momentum times twice the hopping scale $\hat\alpha$ of the Lanczos coefficients, $\dot C_K = -2\hat\alpha P_\rho$, without approximation on the line, on the circle and at finite temperature, and the relation of~\cite{Caputa:2024sux} is its limit of small $\epsilon$. Finally the complexity is the size of the bilocal with each endpoint weighted by its energy, which for a scalar operator on the line is the growth of the squared size of the bilocal in units of the smearing scale. The three forms of the complexity, as a distance between charges, as a Killing energy in the bulk and as a size on the boundary, are one generator of the conformal group evaluated in three realizations, and the map is what identifies them.

As in the companion paper~\cite{PaperI}, a particle in this paper stands for a localized wave packet of the bulk field, and each statement about images is a statement about where the bulk field built from bilocals is concentrated. The transform of the full bilocal field is defined on a chart of momentum space. Where the momentum support of a state lies outside every chart, as for the quench state of free fermions, the image is that of the classical bilocal with the charges of the state, and the comparison with the exact wavefunction of a scalar family shows what this representative captures.

\Cref{sec:bilocalmaps} collects the results of the companion paper~\cite{PaperI} that are used below, so that the paper can be read independently. \Cref{sec:otherbackgrounds} transports the maps to global $\operatorname{AdS}_3$, to conical defects and to the BTZ black hole, and \cref{sec:dS} to other patches of $\operatorname{dS}_3$. The geometries, their coordinates and the equations that give the maps in each of them are listed in \cref{tab:maps}. \Cref{sec:spreadcomplexity} applies the map to the local quench and its spread complexity. \Cref{sec:discussion} discusses what is kinematical in these results and what requires the dynamics of the collective theory. \Cref{app:worldline} constructs the worldline of the charges of a spinning bilocal and shows that the isometries act on it geometrically, \cref{app:spinningquench} extends the quench to operators with spin, and \cref{app:quenchdetails} gives the derivations left out of \cref{sec:spreadcomplexity}.

%%%%%%%%%%%%%%%%%%%%%%%%%%%%%%%%%%%%%%%%%%%%%%%%%%%%%%%%%%%
\section{Bilocal fields and their images}
\label{sec:bilocalmaps}
%%%%%%%%%%%%%%%%%%%%%%%%%%%%%%%%%%%%%%%%%%%%%%%%%%%%%%%%%%%
This section collects the results of the companion paper~\cite{PaperI} on $\operatorname{AdS}_3$ that are used in the rest of the paper, in the notation of that paper, where the derivations can be found. Those on $\operatorname{dS}_3$ are recalled in \cref{subsec:dSconv}.

The central object is the bilocal map, which appears in three forms. At the level of fields it is the integral transform \cref{eq:mapkernel}, which builds the bulk field of all spins from the bilocal field and thereby reconstructs the bulk theory. In momentum space it is a map from the four momenta of the two points to the three bulk momenta and an angle conjugate to the spin. For wave packets it is a canonical transformation \cref{eq:canonicalmap} from the phase space of the bilocal to that of a spinning particle in the bulk, which tells where the reconstructed field is concentrated. The rest of the paper works with the third form, and \cref{subsec:transport} shows that the first one is carried along with it to the other backgrounds.

\subsection{Map of fields}\label{sec:bilocalbulk}
We consider $N$ free fields $\phi_i(x)$, with $i = 1,\ldots, N$, in two dimensions and restrict to the singlet sector of $O(N)$. The singlets are functions of the bilocal field
\begin{equation}
	\Phi(x_1, x_2) = \frac1N\sum_{i=1}^N \phi_i(x_1)\phi_i(x_2)\,,
\end{equation}
whose collective action has $N$ as an overall factor~\cite{Jevicki:1979mb,Das:2003vw}. With $\Phi_0$ the saddle point, which is the two-point function of $\phi$, we write
\begin{equation}
	\Phi = \Phi_0 + \frac{1}{\sqrt N}\eta\,.
\end{equation}
At leading order in $\frac1N$ the fluctuation $\eta(x_1,x_2)$ is a free field, and its vertices are of order $N^{1-\frac n2}$ for $n\geq 3$. It is a function of two spacetime points $u_1$ and $u_2$, with lightcone coordinates $u^\pm = t\pm x$, and its Fourier transform $\tilde\eta(k)$ depends on the four momenta $k = (k_{1\,+}, k_{2\,+}, k_{1\,-}, k_{2\,-})$. For fermions the construction is analogous.

The bulk fields are the higher-spin fields on $\operatorname{AdS}_3$. Once their constraints are solved, the polarization of a field is described by a single angle $\theta$, and the fields of all spins are collected into one generating function,
\begin{equation}
	H(x^\pm, z, \theta) = \sum_{s\in\mathbb Z} e^{-is\theta}H_s(x^\pm, z)\,,
\end{equation}
where $x^\pm = T\pm X$ and $z$ are Poincar\'e coordinates, with time $T$, boundary coordinate $X$ and radial coordinate $z$. Like the bilocal field, $H$ depends on four variables. In~\cite{deMelloKoch:2018ivk} the bulk field is obtained from the bilocal field by a change of variables in momentum space, in which the bulk momenta $p_\pm$, $p_z$ and the angle $\theta$ are functions of the boundary momenta alone. In position space the change of variables is an integral transform,
\begin{equation}
	\begin{gathered}
		H(x^\pm, z, \theta) = \int_{\mathcal U}\dxn[4]k\; \delta_{2\pi}(\theta- \theta(k)) e^{-i\sq*{p_+(k)x^+ + p_-(k)x^- + p_z(k)z}}\tilde\eta(k)\,,\\
		\tilde{\eta}(k) = \int \dxn[4]u\; e^{ik\cdot u} \eta(u_1, u_2)\,,
	\end{gathered}\label{eq:mapkernel}
\end{equation}
where $k\cdot u = \sum_{a=1}^2 (k_{a\,+}u^+_a + k_{a\,-}u^-_a)$ and $\delta_{2\pi}$ is the delta function on the circle. The integral runs over a region $\mathcal U$ of real momenta on which the momentum-space map is real, regular and one to one. We call such a region a regular chart. The functions $p_\pm(k)$, $p_z(k)$ and $\theta(k)$ are fixed by the conformal group, up to the freedom described in \cref{subsec:onshellAdS}. The change of variables matches the classical conformal generators of the bilocal with the bulk isometry generators including spin. As discussed in~\cite{PaperI}, this classical matching does not establish an exact operator intertwiner for the full bilocal field. The transformation \cref{eq:mapkernel} is motivated by the Clebsch--Gordan decomposition of the tensor product of the two constituent representations, whose irreducible components are labelled by the weights $(h,\bar h)$ and correspond to bulk fields of dimension $h+\bar h$ and spin $h-\bar h$~\cite{deMelloKoch:2014vnt,deMelloKoch:2023ngh,deMelloKoch:2024juz,deMelloKoch:2026csf}.

Consider a configuration of the bilocal field that is a wave packet, concentrated near a pair of points $(u_1,u_2)$ with its Fourier transform concentrated near the momenta $(k_1,k_2)$. The integral \cref{eq:mapkernel} is then dominated by the stationary point of its phase. The conditions of stationary phase complete the momentum-space map to a canonical transformation from the phase space of the bilocal to that of a spinning particle in $\operatorname{AdS}_3$,
\begin{equation}
	(u^\pm_a, k_{a\,\pm})\;\longmapsto\;(x^\pm, z, \theta\,;\, p_\pm, p_z, p_\theta)\,,\label{eq:canonicalmap}
\end{equation}
where $p_\theta$, the momentum conjugate to $\theta$, is the spin. A bilocal wave packet at $(u,k)$ produces a bulk wave packet at the image point, with the image momentum and spin. We call the bulk point the image of the bilocal and speak of a particle, which stands for the localized wave packet of the bulk field. The semiclassical limit used here is not the large-$N$ limit. At leading order in $\frac1N$ the transform \cref{eq:mapkernel} is a linear map between free fields, and the localization of a wave packet is controlled by the weights that it carries.

At leading order in $\frac 1N$, a singlet bilinear $O$ acting on the vacuum creates one quantum of $\eta$, with wavefunction
\begin{equation}
	\Psi(x_1, x_2) = \braketv{0}{\eta(x_1,x_2)O}{0}\,.\label{eq:singlequantum}
\end{equation}
Two regimes should be distinguished. If $\Psi$ is concentrated in phase space, the classical image describes it directly. Otherwise what remains meaningful classically is the set of expectation values of the six conformal generators in the state. These define a point of a coadjoint orbit of $SL(2,\mathbb R)\times SL(2,\mathbb R)$, equivalently a timelike geodesic in the bulk, and a classical bilocal with the same six charges is a representative of the state and not a picture of its wavefunction. The local quench of \cref{sec:spreadcomplexity} is of the second kind.

\subsection{Phase spaces and conventions}\label{subsec:signs}
A bilocal configuration is a pair of points $u_a = (u^+_a, u^-_a)$, with $a = 1,2$, of two-dimensional Minkowski space, with momenta $k_{a\,\pm}$ and brackets $\sets{u^\pm_a, k_{b\,\pm}} = \delta_{ab}$. We write
\begin{equation}
	\Delta^\pm \equiv u^\pm_2 - u^\pm_1\,.
\end{equation}
Momenta are defined with the sign for which energies are positive, so that a wave of positive frequency is $e^{-ik\cdot u}$. The energy carried by a boundary point is $E = k_+ + k_-$, and its momentum in the direction of increasing $x$ is $k_- - k_+$. The conformal generators of a bilocal are
\begin{equation}
	L_n = \sum_{a} k_{a\,+}\pts*{u_a^+}^{n+1},\qquad \bar L_n = \sum_{a} k_{a\,-}\pts*{u_a^-}^{n+1},\quad n = -1,0,1\,. \label{eq:bilocalconformalgen}
\end{equation}
They obey $\sets{L_m, L_n} = (m-n)L_{m+n}$, and a generator $\mathcal G$ acts on a function $f$ by $\delta f = \sets{f, \mathcal G}$.

The bulk is the Poincar\'e patch of $\operatorname{AdS}_3$, with unit radius, times the circle of the spin angle. Its coordinates are $\pts{x^+, x^-, z, \theta}$ with momenta $\pts{p_+, p_-, p_z, p_\theta}$, and
\begin{equation}
	\dx s^2 = \frac{\dx z^2 - \dx x^+\dx x^-}{z^2} = \frac{-\dx T^2 + \dx X^2 + \dx z^2}{z^2}\,.\label{eq:AdSmetric}
\end{equation}
The energy of the bulk particle is $p_+ + p_-$ and its momentum into the bulk is $-p_z$. The embedding coordinates, with signature $(-,-,+,+)$ and $X\cdot X = -1$, are
\begin{equation}
	(X^{-1}, X^0, X^1, X^2) = \frac{1}{2z}\pts*{1+ z^2 - x^+x^-, x^+ + x^-, x^+ - x^-, 1 - z^2 + x^+x^-}\,.\label{eq:PoincareAdS3embedding}
\end{equation}
The maps also produce points with $z<0$. By \cref{eq:PoincareAdS3embedding} the point $(x^\pm,-z)$ is the antipodal point $-X$ of the embedding space, which lies outside the Poincar\'e patch, and we call it the partner of $(x^\pm, z)$. The generators of the spinning particle are
\begin{equation}
	L_{-1} = p_+, \qquad L_0 = p_+x^+ + \frac12 zp_z, \qquad L_1 = p_+\pts{x^+}^2 + x^+zp_z + z^2 p_- + \frac{p^2_\theta + 2Wzp_\theta}{4p_+}\,,\label{eq:bulkconformalgen}
\end{equation}
where
\begin{equation}
	W^2 \equiv 4p_+p_- - p^2_z\,,\label{eq:Wdef}
\end{equation}
and $\bar L_n$ follow from $+\leftrightarrow -$ and $W\to -W$. The sign of $W$ is part of the map. The quadratic Casimirs $C_2 = L_{-1}L_1 - L_0^2$ and $\bar C_2 = \bar L_{-1}\bar L_1 - \bar L_0^2$ take the values $h^2$ and $\bar h^2$, with the weights
\begin{equation}
	h = \frac12\pts*{Wz + p_\theta},\qquad \bar h = \frac12\pts*{Wz - p_\theta}\,.\label{eq:bulkweights}
\end{equation}
Matching them with the values on the bilocal gives
\begin{equation}
	h^2 = k_{1\,+}k_{2\,+}\pts*{\Delta^+}^2,\qquad \bar h^2 = k_{1\,-}k_{2\,-}\pts*{\Delta^-}^2\,.\label{eq:casimireigenvalues}
\end{equation}
The product $Wz = h+\bar h$ is the mass of the classical particle, equal to the dimension, and $p_\theta = h-\bar h$ is its spin.

The maps are written in terms of roots of the individual momenta,
\begin{equation}
	\alpha = \sqrt{k_{1\,+}},\qquad \beta = \sqrt{k_{2\,+}},\qquad\gamma = \sqrt{k_{1\,-}},\qquad\delta = \sqrt{k_{2\,-}}\,.\label{eq:bdymomentaroots}
\end{equation}
For a negative momentum we take $\sqrt k = i\sqrt{\absv k}$, and we refer to this choice as the principal roots. A root of a product of momenta always stands for the product of their roots. A sign sector is written as the signs of $(k_{1\,+}, k_{1\,-}, k_{2\,+}, k_{2\,-})$ in this order. The sector $(++++)$, in which each constituent has positive energy and all roots are real, is called the physical sector, and unless stated otherwise we work in it. A bilocal that a given map sends to $p_\theta = 0$ is called scalar for that map. The word refers to the spin of its bulk image and not to its constituents. The set of such bilocals is the scalar slice of the map, and the bulk position of a scalar bilocal is its scalar image.

\subsection{Diamond, geodesics and rapidities}\label{subsec:geometry}
\begin{figure}[htbp]
	\centering
	\begin{minipage}[b]{.44\textwidth}\centering
		\begin{tikzpicture}[scale=1.45]
			\draw[figaxis] (-1.55,0)--(1.6,0) node[right,figlab]{$x$};
			\draw[figaxis] (0,-1.45)--(0,1.55) node[above,figlab]{$t$};
			\fill[figshade] (-1,0)--(0,1)--(1,0)--(0,-1)--cycle;
			\draw[black!60] (-1,0)--(0,1)--(1,0)--(0,-1)--cycle;
			\draw[figG,dashed] (0,-1)--(0,1);
			\draw[very thick] (-1,0)--(1,0);
			\node[figpt] at (-1,0) {}; \node[figlab,below left] at (-1,0) {$u_1$};
			\node[figpt] at (1,0) {};  \node[figlab,below right] at (1,0) {$u_2$};
			\node[figcorner] at (0,1) {};  \node[figlab,above right] at (0,1) {$P$};
			\node[figcorner] at (0,-1) {}; \node[figlab,below right] at (0,-1) {$Q$};
			\draw[figaxis] (1.05,-1.25)--(1.4,-.9) node[right,figlab]{$u^+$};
			\draw[figaxis] (1.05,-1.25)--(.7,-.9) node[left,figlab]{$u^-$};
		\end{tikzpicture}
		\figpanel{a}{spacelike pair}
	\end{minipage}\hspace{.04\textwidth}%
	\begin{minipage}[b]{.44\textwidth}\centering
		\begin{tikzpicture}[scale=1.45]
			\draw[figaxis] (-1.55,0)--(1.6,0) node[right,figlab]{$x$};
			\draw[figaxis] (0,-1.45)--(0,1.55) node[above,figlab]{$t$};
			\fill[figshade] (-1,0)--(0,1)--(1,0)--(0,-1)--cycle;
			\draw[black!60] (-1,0)--(0,1)--(1,0)--(0,-1)--cycle;
			\draw[figG,dashed] (-1,0)--(1,0);
			\draw[very thick] (0,-1)--(0,1);
			\node[figpt] at (0,-1) {}; \node[figlab,below right] at (0,-1) {$u_1$};
			\node[figpt] at (0,1) {};  \node[figlab,above right] at (0,1) {$u_2$};
			\node[figcorner] at (1,0) {};  \node[figlab,below right] at (1,0) {$P$};
			\node[figcorner] at (-1,0) {}; \node[figlab,below left] at (-1,0) {$Q$};
			\draw[figaxis] (1.05,-1.25)--(1.4,-.9) node[right,figlab]{$u^+$};
			\draw[figaxis] (1.05,-1.25)--(.7,-.9) node[left,figlab]{$u^-$};
		\end{tikzpicture}
		\figpanel{b}{timelike pair}
	\end{minipage}
	\caption{The two points $u_1,u_2$ of a bilocal and the other two corners $P$, $Q$ of their causal diamond, \cref{eq:corners}. Each corner takes one lightcone coordinate from each point. (a) For an equal-time pair $P$ and $Q$ are the future and the past tips, respectively. (b) For a pair at equal position they are the two spatial corners. The thick diagonal joins the points of the bilocal and the dashed one the corners. The geodesic $\Gamma(u_1,u_2)$ ends at the endpoints of the thick diagonal and $\Gamma(P,Q)$ at those of the dashed one, \cref{eq:Gammageodesic}. The figure is taken from the companion paper~\cite{PaperI}.}
	\label{fig:diamond}
\end{figure}
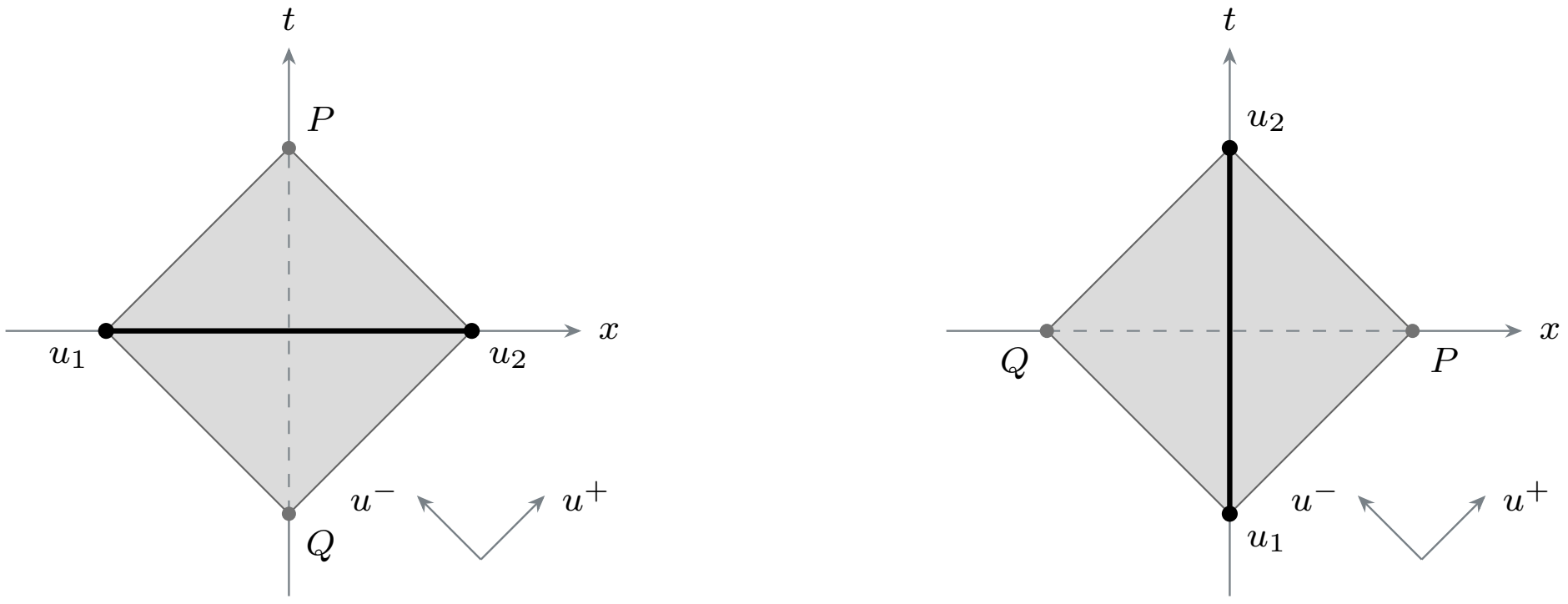

The points $u_1$ and $u_2$ are two corners of a causal diamond of the boundary. The other two corners are
\begin{equation}
	P \equiv (u^+_2, u^-_1), \qquad Q \equiv (u^+_1, u^-_2)\,.\label{eq:corners}
\end{equation}
Two configurations are used throughout, the equal-time pair $u_{1,2} = (t, x_c\mp R)$ and the pair at equal position $u_{1,2} = (t_c\mp R, x)$, where a point is written by its time and its position. For the first, $P$ and $Q$ are the future and the past tip of the diamond, and for the second they are its spatial corners (\cref{fig:diamond}). In the embedding coordinates a boundary point $a$ is represented by the null vector
\begin{equation}
	U_a = \frac12\pts*{1 - a^+a^-, a^+ + a^-, a^+ - a^-, 1 + a^+a^-}\,,\qquad X\cdot U_a = -\frac{z^2 - (x^+ - a^+)(x^- - a^-)}{2z}\,.\label{eq:nullvec}
\end{equation}
For two boundary points $a$ and $b$ the null-intersection geodesic is
\begin{equation}
	G(a,b) \equiv \sets*{X : X\cdot U_a = 0 = X\cdot U_b} = \sets*{z^2 = (x^+ - a^+)(x^- - a^-) = (x^+ - b^+)(x^- - b^-)}\,.\label{eq:nullgeodesic}
\end{equation}
It is the section of the hyperboloid by a plane through the origin of the embedding space and therefore a geodesic, complex in general. The points $u_1, u_2$ are null separated from $P$ and $Q$, so $G(P,Q)$ is the geodesic anchored at $u_1$ and $u_2$, and $G(u_1,u_2)$ is the one anchored at $P$ and $Q$. Writing $\Gamma(a,b)$ for the geodesic that ends at the boundary points $a$ and $b$,
\begin{equation}
	\Gamma(u_1, u_2) = G(P,Q),\qquad \Gamma(P, Q) = G(u_1, u_2)\,.\label{eq:Gammageodesic}
\end{equation}

The length of a geodesic is regulated by cutting it off at $z=\epsilon$ near each endpoint, where $\epsilon$ is the short-distance cutoff of the boundary theory. For the geodesic anchored at $a$ and $b$,
\begin{equation}
	\mathcal L_{ab} = \log\frac{d^2_{ab}}{\epsilon^2} + \mathcal O\pts*{\frac{\epsilon^2}{\absv{d^2_{ab}}}}\,,\qquad d^2_{ab} = -(a^+ - b^+)(a^- - b^-)\,,\label{eq:regulatedGeodesicLength}
\end{equation}
and the associated entropy is
\begin{equation}
	S = \frac{\mathcal L}{4G} = \frac{c}{6}\mathcal L,\qquad c\equiv \frac{3}{2G}\,,\label{eq:entropyfromlengthAdS}
\end{equation}
with $G$ the three-dimensional Newton constant. For the equal-time pair this is the entanglement entropy of the interval between the two points~\cite{Ryu:2006bv}, and for the pair at equal position it is the timelike entanglement entropy~\cite{Doi:2022iyj,Doi:2023zaf},
\begin{equation}
	S_{\rm EE} = \frac c3\log\frac{2R}{\epsilon}\,,\qquad S_{\rm TEE} = \frac{c}{3}\log\frac{2R}{\epsilon} \pm \frac{i\pi c}{6}\,.\label{eq:SEESTEE}
\end{equation}
For an interval $A$ on a time slice with endpoints $u_1$ and $u_2$, the domain of dependence $D(A)$ is the diamond with tips $P$ and $Q$, the Ryu--Takayanagi (RT) geodesic is $\Gamma(u_1,u_2)$, and the entanglement wedge is bounded by the future lightcone of $Q$ and the past lightcone of $P$, which meet along the RT geodesic. For a single interval in the vacuum it coincides with the causal wedge, whose edge is the causal information surface~\cite{Hubeny:2012wa}.

The momentum components conjugate to the lightcone coordinates of the corner $Q = (u^+_1, u^-_2)$ are $k_{1\,+}$ and $k_{2\,-}$, and those of $P$ are $k_{2\,+}$ and $k_{1\,-}$. We call
\begin{equation}
	K_{P} = \pts{k_{2\,+}, k_{1\,-}}, \qquad K_{Q} = (k_{1\,+}, k_{2\,-})\,,\label{eq:cornermomenta}
\end{equation}
the corner momenta. They are the momenta of the two points after the exchange
\begin{equation}
	\sigma: \pts{u^-_1, k_{1\,-}} \leftrightarrow \pts{u^-_2, k_{2\,-}}\,,\label{eq:diagexchange}
\end{equation}
which commutes with the conformal generators and exchanges the two diagonals of the diamond. A two-vector $K = (K_+, K_-)$ is timelike if $K_+K_->0$ and spacelike if $K_+K_-<0$. For timelike $K$ we define the mass, the energy, the rapidity and the Lorentz factor,
\begin{equation}
	m_K\equiv 2\sqrt{\absv{K_+K_-}}\,,\qquad E_K\equiv \absv*{K_+ + K_-}\,,\qquad y_K \equiv \frac12\log\frac{K_+}{K_-}\,,\qquad \Gamma_K = \cosh y_K = \frac{E_K}{m_K}\,,\label{eq:energyfrommomentum}
\end{equation}
and we write $m_P$, $E_P$, $y_P$ and $m_Q$, $E_Q$, $y_Q$ for those of the two corners. We also use
\begin{equation}
	e^{y} \equiv \frac\delta\alpha,\qquad \sigma_{\rm mod} \equiv \frac12\log\frac{E_Q}{E_P}\,.\label{eq:cornerrapidityQ}
\end{equation}
For timelike $K_Q$ the corner rapidity $y$ is real and equal to $-y_Q$. Both $y$ and $\sigma_{\rm mod}$ are defined in a given boundary frame.

The conformal transformations that fix $u_1$ and $u_2$ also fix $P$ and $Q$. They form a two-parameter abelian group, the stabilizer of the pair. An element is a M\"obius map of $u^+$ with fixed points $u^+_1$ and $u^+_2$, at which its derivatives are $e^{\lambda}$ and $e^{-\lambda}$, together with a M\"obius map of $u^-$ with fixed points $u^-_1$ and $u^-_2$ and derivatives $e^{\mu}$ and $e^{-\mu}$. Two of its one-parameter subgroups are
\begin{equation}
	\begin{aligned}
		\lambda = \mu&:\quad y \to y + \lambda;\qquad m_P, m_Q\;\;\text{invariant},\\
		\lambda = -\mu&:\quad y\;\;\text{invariant};\qquad m_P \to e^\lambda m_P,\quad m_Q \to e^{-\lambda}m_Q \,.
	\end{aligned}\label{eq:1psubgroups}
\end{equation}
The first acts on the corner momenta as a boost and translates the scalar image along $\Gamma(u_1,u_2)$. The second is, for an equal-time pair, the modular flow of the interval, the flow generated by the logarithm of its reduced density matrix. It leaves every point of $\Gamma(u_1,u_2)$ fixed, and $\sigma_{\rm mod}$ is the coordinate on which it acts by translation.

\subsection{The on-shell maps and the covariant map}\label{subsec:onshellAdS}
The maps are constructed by requiring that they carry the six generators \cref{eq:bilocalconformalgen} of the bilocal to the six generators \cref{eq:bulkconformalgen} of the spinning particle. The generators of a bilocal of free constituents differ from those of an off-shell bilocal, and the matching gives a different map in each case.

A free massless constituent in two dimensions is chiral. It is a left-mover (L) with $k_-=0$ or a right-mover (R) with $k_+=0$, and the on-shell bilocals are of the types (L,L), (R,R), (L,R) and (R,L). At a given time an on-shell bilocal has the phase space of two massless particles, which has two dimensions fewer than that of a spinning particle in the bulk, so the matching of the generators removes one pair of bulk variables. It has two kinds of solutions. For the types (L,R) and (R,L) the weights \cref{eq:casimireigenvalues} vanish and the spin pair $(\theta, p_\theta)$ drops out. For the types (L,L) and (R,R), which generate the conserved higher-spin currents, the radial pair $(z, p_z)$ drops out instead.

\begin{resultframe}
For a bilocal of type (L,R), with $k_{1\,-} = k_{2\,+} = 0$ and $k_{1\,+}k_{2\,-}>0$, the \emph{on-shell map} $\mathsf M_{\rm on}$ sends $(u^+_1, k_{1\,+};\, u^-_2, k_{2\,-})$ to a massless scalar,
\begin{equation}
	\begin{gathered}
		p_+=k_{1\,+},\qquad p_-=k_{2\,-},\qquad p_z=-2\sqrt{k_{1\,+}k_{2\,-}},\qquad p_\theta = 0\,,\\
		x^+ = u^+_1 + \sqrt{\frac{k_{2\,-}}{k_{1\,+}}}\;\zeta,\qquad x^-=u^-_2 + \sqrt{\frac{k_{1\,+}}{k_{2\,-}}}\;\zeta,\qquad z=\zeta\,,
	\end{gathered}
	\label{eq:onshellAdS}
\end{equation}
where $\zeta$ is free. The image is the null ray that leaves the corner $Q = (u^+_1, u^-_2)$ into the bulk. For the type (R,L), with $k_{1\,+} = k_{2\,-} = 0$, the same matching, on the branch $p_z > 0$ for positive momenta, gives
\begin{equation}
	\begin{gathered}
		p_+=k_{2\,+},\qquad p_-=k_{1\,-},\qquad p_z=2\sqrt{k_{2\,+}k_{1\,-}},\qquad p_\theta = 0\,,\\
		x^+ = u^+_2 - \sqrt{\frac{k_{1\,-}}{k_{2\,+}}}\;\zeta,\qquad x^-=u^-_1 - \sqrt{\frac{k_{2\,+}}{k_{1\,-}}}\;\zeta,\qquad z=\zeta\,,
	\end{gathered}
\end{equation}
the null ray that arrives at the corner $P = (u^+_2, u^-_1)$.
\end{resultframe}
\begin{resultframe}
For a bilocal of type (L,L), with $k_{1\,-} = k_{2\,-} = 0$, the \emph{higher-spin map} $\mathsf M_{\rm hs}$ sends $(u^+_1, k_{1\,+};\, u^+_2, k_{2\,+})$ to a chiral field on the boundary, with no radial coordinate,
\begin{equation}
	\begin{gathered}
		p_+ = k_{1\,+} + k_{2\,+},\qquad x^+ = \frac{k_{1\,+}u^+_1 + k_{2\,+}u^+_2}{k_{1\,+} + k_{2\,+}}\,,\\
		p_\theta = \pts*{u^+_2 - u^+_1}\sqrt{k_{1\,+}k_{2\,+}},\qquad \theta = -2\tan^{-1}\sqrt{\frac{k_{2\,+}}{k_{1\,+}}}\,.
	\end{gathered}\label{eq:higherspinmap}
\end{equation}
Its spin $p_\theta$ is the weight $h$ of the pair. For the type (R,R) the same map in the minus sector, up to a constant in $\theta$, with $p_\theta = \pts*{u^-_2 - u^-_1}\sqrt{k_{1\,-}k_{2\,-}}$ and $\theta = 2\tan^{-1}\sqrt{\frac{k_{1\,-}}{k_{2\,-}}}$, gives a chiral field of spin $-\bar h$.
\end{resultframe}

For an off-shell bilocal the four momenta are independent, and the matching gives a map with a radial coordinate and a spin.
\begin{resultframe}
The \emph{covariant map} $\mathsf M$ sends a bilocal with points $u_1, u_2$ and momenta $k_{a\,\pm}$ to a spinning particle in $\operatorname{AdS}_3$. In momentum space,
\begin{subequations}\label{eq:mapR}
\begin{equation}
	\begin{gathered}
		p_\pm = k_{1\,\pm} + k_{2\,\pm}\,,\qquad p_z = 2\pts*{\sqrt{k_{2\,+}k_{1\,-}} - \sqrt{k_{1\,+}k_{2\,-}}}\,,\\
		\theta = \tan^{-1}\sqrt{\frac{k_{1\,-}}{k_{2\,-}}} - \tan^{-1}\sqrt{\frac{k_{2\,+}}{k_{1\,+}}}\,,
	\end{gathered}\label{eq:mapRmom}
\end{equation}
and the position and the spin are
\begin{equation}
	\begin{gathered}
		z = \frac{\Delta^+\sqrt{k_{1\,+}k_{2\,+}} - \Delta^-\sqrt{k_{1\,-}k_{2\,-}}}{W}\,,\qquad x^\pm = \frac{k_{1\,\pm}u^\pm_1 + k_{2\,\pm}u^\pm_2 - \frac12 zp_z}{p_\pm}\,,\\
		p_\theta = \Delta^+\sqrt{k_{1\,+}k_{2\,+}} + \Delta^-\sqrt{k_{1\,-}k_{2\,-}}\,,
	\end{gathered}\label{eq:mapRpos}
\end{equation}
\end{subequations}
with $\Delta^\pm = u^\pm_2 - u^\pm_1$ and $W = 2\pts*{\sqrt{k_{1\,+}k_{1\,-}} + \sqrt{k_{2\,+}k_{2\,-}}}$. A square root of a product (or a quotient) of momenta stands for the product (or the quotient) of the roots \cref{eq:bdymomentaroots}. When the four momenta have a common sign every quantity is real. At $p_\theta = 0$ the image lies on the geodesic $\Gamma(u_1, u_2)$ that ends on the two points, at the proper position $\bar y$ of \cref{eq:generalpair}, and for an equal-time pair this geodesic is the RT geodesic.
\end{resultframe}

The higher-spin map has no image in the interior, as expected in a three-dimensional bulk, where the higher-spin gauge fields do not propagate~\cite{PaperI}. Its image has no radial coordinate in any of the backgrounds of this paper, and below we use only the on-shell map and the covariant map. Choosing a slice of the ray \cref{eq:onshellAdS} gives a point. With $x_1 = u^+_1 - t$ and $x_2 = t - u^-_2$ the positions of the left-mover and of the right-mover at the time $t$, the equal-time gauge $T=t$ gives
\begin{equation}
	X = \frac{k_{1\,+}x_1 + k_{2\,-}x_2}{k_{1\,+} + k_{2\,-}},\qquad z = \frac{(x_2 - x_1)\alpha\delta}{k_{1\,+} + k_{2\,-}}\,,\label{eq:equaltimegaugeAdS}
\end{equation}
which has the form of the canonical maps of~\cite{deMelloKoch:2010wdf, deMelloKoch:2014vnt}. For the equal-time pair this is the RT geodesic, parametrized by the rapidity as in \cref{eq:RTrapidity} below. For the pair at equal position the gauge $X=x$ gives
\begin{equation}
	T = t_c + R\coth y,\qquad z = R\operatorname{csch}y\,,\label{eq:equalposgaugeAdS}
\end{equation}
which traces the two real branches
\begin{equation}
	(T-t_c)^2 - z^2 = R^2\label{eq:realTEEimage}
\end{equation}
of the complex geodesic of the pair. The branch from $u_1$ has $z<0$ and is read on the partner sheet $z\to -z$.

For the covariant map in the physical sector, for a spacelike pair labelled so that $\Delta^+ > 0 > \Delta^-$, one has $W>0$ and $z>0$. On a regular chart, where no momentum vanishes and $p_+p_-W\neq 0$, it is canonical and carries the six generators \cref{eq:bilocalconformalgen} to the generators \cref{eq:bulkconformalgen}. The on-shell map $\mathsf M_{\rm on}$ is the limit of $\mathsf M$ for $k_{1\,-}, k_{2\,+}\to 0$. The momentum-space map of~\cite{deMelloKoch:2018ivk} is the exchanged map $\mathsf M_\sigma\equiv\mathsf M\circ\sigma$, the composition of $\mathsf M$ with the exchange \cref{eq:diagexchange}. In terms of the angles
\begin{equation}
	\tan b_+ = \frac{\beta}{\alpha},\qquad \tan b_- = \frac\gamma\delta\,,\qquad \varphi\equiv b_+ + b_-\,,\label{eq:bAngles}
\end{equation}
the momentum part of the map reads
\begin{equation}
	p_z = -2\sqrt{p_+p_-}\cos\varphi,\qquad W = 2\sqrt{p_+p_-}\sin\varphi,\qquad \theta = b_- - b_+\,,\label{eq:angleparametrization}
\end{equation}
and the position is
\begin{equation}
	x^\pm = \mathcal X^\pm - \frac{zp_z}{2p_\pm}\,,\qquad \mathcal X^\pm \equiv \frac{k_{1\,\pm} u^\pm_1 + k_{2\,\pm}u^\pm_2}{p_\pm}\,.\label{eq:chiralcentre}
\end{equation}
The matching of the generators fixes a map only up to the flow of a function $F(h,\bar h)$ of the two weights, which moves the image along the worldline of the particle. Among the four maps named in~\cite{PaperI}, $\mathsf M$ is the one that sends a spacelike pair with positive momenta to a real curve that ends on the two points. A second map with the same anchors, the primed map $\mathsf M'$, is $\mathsf M$ with $\gamma\to-\gamma$. Its scalar image is real for timelike pairs.

\subsection{Scalar images}\label{subsec:mapstructure}
On the scalar slice $p_\theta=0$ and at nonzero depth, the image of the covariant map obeys
\begin{equation}
	(x^+ - u^+_1)(x^- - u^-_2) = (x^+ - u^+_2)(x^- - u^-_1) = z^2\,.\label{eq:nullconditions}
\end{equation}
It is null separated from both corners $P$ and $Q$ and therefore lies on $G(P,Q) = \Gamma(u_1,u_2)$, the geodesic that ends on the pair. Its position on the geodesic is set by the momenta. For a spacelike pair with $\Delta^+ > 0 > \Delta^-$ and positive momenta, the two corner rapidities are $y$ of \cref{eq:cornerrapidityQ} and $y_P$, with $e^{y_P} = \frac\beta\gamma$, and
\begin{equation}
	\bar y = \frac12(y+y_P), \qquad e^{2\bar y} = \frac{\beta\delta}{\alpha\gamma}, \qquad y - y_P = \log\frac{\Delta^+}{-\Delta^-}\,.\label{eq:meanrapidity}
\end{equation}
The image is
\begin{equation}
	x^\pm = \frac12\pts*{u^\pm_1 + u^\pm_2} + \frac12\Delta^\pm\tanh \bar y,\qquad z = R_0\operatorname{sech} \bar y,\qquad R_0 = \frac{1}{2}\sqrt{-\Delta^+\Delta^-}\,,\label{eq:generalpair}
\end{equation}
and $\dx s = \absv{\dx\bar y}$ along the geodesic. The mean corner rapidity $\bar y$ is thus the signed proper distance of the image from the point of maximal depth, which we call the top of the geodesic. For the equal-time pair $y_P = y$, so that $\bar y = y$ and
\begin{equation}
	T=t,\qquad X-x_c=R\tanh y,\qquad z=R\operatorname{sech}y\,.\label{eq:RTrapidity}
\end{equation}
Proper length along the RT geodesic is corner rapidity, and by \cref{eq:entropyfromlengthAdS} a segment of the geodesic carries the entropy $\frac c6$ per unit of rapidity. Since $\cosh y = \Gamma_Q$, the holographic cutoff $z\geq\epsilon$ is equivalent to
\begin{equation}
	\Gamma_Q\leq\frac R\epsilon\,,\label{eq:cutoffs}
\end{equation}
a cutoff on the Lorentz factor of the corner momentum. It constrains only ratios of the momenta and leaves their overall scale free.

In the embedding space the position $X$ and the future-directed unit tangent $V$ of the worldline of the particle are
\begin{equation}
	X = \frac{e^{-\bar y}U_{u_1} + e^{\bar y} U_{u_2}}{\sqrt{-\Delta^+\Delta^-}}, \qquad V = \frac{e^{-\varsigma}U_P - e^{\varsigma}U_Q}{\sqrt{-\Delta^+\Delta^-}}\,,\qquad e^{2\varsigma} = \frac{\alpha\delta}{\beta\gamma} = \frac{m_Q}{m_P}\,.\label{eq:geomformscalar}
\end{equation}
The particle sits at the proper position $\bar y$ on the spacelike geodesic of the pair and crosses it orthogonally, with rapidity $\varsigma$ in the normal plane. For an equal-time pair $\varsigma = \sigma_{\rm mod}$. Its mass is $m = Wz = 2h$.

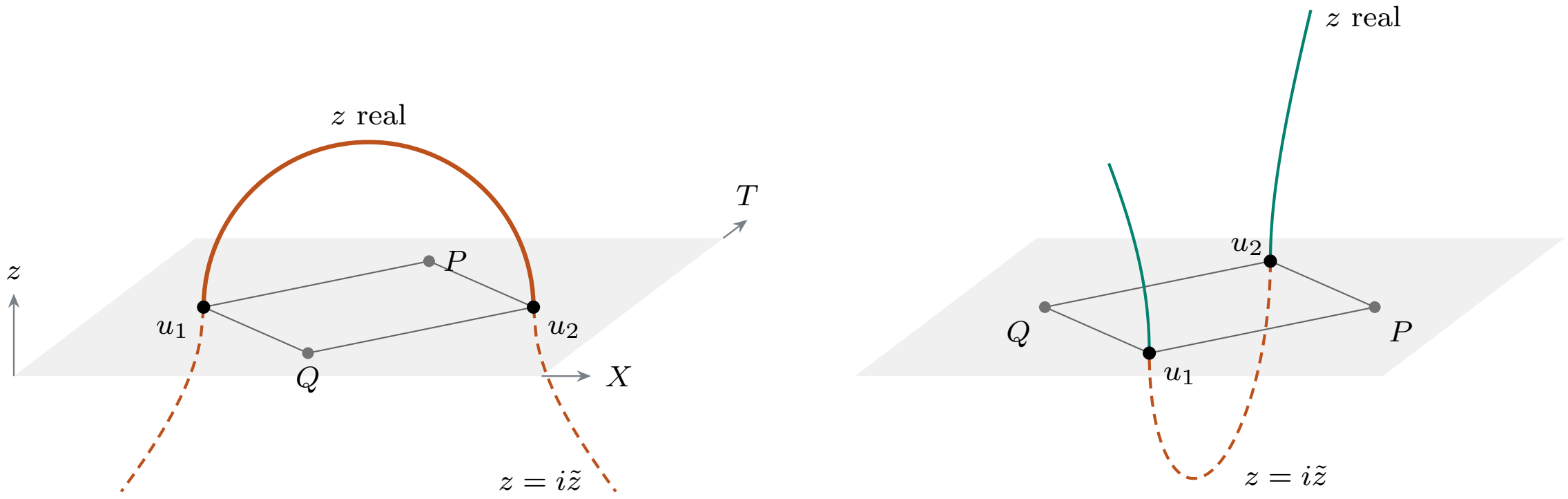
\begin{figure}[htbp]
	\centering
	\begin{minipage}[b]{.49\textwidth}\centering
		\begin{tikzpicture}[x={(1.58cm,0cm)},y={(0.58cm,0.44cm)},z={(0cm,1.58cm)}]
			\fill[figfloor] (-1.6,-1.5,0)--(1.6,-1.5,0)--(1.6,1.5,0)--(-1.6,1.5,0)--cycle;
			\draw[black!60] (-1,0,0)--(0,1,0)--(1,0,0)--(0,-1,0)--cycle;
			\draw[figaxis] (1.6,-1.5,0)--(1.9,-1.5,0) node[right,figlab]{$X$};
			\draw[figaxis] (1.6,1.5,0)--(1.6,1.9,0) node[above,figlab]{$T$};
			\draw[figaxis] (-1.6,-1.5,0)--(-1.6,-1.5,0.5) node[above,figlab]{$z$};
			\draw[very thick,figO] plot[domain=0:180,samples=60] ({cos(\x)},0,{sin(\x)});
			\draw[thick,figO,figimag] plot[domain=1:1.5,samples=30] ({\x},0,{-sqrt(\x*\x-1)});
			\draw[thick,figO,figimag] plot[domain=1:1.5,samples=30] ({-\x},0,{-sqrt(\x*\x-1)});
			\node[figpt] at (-1,0,0) {}; \node[figlab,below left] at (-1,0,0) {$u_1$};
			\node[figpt] at (1,0,0) {};  \node[figlab,below right] at (1,0,0) {$u_2$};
			\node[figcorner] at (0,1,0) {};  \node[figlab,right] at (0,1,0) {$P$};
			\node[figcorner] at (0,-1,0) {}; \node[figlab,below] at (0,-1,0) {$Q$};
			\node[figlab] at (0,0,1.17) {$z$ real};
			\node[figlab,left] at (1.38,0,-1.05) {$z=i\tilde z$};
			\path (0,0,-1.20); % aligns the boundary planes of the two panels
		\end{tikzpicture}
		\figpanel{a}{equal-time pair}
	\end{minipage}\hfill
	\begin{minipage}[b]{.49\textwidth}\centering
		\begin{tikzpicture}[x={(1.58cm,0cm)},y={(0.58cm,0.44cm)},z={(0cm,1.58cm)}]
			\fill[figfloor] (-1.6,-1.5,0)--(1.6,-1.5,0)--(1.6,1.5,0)--(-1.6,1.5,0)--cycle;
			\draw[black!60] (-1,0,0)--(0,1,0)--(1,0,0)--(0,-1,0)--cycle;
			\draw[thick,figO,figimag] plot[domain=0:180,samples=60] (0,{cos(\x)},{-sin(\x)});
			\draw[thick,figT] plot[domain=0:1.1,samples=40] (0,{cosh(\x)},{sinh(\x)});
			\draw[thick,figT] plot[domain=0:1.1,samples=40] (0,{-cosh(\x)},{sinh(\x)});
			\node[figpt] at (0,-1,0) {}; \node[figlab,below right] at (0,-1,0) {$u_1$};
			\node[figpt] at (0,1,0) {};  \node[figlab,above left,inner sep=1.5pt] at (0,1,0) {$u_2$};
			\node[figcorner] at (1,0,0) {};  \node[figlab,below right] at (1,0,0) {$P$};
			\node[figcorner] at (-1,0,0) {}; \node[figlab,below left] at (-1,0,0) {$Q$};
			\node[figlab,right] at (0.12,0,-1.02) {$z=i\tilde z$};
			\node[figlab,right] at (0,1.67,1.3) {$z$ real};
			\path (0,0,-1.20); % aligns the boundary planes of the two panels
		\end{tikzpicture}
		\figpanel{b}{equal-position pair}
	\end{minipage}
	\caption{The images of the equal-time pair and of the pair at equal position for $R=1$, from the companion paper~\cite{PaperI}. The grey plane is the boundary. Real depth is drawn upwards, and a section with imaginary depth, $z=i\tilde z$, is drawn downwards, by $\absv{\tilde z}$, and dashed. (a) For an equal-time pair, \cref{eq:mapRimagesequaltime}, the scalar image of the covariant map is the RT geodesic in the sectors $(++++)$, $(----)$, $(+--+)$ and $(-++-)$ (solid), and its continuation outside the interval in $(++--)$ and $(--++)$ (dashed). (b) For a pair at equal position, \cref{eq:mapRimagesequalposition}, the scalar image of the covariant map is the section that joins $u_1$ and $u_2$, in the sectors $(-+-+)$ and $(+-+-)$ (dashed). The real branches \cref{eq:realTEEimage} of the same complex geodesic (teal) are not scalar images of the covariant map. They are reached by the on-shell map in the gauge \cref{eq:equalposgaugeAdS}, the branch from $u_1$ on the partner sheet $z\to-z$.}
	\label{fig:images}
\end{figure}

When the two points are held fixed and the momenta vary over the sign sectors, the scalar image reaches different real or complex sections of the same complex geodesic (\cref{fig:images}). For the equal-time pair,
\begin{equation}
	\begin{aligned}
		(++++),\;(----),\;(+--+),\;(-++-)&: z\in \mathbb R,\; &T=t,\;\; &(X-x_c)^2 + z^2 = R^2\,,\\
		(++--),\;(--++)&: z\in i\mathbb R,\; &T=t,\;\; &(X-x_c)^2 - \tilde z^2 = R^2\,,
	\end{aligned}\label{eq:mapRimagesequaltime}
\end{equation}
and for the pair at equal position,
\begin{equation}
	(-+-+),\;(+-+-): z\in i\mathbb R,\quad X=x,\quad (T-t_c)^2 + \tilde z^2 = R^2\,,\label{eq:mapRimagesequalposition}
\end{equation}
where $z = i\tilde z$ when $z$ is imaginary. The sectors that are not listed have no scalar image. The first line of \cref{eq:mapRimagesequaltime} is the RT geodesic, whose regulated length gives $S_{\rm EE}$, and the second is its continuation outside the interval. The section \cref{eq:mapRimagesequalposition} joins $u_1$ and $u_2$ at imaginary depth. Continued at both ends to the real branches \cref{eq:realTEEimage}, where the cutoff $z=+\epsilon$ is imposed, its length is $2\operatorname{arcsinh}\frac R\epsilon\pm i\pi$, which gives the whole of $S_{\rm TEE}$ in \cref{eq:SEESTEE}, with the upper sign in the sector $(-+-+)$ when $u_2$ is the later point. The real branches themselves are not scalar images of the covariant map. They are reached by the on-shell map in the gauge \cref{eq:equalposgaugeAdS}, and off shell by $\mathsf M'$.

At nonzero spin the canonical position $(x^\pm,z)$ is moved as a point by the translations, the dilatation and the boost, but not by the special conformal transformations. For a spacelike pair with momenta of a common sign, for which $h\bar h>0$, the equivariant point $X_c = (x^\pm_c, z_c)$ at positive depth,
\begin{equation}
	x^\pm_c = x^\pm \mp \frac{p_z p_\theta}{2Wp_\pm},\qquad z^2_c = z^2 - \frac{p^2_\theta}{W^2} = \frac{4h\bar h}{W^2}\,,\label{eq:Xc}
\end{equation}
is moved by all six generators as a point of $\operatorname{AdS}_3$, and it lies on $G(P,Q)$ at every spin. The covariant datum of a spinning bilocal is the worldline of its charges. For charges with positive $L_{-1}$, $\bar L_{-1}$, $h$ and $\bar h$, define the two points of the upper half plane
\begin{equation}
	\mathsf u_+ = \frac{L_0 + ih}{L_{-1}},\qquad \mathsf u_- = \frac{\bar L_0 + i\bar h}{\bar L_{-1}}\,.\label{eq:chargeroots}
\end{equation}
The worldline of the charges is the null-intersection geodesic \cref{eq:nullgeodesic} of the complex boundary point $(\mathsf u_+, \mathsf u_-^\ast)$ and of its complex conjugate,
\begin{equation}
	\Gamma_J = \sets*{z^2 = (x^+ - \mathsf u_+)(x^- - \mathsf u_-^\ast) = (x^+ - \mathsf u_+^\ast)(x^- - \mathsf u_-)}\,.\label{eq:chargeworldline}
\end{equation}
It is a real timelike geodesic that depends only on the charges and the weights. The point $X_c$ is its crossing with $G(P,Q)$, and at $p_\theta = 0$ $\Gamma_J$ is the worldline of the particle. Under a conformal map of the boundary, with the roots of the momenta continued along the map, the induced isometry carries $\Gamma_J$ and $X_c$ of a bilocal to those of the transformed bilocal (\cref{app:worldline}).

\subsection{Exact map for a scalar family}\label{subsec:scalarfamilyexactmap}
The product of two constituents is a sum over the conformal families that appear in it, so the bilocal field is a sum of terms, one for each family, which are the OPE blocks of~\cite{Czech:2016xec}. For the family of a single scalar primary $O$ of dimension $\Delta$, with $h=\bar h = \frac\Delta2$, the map of fields is known exactly. The bulk dual of the family is a scalar field $\chi_\Delta$ on $\operatorname{AdS}_3$. With
\begin{equation}
    O(u) = \int \dx k_+\dx k_-\; e^{-i(k_+ u^+ + k_- u^-)} \tilde O(k_+, k_-)\,,
\end{equation}
the relation between $O$ and $\chi_\Delta$ is
\begin{equation}
	\chi_\Delta(x^\pm, z) = z\int_{k_+k_->0} \dx k_+\dx k_-\; (k_+ k_-)^{-\frac{\Delta - 1}{2}} J_{\Delta - 1}\pts*{2z\sqrt{k_+k_-}}e^{-i\pts{k_+ x^+ + k_- x^-}}\tilde O(k_+, k_-)\,,\label{eq:scalarfamilymap}
\end{equation}
where $J_{\Delta-1}$ is the Bessel function of the first kind. This is the expansion of a normalizable bulk field in modes~\cite{Hamilton:2006az}, and by Poisson's integral for the Bessel function its kernel is a superposition of the plane waves of \cref{eq:mapkernel}.

Let the family be excited by the operator itself, in the state $\ketv \psi = e^{-\epsilon H}O(x_0)\ketv 0$, where $H$ is the Hamiltonian of the boundary theory, not the bulk field of \cref{eq:mapkernel}, and $\epsilon>0$ is a smearing scale which is not related to the cutoff $\epsilon$ of \cref{eq:regulatedGeodesicLength}. At leading order in $\frac1N$ this state contains one particle of the family, and with a suitable normalization its wavefunction in the bulk is
\begin{equation}
	\braketv{0}{\chi_\Delta(x^\pm, z)}{\psi} = \Gamma(\Delta)\sq*{\frac{z}{z^2 - (x^+ - u^+_0)(x^- - u^-_0)}}^{\Delta}\,,\qquad u^\pm_0 = \pm x_0 + i\epsilon\,,\label{eq:quenchwave}
\end{equation}
the bulk-to-boundary propagator from the complex boundary point $u_0$. At fixed $T$ its magnitude is largest at
\begin{equation}
	X = x_0,\qquad z = \sqrt{T^2 + \epsilon^2}\,,\label{eq:quenchpeak}
\end{equation}
and near this point its phase varies as $e^{-i(ET + p_z z)}$ with
\begin{equation}
	E = \frac{\Delta}{\epsilon},\qquad p_z = -\frac{ET}{\sqrt{T^2 + \epsilon^2}}\,,\label{eq:quenchmomentum}
\end{equation}
for every $\Delta$. At $T=0$ the wavefunction is $\Gamma(\Delta)(2\epsilon)^{-\Delta}\operatorname{sech}^\Delta\varrho$, with $\varrho$ the geodesic distance from the maximum on the slice $T=0$, so for large $\Delta$ the wave packet has the proper width $\Delta^{-\frac12}$ in units of the $\operatorname{AdS}$ radius.

%%%%%%%%%%%%%%%%%%%%%%%%%%%%%%%%%%%%%%%%%%%%%%%%%%%%%%%%%%%
\section{Global AdS\textsubscript{3}, conical defects and BTZ black holes}
\label{sec:otherbackgrounds}
%%%%%%%%%%%%%%%%%%%%%%%%%%%%%%%%%%%%%%%%%%%%%%%%%%%%%%%%%%%
In this section we transport the maps of \cref{sec:bilocalmaps} to global $\operatorname{AdS}_3$, to conical defects and to the BTZ black hole. These geometries are locally $\operatorname{AdS}_3$, and the maps use only the conformal group, so in each of them a bilocal is carried to a bulk wave packet by the same canonical transformation, written in other coordinates. We write the maps in the coordinates and momenta of each geometry, which are listed in \cref{tab:maps}, and find their scalar images. Three features are new. A bilocal on a quotient has one lift to the covering space for each winding, and its images are the winding geodesics. The horizon of the black hole and the worldline of a defect are themselves images of bilocals, placed at the fixed points of the identification that defines the geometry. And the image of a bilocal on one boundary of the black hole continues across the horizon, while a pair with one point on each boundary goes to the geodesic through the Einstein--Rosen bridge.

\begin{table}[t]
	\centering
	\small
	\renewcommand{\arraystretch}{1.25}
	\begin{tabular}{@{}>{\raggedright\arraybackslash}p{0.21\textwidth}>{\raggedright\arraybackslash}p{0.16\textwidth}>{\raggedright\arraybackslash}p{0.25\textwidth}>{\raggedright\arraybackslash}p{0.28\textwidth}@{}}
		\toprule
		geometry & boundary & coordinates & maps\\
		\midrule
		Poincar\'e $\operatorname{AdS}_3$ & line, vacuum & $u^\pm$\,; $x^\pm, z$ & \cref{eq:onshellAdS,eq:higherspinmap,eq:mapR}\\
		global $\operatorname{AdS}_3$ & circle, vacuum & $v^\pm = \tau\pm\phi$\,; $\tau,\rho,\phi$ & \cref{eq:global-RT,eq:global-TEE,eq:globalcovariant}\\
		conical defect & circle & $\tilde t, \vartheta$\,; $\tilde t, \tilde r, \vartheta$ & global maps with windings, \cref{subsec:defect}\\
		planar BTZ & line, thermal & $v^\pm = \tau\pm\xi$\,; $\tau, r, \xi$ & \cref{eq:BTZ-RT,eq:BTZ-TEE,eq:BTZconserved,eq:BTZcovariant}\\
		two-sided, compact BTZ & two lines; circle, thermal & left and right charts & \cref{subsubsec:compact2sided}\\
		planar $\operatorname{dS}_3$ & plane & $w, \bar w$\,; $x, \bar x, \eta$ & \cref{eq:dScommon,eq:mapD,eq:mapDperp}\\
		global $\operatorname{dS}_3$ & sphere & $\hat n$\,; $t, \hat n$ & \cref{eq:dSgreatcircle}\\
		future wedge of a static patch & cylinder & $t, \phi$\,; $t, r, \phi$ & \cref{subsec:staticwedge}\\
		Schwarzschild--de Sitter & cylinder & $\tilde t, \vartheta$\,; $\tilde t, \tilde r, \vartheta$ & \cref{subsec:SdS}\\
		\bottomrule
	\end{tabular}
	\caption{The geometries of this paper. The third column gives the coordinates of the boundary and, after the semicolon, those of the bulk, and the last column the equations or the section that give the maps in these coordinates. The boundary of the $\operatorname{dS}_3$ geometries is future infinity $\mathcal I^+$. All the geometries are locally $\operatorname{AdS}_3$ or $\operatorname{dS}_3$, and the maps are those of the companion paper~\cite{PaperI} written in other coordinates (\cref{subsec:transport}).}
	\label{tab:maps}
\end{table}

\subsection{Transport of maps}\label{subsec:transport}
The maps of \cref{sec:bilocalmaps} are written on the Poincar\'e patch, but they use only the action of $SO(2,2)$ or $SO(1,3)$. They can be transported to any coordinates on which the same group acts, by composing with a change of boundary coordinates and a change of bulk coordinates. On the boundary let each lightcone coordinate be a function of a new one
\begin{equation}
	u^\pm = f_{\pm}(v^\pm)\,,
\end{equation}
with $f'_{\pm} > 0$. Let $\ell_{\pm}$ be the momenta conjugate to $v^\pm$. Demanding 
\begin{equation}
	k_\pm\dx u^\pm = \ell_\pm \dx v^\pm\,,
\end{equation}
gives the cotangent lift
\begin{equation}
	u^\pm_a = f_\pm(v^\pm_a),\qquad k_{a\,\pm} = \frac{\ell_{a\,\pm}}{f'_{\pm}(v^\pm_a)}\,.\label{eq:boundarylift}
\end{equation}
It is canonical and since $f'_{\pm}>0$, the momenta $k_{a\,\pm}$ and $\ell_{a\,\pm}$ share the same signs and the sign sectors of \cref{subsec:mapstructure} carry over unchanged. In the bulk let $\tilde x^\mu$ be the new coordinates with the Poincar\'e coordinates given as functions of these new ones. The cotangent lift,
\begin{equation}
	\tilde p_\mu = p_+\pd{x^+}{\tilde x^\mu} + p_-\pd{x^-}{\tilde x^\mu} + p_z\pd{z}{\tilde x^\mu}\,,\label{eq:bulklift}
\end{equation}
is canonical and the spin variables $(\theta, p_\theta)$ are unchanged. The transport of maps is the composition
\begin{equation}
	(v^\pm_a,\ell_{a\,\pm})\xlongrightarrow{\text{\cref{eq:boundarylift}}} (u^\pm_a, k_{a\,\pm}) \xlongrightarrow{\text{map}}  (x^\pm, z, p_\pm, p_z, \theta, p_\theta) \xlongrightarrow{\text{\cref{eq:bulklift}}}  (\tilde x^\pm, \tilde z, \tilde p_\pm, \tilde p_z, \theta, p_\theta)\,.\label{eq:transportdiagram}
\end{equation}
It is canonical and it intertwines the conformal generators, which are the same functions on the phase space now written in new variables. For a scalar, the bulk charge of a Killing vector $\xi$ is $\xi^\mu p_\mu$, so the momentum conjugate to a Killing coordinate equals the total boundary momentum of the pair in that direction, \emph{i.e.} the sum over the two points of the boundary momenta conjugate to the corresponding boundary coordinate. In Poincar\'e coordinates this is $p_\pm = k_{1\,\pm} + k_{2\,\pm}$. With spin, the charges are the generators in \cref{eq:bulkconformalgen}. Only $L_1$ and $\bar L_1$ contain $p_\theta$. For a Killing coordinate generated by $L_{-1}, L_0$ and their barred forms, the conjugate momentum still equals this sum, and for others the sum differs from \cref{eq:bulklift} by the terms with $p_\theta$.

On the scalar slice the covariant map takes a form that does not refer to coordinates. It is \cref{eq:geomformscalar} written with the masses of the momenta, and it is the form in which we write the map in global $\operatorname{AdS}_3$ and in BTZ.
\begin{resultframe}
Let $U_1$, $U_2$ be the null vectors \cref{eq:nullvec} of the two points of a bilocal and $U_P$, $U_Q$ those of the two other corners of their diamond, and let $m_a = 2\sqrt{k_{a\,+}k_{a\,-}}$, $m_P = 2\sqrt{k_{2\,+}k_{1\,-}}$ and $m_Q = 2\sqrt{k_{1\,+}k_{2\,-}}$ be the masses of their momenta, with $a = 1,2$. For a scalar bilocal, whose weights $h = \Delta^+\sqrt{k_{1\,+}k_{2\,+}}$ and $\bar h = -\Delta^-\sqrt{k_{1\,-}k_{2\,-}}$ are equal, the covariant map gives the point $X$ of $\operatorname{AdS}_3$ in the embedding space and the momenta $p_\mu$ conjugate to its coordinates $x^\mu$,
\begin{equation}
	X = \frac{m_1U_1 + m_2U_2}{2h}\,,\qquad p_\mu = \Pi\cdot\pd{X}{x^\mu}\,,\qquad \Pi = m_QU_Q - m_PU_P\,.\label{eq:chartform}
\end{equation}
The image is the sum of the null vectors of the two points weighted by their masses, and its momentum is the difference of the null vectors of the two corners weighted by the corner masses. The same formulas hold in every chart, with the masses computed from the boundary momenta of the chart and the null vectors normalized in it.
\end{resultframe}
Under the change of coordinates \cref{eq:boundarylift} the momenta of a point scale as $k_{a\,\pm} = \frac{\ell_{a\,\pm}}{f'_\pm}$ and its null vector as $U_a = \sqrt{f'_+f'_-}\,U'_a$, where $U'_a$ is the null vector normalized in the new chart, so $m_aU_a$ is unchanged, and so are $m_PU_P$ and $m_QU_Q$. This is why \cref{eq:chartform} holds in every chart, with $p_\mu$ the momenta \cref{eq:bulklift} of its bulk coordinates. Since $X$ is null separated from $P$ and $Q$, the vector $\Pi$ is tangent to the hyperboloid at $X$, and $\Pi\cdot\Pi = -4h^2$ is the mass shell of a particle of mass $Wz = 2h$.

 The field kernel can also be transported by a change of coordinates. At the semiclassical level, the canonical map intertwines the classical conformal generators of the boundary and the bulk. Under the change of coordinates the bilocal field is multiplied by the conformal factors of its two constituents, which are smooth and do not vanish, so a wave packet of the bilocal field in the coordinates $v^\pm$ is a wave packet in the coordinates $u^\pm$, with the momenta related by \cref{eq:boundarylift}. The canonical map between wave packets in the new coordinates is then the composition \cref{eq:transportdiagram}. For a single scalar family the transported map of fields is exact, since $\chi_\Delta$ is a scalar field and its wavefunction \cref{eq:quenchwave} is the bulk-to-boundary propagator, which is covariant under the isometries up to the conformal factor of its boundary point.

The target bulk chart fixes the boundary reparametrization $f_\pm$ through its boundary limit, and this keeps each transformed geodesic anchored at the specified boundary points. For an orientation-preserving Lorentzian chart a uniform cutoff $\epsilon$ in the target frame gives the Poincar\'e cutoff
\begin{equation}
	\epsilon_a = \epsilon\sqrt{f'_+(v^+_a)f'_-(v^-_a)}
\end{equation}
at the endpoint labelled with $a = 1, 2$, to leading order. For a spacelike pair the length is $\log\frac{-\Delta^+\Delta^-}{\epsilon_1\epsilon_2}$ at this order. The cylinder and thermal-line results below follow from the tangent and exponential boundary maps respectively.

Null separation does not depend on coordinates. The scalar images are therefore still the null-intersection geodesics \cref{eq:nullgeodesic} and it is enough to compute $X\cdot U_a$ in each chart. Poincar\'e points with $z<0$ are the antipodal points $-X$ of the embedding space, which lie outside the Poincar\'e patch. In global coordinates they are ordinary points, and the identification $z\to -z$ is replaced by a choice of lift of the boundary points.

\subsection{Global AdS\textsubscript{3}}\label{subsec:globalAdS}
In this subsection we transport the maps to global $\operatorname{AdS}_3$ using the tangent map from the boundary cylinder to the Poincar\'e patch. On the cylinder the roots depend on how the boundary points are lifted to the real line. 
\subsubsection{Charts}
The boundary is the Lorentzian cylinder with $v^\pm = \tau\pm \phi$. The Poincar\'e patch of the boundary corresponds to 
\begin{equation}
	u^\pm = \tan\frac{v^\pm}{2},\qquad k_\pm = 2\ell_\pm\cos^2\frac{v^\pm}{2}\,,
\end{equation}
and thus
\begin{equation}
	v^\pm = 2\arctan u^\pm,\qquad \ell_\pm = \frac12 k_\pm\pts*{1 + (u^\pm)^2}\,.\label{eq:globalbdy}
\end{equation}
The roots of the momenta are continued along the cylinder,
\begin{equation}
	\sqrt{k_{a\,\pm}} = \sqrt{2\ell_{a\,\pm}}\cos\frac{v^\pm_a}{2}\,,\label{eq:globalroots}
\end{equation}
with signed cosine. In the bulk, global coordinates $(\tau, \rho, \phi)$ are defined through the embedding coordinates of \cref{eq:PoincareAdS3embedding} by 
\begin{equation}
	X^{-1} + iX^0 = \cosh\rho e^{i\tau},\qquad X^2 + iX^1 = \sinh\rho e^{i\phi}\,,
\end{equation}
and 
\begin{equation}
	\dx s^2 = -\cosh^2\rho\dx\tau^2 + \dx \rho^2 + \sinh^2\rho\dx \phi^2\,.
\end{equation}
In terms of Poincar\'e coordinates,
\begin{equation}
	\cosh\rho e^{i\tau} = \frac{1+z^2 - x^+x^- + i(x^+ + x^-)}{2z},\qquad \sinh\rho e^{i\phi} = \frac{1-z^2 + x^+x^- + i(x^+ - x^-)}{2z}\,,\label{eq:globalchart}
\end{equation}
and the inverse,
\begin{equation}
	z = \frac{1}{\cosh\rho\cos\tau + \sinh\rho\cos\phi},\qquad x^\pm = z(\cosh\rho\sin\tau \pm \sinh\rho\sin\phi)\,.
\end{equation}
At $z \to 0$, \cref{eq:globalchart} reduces to $\tau\pm \phi = 2\arctan x^\pm$, consistent with \cref{eq:globalbdy}. Points with $z<0$ are the antipodal points $(\tau+\pi, \rho, \phi+\pi)$.

\subsubsection{Lifts}
The roots \cref{eq:globalroots} depend on the lifts of $v^\pm_a$ to the real line, not only on the points of the cylinder. A common shift $\phi_a \to \phi_a + 2\pi$ of both legs changes the sign of all four roots and leaves the map unchanged. A shift of one leg alone, $\phi_1 \to \phi_1 + 2\pi$ at fixed $\tau_1$ and fixed second leg changes the sign of $\alpha$ and $\gamma$ only, and in \cref{eq:mapR}
\begin{equation}
	W\to W,\qquad x^\pm\to x^\pm,\qquad (z, p_z, \theta, p_\theta)\to -(z,p_z, \theta, p_\theta)\,.\label{eq:relativelift}
\end{equation}
The image moves to the antipodal point $-X$. The transported map is therefore defined for a pair of points together with a relative lift, and the two relative lifts give $X$ and $-X$. We use lifts for which both points lie in one Poincar\'e diamond of the cylinder, the image of the plane under \cref{eq:globalbdy}, so that $\absv{v^\pm_2 - v^\pm_1} < 2\pi$. For a pair at equal time this means $0 < \phi_2 - \phi_1 < 2\pi$, and for a pair at equal position $\phi_2 = \phi_1$ with point 2 at the later time. For a pair at equal time the image is then on the geodesic anchored at the two points at the time of the pair, and the description with $\phi_1 \to \phi_1 + 2\pi$ and the two labels exchanged gives the same image. The corners $P$ and $Q$ are formed with the lifted coordinates. In the same way, \cref{eq:globalchart} gives $\tau$ only modulo $2\pi$, and on the universal cover $\tau$ is fixed by continuity from the time of the pair. 

\subsubsection{On-shell map}
For an (L,R) bilocal the data are $v^+_1$ and $v^-_2$ with momenta $\ell_1\equiv \ell_{1\,+}$ and $\ell_2\equiv \ell_{2\,-}$. Inserting \cref{eq:globalbdy} into \cref{eq:onshellAdS} gives
\begin{equation}
	x^+ = \tan\frac{v^+_1}{2} + e^y\zeta,\qquad x^- = \tan\frac{v^-_2}{2} + e^{-y}\zeta,\qquad z = \zeta\,,
\end{equation}
where 
\begin{equation}
	e^{y} = \frac{\sqrt{\ell_2}\cos\frac{v^-_2}{2}}{\sqrt{\ell_1}\cos\frac{v^+_1}{2}}\,,
\end{equation}
followed by \cref{eq:globalchart}. The momenta conjugate to $\tau\pm \phi$ in the bulk are $\ell_1$ and $\ell_2$ respectively, and $\theta = p_\theta = 0$. The image is a null geodesic of global $\operatorname{AdS}_3$ that leaves the boundary at the corner $Q$. Fixing the gauge gives points. Bilocals of the types (L,L) and (R,R) go under the higher-spin map to chiral fields on the boundary cylinder, with no radial coordinate.

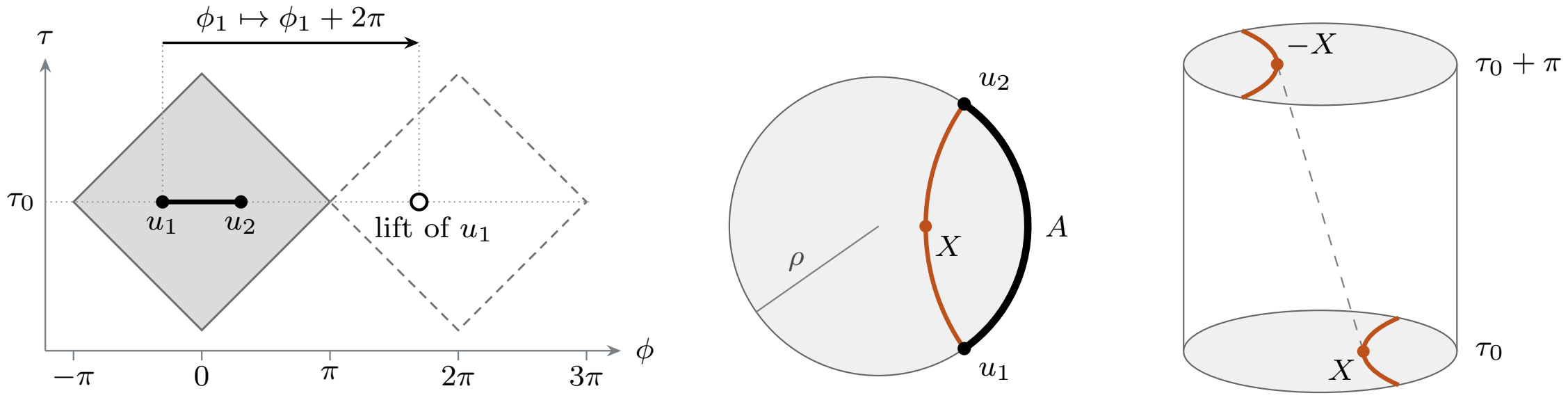
\begin{figure}[htbp]
	\centering
	\begin{minipage}[b]{.42\textwidth}\centering
		\begin{tikzpicture}[x=1.22cm,y=1.22cm]
			% Coordinates are in units of pi, with the equal-time slice at y=0.
			\pgfmathsetmacro{\halfoverpi}{55/180}
			\coordinate (first) at (-\halfoverpi,0);
			\coordinate (second) at (\halfoverpi,0);
			\coordinate (lift) at ({2-\halfoverpi},0);
			\filldraw[fill=figshade,draw=black!57,line width=.55pt]
			(-1,0)--(0,1)--(1,0)--(0,-1)--cycle;
			\draw[black!55,line width=.55pt,dash pattern=on 2.5pt off 1.7pt]
			(1,0)--(2,1)--(3,0)--(2,-1)--cycle;
			\draw[figaxis] (-1.22,-1.16)--(3.27,-1.16) node[right,figlab] {$\phi$};
			\draw[figaxis] (-1.22,-1.16)--(-1.22,1.12) node[above,figlab] {$\tau$};
			\foreach \x/\l in {-1/{-\pi},0/0,1/\pi,2/{2\pi},3/{3\pi}}{
				\draw[figaux] (\x,-1.16)--++(0,-.075);
				\node[figlab,below,inner sep=1.5pt] at (\x,-1.235) {$\l$};
			}
			\draw[figG!80,line width=.4pt,densely dotted] (-1.22,0)--(3.02,0);
			\node[figlab,left,inner sep=2pt] at (-1.23,0) {$\tau_0$};
			\foreach \p in {first,lift}{
				\draw[figG!80,densely dotted,line width=.4pt] (\p)--++(0,1.24);
			}
			\draw[-{Stealth[length=4pt,width=3.3pt]},line width=.65pt]
			($(first)+(0,1.24)$)--($(lift)+(0,1.24)$)
			node[midway,above=1.5pt,figlab,inner sep=1pt] {$\phi_1\mapsto\phi_1+2\pi$};
			\draw[line width=1.3pt] (first)--(second);
			\node[figpt] at (first) {};
			\node[figpt] at (second) {};
			\node[circle,draw=black,fill=white,line width=.8pt,inner sep=0pt,
			minimum size=4.3pt] at (lift) {};
			\foreach \p/\l in {first/u_1,second/u_2}{
				\node[figlab,below=2.5pt,inner sep=1.3pt] at (\p) {$\l$};
			}
			\node[figlab,below=2.5pt,xshift=4.0pt,inner sep=1.3pt] at (lift) {lift of $u_1$};
		\end{tikzpicture}
		\figpanel{a}{lifts of the boundary points}
	\end{minipage}\hfill
	\begin{minipage}[b]{.26\textwidth}\centering
		\begin{tikzpicture}[scale=1.42]
			\fill[figfloor] (0,0) circle (1);
			\draw[black!60] (0,0) circle (1);
			\draw[line width=2pt] (-55:1) arc (-55:55:1);
			\draw[very thick,figO] (55:1) arc (145:215:1.4281);
			\node[figpt] at (55:1) {};  \node[figlab,above right] at (55:1) {$u_2$};
			\node[figpt] at (-55:1) {}; \node[figlab,below right] at (-55:1) {$u_1$};
			\node[figdot] at (0.3153,0) {}; \node[figlab,anchor=north west,inner sep=1.5pt] at (0.335,-0.02) {$X$};
			\draw[figaux] (0,0)--(215:1); \node[figlabg] at (203:0.6) {$\rho$};
			\node[figlab,right] at (1.02,0) {$A$};
		\end{tikzpicture}
		\figpanel{b}{the slice $\tau=\tau_0$}
	\end{minipage}\hfill
	\begin{minipage}[b]{.3\textwidth}\centering
		\begin{tikzpicture}[scale=1.3]
			\draw[black!60] (-1,0)--(-1,2.1) (1,0)--(1,2.1);
			\begin{scope}[yscale=0.3]
				\fill[figfloor] (0,0) circle (1);
				\draw[black!60] (0,0) circle (1);
				\draw[very thick,figO] (55:1) arc (145:215:1.4281);
			\end{scope}
			\begin{scope}[shift={(0,2.1)},yscale=0.3]
				\fill[figfloor] (0,0) circle (1);
				\draw[black!60] (0,0) circle (1);
				\draw[very thick,figO] (235:1) arc (325:395:1.4281);
			\end{scope}
			\draw[figaux,dashed] (0.3153,0)--(-0.3153,2.1);
			\node[figdot] at (0.3153,0) {}; \node[figlab,anchor=north east,inner sep=1.2pt] at (0.3,-0.02) {$X$};
			\node[figdot] at (-0.3153,2.1) {}; \node[figlab,anchor=south west,inner sep=1.2pt] at (-0.29,2.12) {$-X$};
			\node[figlab,right] at (1.03,0) {$\tau_0$};
			\node[figlab,right] at (1.03,2.1) {$\tau_0+\pi$};
		\end{tikzpicture}
		\figpanel{c}{the two images}
	\end{minipage}
	\caption{The covariant map in global $\operatorname{AdS}_3$. (a) The boundary cylinder unrolled, with $\phi\sim\phi+2\pi$. The roots \cref{eq:globalroots} depend on the lifts of the points to the real line. The map is used with both points in one Poincar\'e diamond (shaded). Lifting one point by $2\pi$ (open dot) with the labels kept gives the same pair of points of the cylinder, but by \cref{eq:relativelift} the image moves to the antipodal point. (b) The slice at the time of an equal-time pair, drawn as the unit disk with radial coordinate $\tanh(\rho/2)$, for the half-opening $\Theta=55^\circ$. The scalar image $X$ lies on the RT geodesic of the arc (orange), the curve of \cref{eq:global-RT}. (c) The two relative lifts give $X$, on the slice $\tau_0$, and its antipode $-X$, which lies on the slice $\tau_0+\pi$ at the opposite azimuth.}
	\label{fig:global}
\end{figure}

For an equal-time pair $u_{1,2} = (\tau_0, \phi_c\mp \Theta)$ with $\Theta$ being the half-opening angle of the interval, in the gauge $\tau = \tau_0$,
\begin{equation}
	\tan(\phi-\phi_c) = \tan\Theta\frac{\ell_2 - \ell_1}{\ell_2 + \ell_1},\qquad \tanh\rho = \frac{\cos\Theta}{\cos(\phi-\phi_c)}\,.\label{eq:global-RT}
\end{equation}
This is the global form of the equal-time gauge \cref{eq:equaltimegaugeAdS}, the canonical map at equal time. As the ratio $\frac{\ell_2}{\ell_1}$ varies from $0$ to $\infty$, it covers the global RT geodesic (\cref{fig:global}). For $\Theta > \frac\pi 2$, the branch of the first relation is the one with $\cos(\phi - \phi_c) < 0$, and for $\Theta = \frac{\pi}{2}$ the image is the diameter $\phi - \phi_c = \pm\frac\pi 2$ with 
\begin{equation}
	\sinh \rho = \frac{\absv{\ell_2-\ell_1}}{2\sqrt{\ell_1\ell_2}}\,.
\end{equation}

For an equal-position pair $u_{1,2} = (\tau_c\mp\Theta, \phi_c)$ with $\Theta<\frac{\pi}{2}$ the gauge is chosen so that the image stays in the plane of the pair. This plane is the diameter of global $\operatorname{AdS}_3$ made of the two halves $\phi = \phi_c$ and $\phi = \phi_c + \pi$. On it $\rho$ is positive on the half $\phi = \phi_c$ and negative on the half $\phi = \phi_c + \pi$. Then 
\begin{equation}
	\tanh\rho\cos\Theta = \cos(\tau-\tau_c),\qquad \tan(\tau-\tau_c) = \tan\Theta \frac{\ell_2+ \ell_1}{\ell_2 - \ell_1}\,,\label{eq:global-TEE}
\end{equation}
where $\Theta < \tau-\tau_c < \pi -\Theta$. The first relation is a curve in the diameter. The second gives the position of the image on this curve in terms of the two momenta which have the same sign. The curve is a spacelike geodesic. It leaves the boundary at $u_2$, passes through the centre $\rho = 0$ at $\tau = \tau_c + \frac\pi 2$, and ends on the boundary at $(\tau_c + \pi - \Theta, \phi_c + \pi)$, which is the antipode of $u_1$. The image is on the half $\phi = \phi_c$ for $\absv{\ell_2} > \absv{\ell_1}$, at the centre for $\ell_1 = \ell_2$ and on the half $\phi = \phi_c + \pi$ for $\absv{\ell_1} > \absv{\ell_2}$. The part of the geodesic that lies outside the Poincar\'e patch of \cref{eq:globalchart} comes from Poincar\'e points with $z < 0$. For $\tau_c = 0$ this part is the half $\phi = \phi_c + \pi$.

\subsubsection{Covariant map}
In global coordinates the covariant map is the composition \cref{eq:transportdiagram} with \cref{eq:mapR,eq:bulklift,eq:globalbdy,eq:globalroots,eq:globalchart}, and on the scalar slice \cref{eq:chartform} gives it in closed form.
\begin{resultframe}
A bilocal on the boundary cylinder has points $(\tau_a, \phi_a)$, with lightcone coordinates $v^\pm_a = \tau_a\pm\phi_a$, and momenta $\ell_{a\,\pm}$ conjugate to $v^\pm_a$. Its weights are
\begin{equation}
	h = 2\sqrt{\ell_{1\,+}\ell_{2\,+}}\sin\frac{v^+_2 - v^+_1}{2},\qquad \bar h = -2\sqrt{\ell_{1\,-}\ell_{2\,-}}\sin\frac{v^-_2 - v^-_1}{2}\,,\label{eq:globalweights}
\end{equation}
and $\omega_a = 2\sqrt{\ell_{a\,+}\ell_{a\,-}}$ is the mass of the momentum of the point $a$. A scalar bilocal, $h = \bar h$, goes under the covariant map to the particle of global $\operatorname{AdS}_3$ with
\begin{equation}
	\begin{gathered}
		2h\cosh\rho\, e^{i\tau} = \omega_1 e^{i\tau_1} + \omega_2 e^{i\tau_2},\qquad 2h\sinh\rho\, e^{i\phi} = \omega_1 e^{i\phi_1} + \omega_2 e^{i\phi_2}\,,\\
		\frac12(p_\tau \pm p_\phi) = \ell_{1\,\pm} + \ell_{2\,\pm}\,,\\
		p_\rho\sinh 2\rho = 2\pts*{\ell_{2\,+} - \ell_{1\,+}}\cot\frac{v^-_2 - v^-_1}{2} + 2\pts*{\ell_{2\,-} - \ell_{1\,-}}\cot\frac{v^+_2 - v^+_1}{2}\,.
	\end{gathered}\label{eq:globalcovariant}
\end{equation}
For positive momenta and $h>0$ its time and its angle are the phases of the sums of $e^{i\tau_a}$ and of $e^{i\phi_a}$ weighted by the masses. Its energy and its angular momentum are those of the pair, and its mass is $2h$.
\end{resultframe}
At every spin the composition, written out, is
\begin{equation}
	\begin{gathered}
		u^\pm_a = \tan\frac{v^\pm_a}{2},\qquad \sqrt{k_{a\,\pm}} = \sqrt{2\ell_{a\,\pm}}\cos\frac{v^\pm_a}{2} \xlongrightarrow{\text{\cref{eq:mapR}}} (x^\pm, z, \theta, p_\pm, p_z, p_\theta)\,,\\
		\tilde p_\mu = p_+\pd{x^+}{\tilde x^\mu} + p_-\pd{x^-}{\tilde x^\mu} + p_z\pd{z}{\tilde x^\mu}\,,\qquad \theta,\ p_\theta\; \text{unchanged}\,,
	\end{gathered}
\end{equation}
with $\tilde x^\mu = \tau, \rho, \phi$ given by \cref{eq:globalchart} and the derivatives taken from its inverse. In the embedding coordinates of the global chart a boundary point $a$ is represented by the null vector $U_a$ with
\begin{equation}
	U^{-1}_a + iU^0_a = e^{i\tau_a},\qquad U^2_a + iU^1_a = e^{i\phi_a}\,,
\end{equation}
normalized as in \cref{eq:chartform}, and the first line of \cref{eq:globalcovariant} is $X = \frac{\omega_1 U_1 + \omega_2 U_2}{2h}$. The radial momentum is $p_\rho = \Pi\cdot\partial_\rho X$, where $\Pi = \omega_QU_Q - \omega_PU_P$ is built from the corners $P = (v^+_2, v^-_1)$ and $Q = (v^+_1, v^-_2)$, written by their lightcone coordinates, and from their masses $\omega_P = 2\sqrt{\ell_{2\,+}\ell_{1\,-}}$ and $\omega_Q = 2\sqrt{\ell_{1\,+}\ell_{2\,-}}$. Since $\Pi\cdot X = 0$, it reduces to the last line of \cref{eq:globalcovariant}. For an equal-time pair, $v^\pm_2 - v^\pm_1 = \pm 2\Theta$, the radial momentum is
\begin{equation}
	p_\rho\sinh 2\rho = 2\cot\Theta\,(E_Q - E_P)\,,\label{eq:globalradialET}
\end{equation}
where $E_Q = \ell_{1\,+} + \ell_{2\,-}$ and $E_P = \ell_{2\,+} + \ell_{1\,-}$ are the energies of the two corner momenta, so it is set by the difference of the corner energies. \Cref{subsec:quenchthermal} uses this form for the local quench. For an equal-time pair \cref{eq:globalcovariant} also gives $\tau = \tau_1 = \tau_2$ at once. A shift $\phi_1 \to \phi_1 + 2\pi$ of one leg leaves the right-hand sides unchanged and reverses the sign of $h$, which is the antipodal image of \cref{eq:relativelift}. Off the scalar slice the two relations of the first line, with $2h$ replaced by $2\sqrt{h\bar h}$, give the equivariant point $X_c$ of \cref{eq:Xc} at every spin. The canonical position differs from $X_c$ by the spin terms.

\subsubsection{Scalar images}
The scalar image of a pair is the set of bulk points that are null separated from its two corners. For a boundary  point $a = (\tau_a, \phi_a)$ of the cylinder, the null condition is
\begin{equation}
	X\cdot U_a = 0\Longleftrightarrow \tanh\rho\cos(\phi-\phi_a) = \cos(\tau- \tau_a)\,.\label{eq:globalnullcondition}
\end{equation}
Imposed at the two corners $P$ and $Q$, it gives the image in global coordinates. A real image has real $\rho$. An image with imaginary Poincar\'e $z$ has $\rho = \tilde \rho \pm \frac{i\pi}{2}$ with real $\tilde \rho$. The sign sectors are written as the signs of $(\ell_{1\,+},\ell_{1\,-},\ell_{2\,+},\ell_{2\,-})$. The sections with complex $\rho$ are for $\Theta < \frac\pi 2$.

For $u_{1,2} = (\tau_0, \phi_c \mp \Theta)$ the corners are $(\tau_0\pm\Theta, \phi_c)$. The null condition at the two corners gives $\tau = \tau_0$ and a relation between $\rho$ and $\phi$,
\begin{equation}
	\begin{aligned}
		(++++), (----), (+--+), (-++-) &: \rho \in \bbR,\qquad &\tanh\rho\cos(\phi-\phi_c) = \cos\Theta\,,\\
		(++--), (--++) &: \rho = \tilde\rho + \frac{i\pi}{2},\qquad& \operatorname{coth}\tilde\rho\cos(\phi -\phi_c) = \cos\Theta\,,
	\end{aligned}
\end{equation}
where $\Theta < \absv{\phi - \phi_c} < \pi - \Theta$ for the second line. The first line is the RT geodesic of the arc. It is the scalar image of the covariant map in the four sectors in which both corner momenta are timelike, and the on-shell map \cref{eq:global-RT} gives the same curve. Its length reproduces $S_{\rm EE}$. The weights are real in the sectors $(++++)$ and $(----)$ and imaginary in $(+--+)$ and $(-++-)$, where the image is an analytic continuation. The second line is a section of the complexified geometry that lies outside the arc. It is not part of $S_{\rm EE}$. The remaining sectors have no scalar image.

For $u_{1,2} = (\tau_c\mp\Theta, \phi_c)$ the corners are $(\tau_c, \phi_c\pm\Theta)$. The null condition at the two corners puts the image on the diameter $\phi \in \sets{\phi_c, \phi_c + \pi}$ and gives one relation between $\rho$ and $\tau$
\begin{equation}
	\begin{aligned}
		\text{on-shell map}&: \rho\in\bbR,\quad& \tanh\rho\cos\Theta = \cos(\tau-\tau_c),\quad& \Theta < \tau-\tau_c < \pi-\Theta\,,\\
		(-+-+), (+-+-)&: \rho = \tilde\rho \mp\frac{i\pi}{2},\quad& \operatorname{coth}\tilde\rho\cos\Theta = \cos(\tau- \tau_c),\quad& \absv{\tau-\tau_c} < \Theta\,,
	\end{aligned}
\end{equation}
where in the second line $\phi = \phi_c$. The first line is the real geodesic of \cref{eq:global-TEE} with $\rho$ signed as there. It runs from $u_2$ through the centre to the antipode of $u_1$, a single geodesic of global $\operatorname{AdS}_3$. Its length only gives the real part of $S_{\rm TEE}$. It is reached by the on-shell map. It is not a scalar image of the covariant map in any sign sector. Off shell it belongs to the primed map $\mathsf M'$. The second line is the scalar image of the covariant map in its two sectors. It is the section with complex $\rho$ that joins $u_1$ and $u_2$ and its length gives the whole of $S_{\rm TEE}$ along with the imaginary part. In $(-+-+)$, the imaginary part is $+\frac{\pi c}{6}$, and $(+-+-)$ has the opposite sign.

The lengths follow, at leading order in $\epsilon$, from the embedding product of the two regulated endpoints at $e^{\rho_c} = \frac 2\epsilon$,
\begin{equation}
	-2X_1\cdot X_2\simeq \frac2{\epsilon^2}\pts{\cos\Delta\tau - \cos\Delta\phi}\,,
\end{equation}
and 
\begin{equation}
	S_{\rm EE} = \frac c3\log\pts*{\frac 2\epsilon\sin\Theta},\qquad S_{\rm TEE} = \frac c3\log\pts*{\frac 2\epsilon\sin\Theta}\pm \frac{i\pi c}{6}\,,
\end{equation}
for an arc of opening $2\Theta$ and for a time interval of duration $2\Theta < \pi$ on the cylinder of circumference $2\pi$. For $\Theta\ll 1$, they reduce to the Poincar\'e results with the conformal factor of \cref{eq:globalbdy}, \emph{i.e.} $\epsilon\to \frac\epsilon 2$ at the centre of the patch. 

\subsection{Conical defect}\label{subsec:defect}
A conical defect in $\operatorname{AdS}_3$~\cite{Deser:1983nh}
\begin{equation}
	\dx s^2 = -(\tilde r^2 + a^2)\dx\tilde t^2 + \frac{\dx \tilde r^2}{\tilde r^2 + a^2} + \tilde r^2 \dx\vartheta^2,\qquad \vartheta\sim \vartheta + 2\pi,\quad 0<a<1\,,
\end{equation}
is locally isomorphic to global $\operatorname{AdS}_3$ through
\begin{equation}
	\tilde r = a\sinh\rho,\qquad \tilde t = \frac\tau a,\qquad \vartheta = \frac{\phi}{a}\,,
\end{equation}
with $\phi\sim\phi+2\pi a$. The defect sits at $\rho = 0$. 

\begin{figure}[htbp]
	\centering
	\begin{minipage}[b]{.47\textwidth}\centering
		\begin{tikzpicture}[scale=2]
			% a = 1/3, physical separation 90 degrees: covering angles of u_1, u_2 are -15, 15, and the images of u_2 are at 135, -105
			\fill[figfloor] (0,0) circle (1);
			\fill[figshade] (0,0)--(-60:1) arc (-60:60:1)--cycle;
			\draw[black!60] (0,0) circle (1);
			\foreach \a in {60,180,300}{
				\draw[figaux,dashed] (0,0)--(\a:1);
			}
			\draw[figaux,figflow] (60:0.62)--(60:0.8);
			\draw[figaux,figflow] (-60:0.62)--(-60:0.8);
			\draw[figaux] (-60:1.26) arc (-60:60:1.26);
			\node[figlabg,anchor=west,inner sep=2pt] at (0:1.26) {$2\pi a$};
			% the geodesic with half-opening Theta about the direction c is the arc (c+Theta:1) arc (c+90+Theta:c+270-Theta:tan Theta)
			\draw[figO,line width=.7pt] (135:1) arc (225:255:3.7321);
			\draw[figO,line width=.7pt] (-15:1) arc (75:165:1);
			\draw[very thick,figO] (15:1) arc (105:255:0.26795);
			\fill (0,0) circle (1.2pt);
			\node[figpt] at (-15:1) {}; \node[figlab,anchor=west,inner sep=2pt] at (-15:1.02) {$u_1$};
			\node[figpt] at (15:1) {};  \node[figlab,anchor=west,inner sep=2pt] at (15:1.02) {$u_2$};
			\node[circle,draw=black,fill=white,line width=.8pt,inner sep=0pt,minimum size=4.3pt] at (135:1) {};
			\node[circle,draw=black,fill=white,line width=.8pt,inner sep=0pt,minimum size=4.3pt] at (-105:1) {};
			\node[figlab,anchor=south east,inner sep=2pt] at (135:1.03) {$n=1$};
			\node[figlab,anchor=north,inner sep=3pt] at (-105:1.03) {$n=-1$};
		\end{tikzpicture}
		\figpanel{a}{the covering slice}
	\end{minipage}\hfill
	\begin{minipage}[b]{.47\textwidth}\centering
		\begin{tikzpicture}[scale=2,
			declare function={
				conT(\y,\h)=sqrt(cos(\h)^2+(sin(\h)*tanh(\y))^2);
				conr(\y,\h)=conT(\y,\h)/(1+sqrt(max(0,1-conT(\y,\h)^2)));
				conp(\y,\c,\h)=\c+atan(tan(\h)*tanh(\y));
			}]
			% the same geodesics with the physical angle 3*phi; along each, y is the proper length
			\fill[figshade] (0,0) circle (1);
			\draw[black!60] (0,0) circle (1);
			\draw[figO,line width=.7pt] (-45:1)--plot[domain=-1.82:1.82,samples=181] ({conr(\x*\x*\x,75)*cos(3*conp(\x*\x*\x,60,75))},{conr(\x*\x*\x,75)*sin(3*conp(\x*\x*\x,60,75))})--(45:1);
			\draw[figO,line width=.7pt] (45:1)--plot[domain=-6:6,samples=401] ({conr(\x,45)*cos(3*conp(\x,-60,45))},{conr(\x,45)*sin(3*conp(\x,-60,45))})--(-45:1);
			\draw[very thick,figO] (-45:1)--plot[domain=-6:6,samples=101] ({conr(\x,15)*cos(3*conp(\x,0,15))},{conr(\x,15)*sin(3*conp(\x,0,15))})--(45:1);
			\fill (0,0) circle (1.2pt);
			\node[figpt] at (-45:1) {}; \node[figlab,anchor=north west,inner sep=1.5pt] at (-45:1.02) {$u_1$};
			\node[figpt] at (45:1) {};  \node[figlab,anchor=south west,inner sep=1.5pt] at (45:1.02) {$u_2$};
			\node[figlab,anchor=west,inner sep=2pt] at (0:1) {$n=0$};
			\node[figlab] at (180:0.72) {$n=-1$};
			\node[figlab] at (0:0.53) {$n=1$};
		\end{tikzpicture}
		\figpanel{b}{the cone}
	\end{minipage}
	\caption{A conical defect with $a=\frac13$, on the time slice of an equal-time pair with the physical separation $\vartheta_0=\frac\pi2$. Both panels are the unit disk with radial coordinate $\tanh\frac\rho2$, and the defect is at the centre. (a) The slice of the covering global $\operatorname{AdS}_3$. The cone is the shaded sector of opening $2\pi a$ with its two edges identified (arrows). The geodesics of the pair unroll into the geodesics from $u_1$ to $u_2$ and to its images (open dots), which lie at the covering angles $a(\vartheta_0+2\pi n)$ from $u_1$. Here the admissible windings, those with $\absv{a(\vartheta_0+2\pi n)}<\pi$, are $n=0$, $-1$ and $1$. (b) The same three geodesics on the cone, drawn with the physical angle $\vartheta=\phi/a$. The shortest one, $n=0$ (thick), gives $S_{\rm EE}$. The one with $n=-1$ passes on the other side of the defect, and the one with $n=1$ winds once around it.}
	\label{fig:defect}
\end{figure}
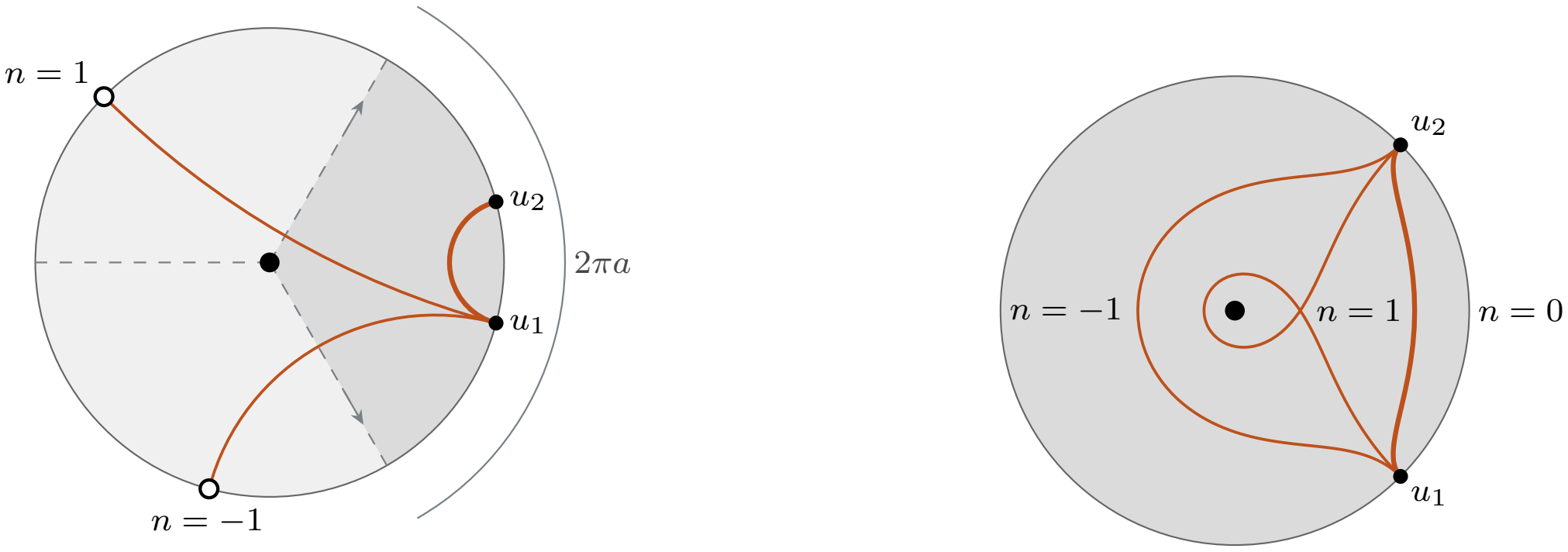

When $\frac 1 a$ is an integer the defect is a quotient of global $\operatorname{AdS}_3$ by the rotation through $2\pi a$. For other values of $a$, it is a cone obtained by cutting and gluing, and a geodesic is unrolled into a geodesic of the covering space with opening angle $a(\vartheta_0 + 2\pi n)$, where only the windings with $\absv{a(\vartheta_0 + 2\pi n)} < \pi$ are admissible. Ref.~\cite{Cresswell:2017mbk} describes the minimal and the winding geodesics of conical defects, and \cref{fig:defect} shows them for $a = \frac13$.

The covariant map commutes with the global rotation in the scalar sector. For $p_\theta = 0$ the shift $v^\pm \to v^\pm \pm \phi_0$ on the boundary is carried to $\phi\to \phi+\phi_0$ in the bulk. This follows from \cref{subsec:transport}, because the rotation generator
\begin{equation}
	\frac{1}{2}(L_{-1} + L_{1}) - \frac12(\bar L_{-1} + \bar L_{1})
\end{equation}
is matched by the map and at $p_\theta = 0$, it generates the geometric rotation. For $p_\theta \neq 0$, the generator contains the spin terms of \cref{eq:bulkconformalgen}, its bulk flow is not the geometric rotation of the canonical position, and the spinning sector is not described by an identification of the canonical points alone. The covariant description uses the worldline $\Gamma_J$ of the charges, \cref{eq:chargeworldline}. At every spin the identification relates the worldlines $\Gamma_J$ of a bilocal and of its image. The equivariant point $X_c$ of \cref{eq:Xc} is moved geometrically by every generator, so the identification also acts on $X_c$ as on a point, provided the roots are continued as in \cref{eq:globalroots}.

A bilocal on the boundary of the defect geometry has images in the covering space, and their scalar images are the covering geodesics anchored at them. For an equal-time pair at physical angular separation $\vartheta_0$ the covering opening is $2\Theta = a\vartheta_0$, and the cutoff $\epsilon$ of the physical frame is $a\epsilon$ in the covering frame. Hence,
\begin{equation}
	S_{\rm EE} = \frac c3\log\sq*{\frac{2}{a\epsilon}\sin\frac{a\vartheta_0}{2}},\qquad S_{\rm TEE} = \frac c3\log\sq*{\frac{2}{a\epsilon}\sin\frac{a\tilde T_0}{2}}\pm \frac{i\pi c}{6}\,.
\end{equation}
Here $S_{\rm EE}$ is minimized over the admissible windings, which selects $\vartheta_0$ or $2\pi-\vartheta_0$, and $S_{\rm TEE}$ is for the principal image of a pair at equal position separated by the physical time $\tilde T_0$, with $\tilde T_0 < \frac\pi a$. For a nonzero admissible winding $n$ let 
\begin{equation}
	\delta\phi = 2\pi a n,\qquad \delta\tau = a\tilde T_0\,.
\end{equation}
The lifted endpoints are spacelike when $\cos\delta\tau - \cos\delta\phi > 0$ or $\delta\tau < \absv{\delta\phi} < \pi$ on this branch. Thus $a < \frac 12$ permits a first winding, and that winding is spacelike only for $\tilde T_0 < 2\pi$. Selecting a contributing saddle requires a separate prescription. The real TEE geodesic of the on-shell map passes through the defect at $\rho = 0$.

The defect worldline is itself the null-intersection geodesic of two complex boundary points. The rotation acts on each Poincar\'e lightcone coordinate as a M\"obius map with fixed points $\pm i$ and by \cref{eq:nullvec},
\begin{equation}
	G((i,-i), (-i,i)) = \sets{X^1 = X^2 = 0} = \sets{\rho = 0}\,,
\end{equation}
where a point is written as $(u^+, u^-)$. For the covariant map this is $\Gamma(u_1, u_2)$ of the bilocal placed at $u_1 = (i,i)$ and $u_2 = (-i, -i)$. In this sense the defect is the scalar image of a bilocal at complex fixed points of the identification. 

\subsection{BTZ black holes}\label{subsec:BTZ}
Now we transport the maps to planar BTZ. The exterior of the black hole is the region of the Poincar\'e patch over the right Rindler wedge of the boundary, so the exponential boundary map and its bulk extension carry the maps over. We also discuss the two-sided and the compact BTZ black holes, and end the subsection with the ways in which the bilocal map sees the horizon.

\subsubsection{Charts}
Let $\nu = \frac{2\pi}{\beta_T} = r_h$, with $\beta_T$ being the inverse temperature. The thermal boundary has lightcone coordinates $v^\pm = \tau\pm\xi$, and the right Rindler wedge of the Minkowski boundary corresponds to 
\begin{equation}
	u^+ = \frac{e^{\nu v^+}}{\nu},\qquad u^- = -\frac{e^{-\nu v^-}}{\nu},\qquad k_+ = \ell_+ e^{-\nu v^+},\qquad k_- = \ell_- e^{\nu v^-}\,.\label{eq:BTZbdy}
\end{equation}
The boundary metric thus becomes
\begin{equation}
	-\dx u^+ \dx u^- = e^{2\nu\xi}\pts*{-\dx \tau^2 + \dx \xi^2}\,,
\end{equation}
so the thermal cutoff $\epsilon$ corresponds to the Poincar\'e cutoff $\epsilon e^{\nu\xi}$. In the bulk,
\begin{equation}
	x^\pm = \pm\frac{e^{\nu\pts*{\xi\pm \tau}}\sqrt{r^2 - r^2_h}}{r\nu},\qquad z = \frac{e^{\nu\xi}r_h}{r\nu}\,,\label{eq:BTZchart}
\end{equation}
which turns the Poincar\'e metric into the planar BTZ metric~\cite{Banados:1992wn},
\begin{equation}
	\dx s^2 = -(r^2 - r^2_h)\dx \tau^2 + r^2\dx\xi^2 + \frac{\dx r^2}{r^2 - r^2_h}\,.
\end{equation}
The inverse, valid in the right exterior $x^+ > 0 > x^-$, and the cotangent lifts are
\begin{equation}
	e^{\nu\xi} = \nu\sqrt{z^2 - x^+x^-},\qquad r = \frac{r_h\sqrt{z^2 - x^+ x^-}}{z},\qquad e^{2\nu\tau} = -\frac{x^+}{x^-}\,,\label{eq:BTZinverse}
\end{equation}
and 
\begin{equation}
	\begin{gathered}
		p_\tau = \nu(x^+ p_+ - x^- p_-),\qquad p_\xi = \nu(x^+ p_+ + x^- p_- + zp_z),\\
		p_r = \frac{r^2_h}{r(r^2 - r^2_h)}(x^+ p_+ + x^- p_-) - \frac z r p_z\,.
	\end{gathered}\label{eq:BTZmomenta}
\end{equation}
The momenta $p_\tau$ and $p_\xi$ are the boost and dilatation generators, which are conserved. The exponential boundary map covers $u^+ > 0 > u^-$ on this exterior. The left exterior used for the two-sided pair requires the separate continuation given later.
\subsubsection{On-shell map}
For an (L,R) bilocal with constituents $(v^+_1, \ell_1 \equiv \ell_{1\,+})$ and $(v^-_2, \ell_2\equiv \ell_{2\,-})$,
\begin{equation}
	x^+ = \frac{e^{\nu v^+_1}}{\nu} + e^y\zeta, \qquad x^- = -\frac{e^{-\nu v^-_2}}{\nu} + e^{-y}\zeta,\qquad z = \zeta\,,
\end{equation}
where
\begin{equation}
	e^{2y} = \frac{\ell_2 e^{\nu v^-_2}}{\ell_1 e^{-\nu v^+_1}}\,.
\end{equation}
This is the image in Poincar\'e coordinates. The inverse chart \cref{eq:BTZinverse} then gives its BTZ coordinates. 

For an equal-time pair $(\tau_0, \xi_c\mp \Delta)$, with spatial separation $2\Delta$, the gauge $\tau = \tau_0$ gives
\begin{equation}
	\tanh \nu(\xi-\xi_c) = \tanh(\Delta\nu)\frac{\ell_2 - \ell_1}{\ell_2 + \ell_1},\qquad \sqrt{1-\frac{r^2_h}{r^2}} = \frac{\cosh \nu(\xi-\xi_c)}{\cosh\Delta\nu}\,,\label{eq:BTZ-RT}
\end{equation}
and this covers the BTZ RT geodesic. In this subsection $\Delta$ without a superscript is the half-separation of the pair, not to be confused with $\Delta^\pm$.

For a pair at equal position $(\tau_c \mp T_0, \xi_c)$, with duration $2T_0$, the gauge $\xi = \xi_c$ gives
\begin{equation}
	\tanh\nu(\tau-\tau_c) = \tanh(T_0\nu)\frac{\ell_2 + \ell_1}{\ell_2 - \ell_1},\qquad \sqrt{1 - \frac{r^2_h}{r^2}} = \frac{\cosh T_0\nu}{\cosh \nu(\tau-\tau_c)}\,,\label{eq:BTZ-TEE}
\end{equation}
whose range of validity is as follows. With $\kappa = \frac{\ell_2}{\ell_1} > 0$ and $\tau_c = \xi_c = 0$, the Poincar\'e depth of the gauge-fixed point is 
\begin{equation}
	z = \frac{2\sqrt{\kappa}\sinh T_0\nu}{\nu(\kappa- 1)}\,,
\end{equation}
and the first relation of \cref{eq:BTZ-TEE} gives a real exterior time for 
\begin{equation}
	\kappa > e^{2T_0\nu}\quad (z>0),\qquad \text{or}\qquad 0<\kappa<e^{-2T_0\nu}\quad (z<0)\,.\label{eq:BTZ-TEEranges}
\end{equation}
In the first range the point runs from $u_2$, at $\kappa\to\infty$, to the future horizon, at $\kappa\to e^{2T_0\nu}$. In the second range, it lies on the partner sheet $z\to -z$, and runs from $u_1$, at $\kappa \to 0$, to the past horizon. For $e^{-2T_0\nu} < \kappa < e^{2T_0\nu}$, the point of the ray with $\xi = \xi_c$ is behind a horizon, outside the exterior chart, and at $\kappa = 1$, the gauge has no finite solution. Along each branch $\dx s = \absv{\dx y}$ with $e^{2y} = \kappa$, and the horizon is at $\absv y = T_0 \nu$.

\subsubsection{Covariant map}
In BTZ coordinates the covariant map is the composition \cref{eq:transportdiagram} with \cref{eq:mapR,eq:BTZbdy,eq:BTZinverse,eq:BTZmomenta}, with the roots $\sqrt{k_{a\,+}} = \sqrt{\ell_{a\,+}}\,e^{-\frac{\nu v^+_a}2}$ and $\sqrt{k_{a\,-}} = \sqrt{\ell_{a\,-}}\,e^{\frac{\nu v^-_a}2}$. The momenta $p_\tau$ and $p_\xi$ of \cref{eq:BTZmomenta} are $\nu(L_0 - \bar L_0)$ and $\nu(L_0 + \bar L_0)$, which contain no spin terms, so at every spin they are fixed by the boundary momenta of the two points. On the scalar slice \cref{eq:chartform} gives the position and the radial momentum in closed form.
\begin{resultframe}
A bilocal on the thermal boundary has points $(\tau_a, \xi_a)$, with lightcone coordinates $v^\pm_a = \tau_a\pm\xi_a$, and momenta $\ell_{a\,\pm}$ conjugate to $v^\pm_a$. Under the covariant map it goes to a particle of planar BTZ, with $r_h = \nu = \frac{2\pi}{\beta_T}$, whose momenta conjugate to $\tau$ and $\xi$ are
\begin{equation}
	\frac12(p_\tau\pm p_\xi) = \ell_{1\,\pm} + \ell_{2\,\pm}\label{eq:BTZconserved}
\end{equation}
at every spin. Its weights are
\begin{equation}
	h = \frac2\nu\sqrt{\ell_{1\,+}\ell_{2\,+}}\sinh\frac{\nu(v^+_2 - v^+_1)}{2},\qquad \bar h = -\frac2\nu\sqrt{\ell_{1\,-}\ell_{2\,-}}\sinh\frac{\nu(v^-_2 - v^-_1)}{2}\,,\label{eq:BTZweights}
\end{equation}
and $\omega_a = 2\sqrt{\ell_{a\,+}\ell_{a\,-}}$ is the mass of the momentum of the point $a$. For a scalar bilocal, $h = \bar h$, the position and the radial momentum of the particle are
\begin{equation}
	\begin{gathered}
		2h\,r\,e^{\pm\nu\xi} = \omega_1e^{\pm\nu\xi_1} + \omega_2e^{\pm\nu\xi_2}\,,\qquad 2h\sqrt{r^2 - r_h^2}\;e^{\pm\nu\tau} = \omega_1e^{\pm\nu\tau_1} + \omega_2e^{\pm\nu\tau_2}\,,\\
		p_r\,r\pts*{r^2 - r^2_h} = \nu\pts*{\ell_{2\,+} - \ell_{1\,+}}\coth\frac{\nu(v^-_2 - v^-_1)}{2} + \nu\pts*{\ell_{2\,-} - \ell_{1\,-}}\coth\frac{\nu(v^+_2 - v^+_1)}{2}\,.
	\end{gathered}\label{eq:BTZcovariant}
\end{equation}
\end{resultframe}
The position and the radial momentum are \cref{eq:chartform} in the embedding coordinates of the BTZ chart, and $p_r = \Pi\cdot\partial_r X$ takes the form above because $\Pi\cdot X = 0$. They have the form of the global relations \cref{eq:globalcovariant}, with time and position exchanged and with hyperbolic functions in place of circular ones. For an equal-time pair, $v^\pm_2 - v^\pm_1 = \pm 2\Delta$ with $\Delta$ the half-separation, the radial momentum is again set by the difference of the corner energies $E_Q = \ell_{1\,+} + \ell_{2\,-}$ and $E_P = \ell_{2\,+} + \ell_{1\,-}$,
\begin{equation}
	p_r\,r\pts*{r^2 - r^2_h} = \nu\coth(\Delta\nu)\,(E_Q - E_P)\,.\label{eq:BTZradialET}
\end{equation}

\subsubsection{Scalar images}
As in the case of global $\operatorname{AdS}_3$, the scalar image of a pair is the set of bulk points that are null separated from its two corners. For a boundary point $a = (\tau_a, \xi_a)$, \cref{eq:BTZchart} gives
\begin{equation}
	z^2 - (x^+ - u^+_a)(x^- - u^-_a) = \frac{2}{\nu^2}e^{\nu(\xi+\xi_a)}\sq*{\cosh\pts*{\nu(\xi-\xi_a)} - \sqrt{1 - \frac{r^2_h}{r^2}}\cosh\pts*{\nu(\tau -\tau_a)}}\,,
\end{equation}
so the null condition is equivalent to
\begin{equation}
	\sqrt{1 - \frac{r^2_h}{r^2}} = \frac{\cosh \nu(\xi-\xi_a)}{\cosh\nu(\tau-\tau_a)}\,.\label{eq:BTZnull}
\end{equation}
Imposed at the two corners $P$ and $Q$, it gives the image in BTZ coordinates. Two cases occur, and we write the radicand on the left-hand side as
\begin{equation}
	g \equiv 1 - \frac{r^2_h}{r^2}\quad (r\;\text{real}),\qquad \tilde g = 1 + \frac{r^2_h}{\tilde r^2}\quad (r = \pm i\tilde r,\;\; \tilde r\in\bbR)\,.
\end{equation}
A real image has real $r>r_h$ and thus $g<1$. An image with imaginary Poincar\'e $z$ has imaginary radius, $r = \pm i\tilde r$ and then $\tilde g > 1$ instead of $g$ in \cref{eq:BTZnull}. Its $\tau$ and $\xi$ are real when $z^2 - x^+ x^- > 0$. The sign sectors are the signs of $(\ell_{1\,+}, \ell_{1\,-}, \ell_{2\,+}, \ell_{2\,-})$.

For $u_{1,2} = (\tau_0,\xi_c\mp \Delta)$, \cref{eq:BTZnull} at the two corners $P, Q$ gives $\tau = \tau_0$ and a relation between $r$ and $\xi$,
\begin{equation}
	\begin{aligned}
		(++++), (----), (+--+), (-++-) &: r\in\bbR,\quad &\sqrt g  = \frac{\cosh \nu(\xi-\xi_c)}{\cosh\Delta\nu},\\[.5\baselineskip]
		(++--), (--++) &: r = i\tilde r,\;\; \tilde r\in\bbR, \quad &\sqrt{\tilde g} = \frac{\cosh\nu(\xi-\xi_c)}{\cosh\Delta\nu}\,.
	\end{aligned}
\end{equation}
The first line is the RT geodesic of the interval in BTZ, which has $\absv{\xi - \xi_c} \leq \Delta$. It is the scalar image of the covariant map in the four sectors in which both corner momenta are timelike, and the on-shell map \cref{eq:BTZ-RT} gives the same curve. Its length reproduces the thermal $S_{\rm EE}$. The second line is a section at imaginary radius that lies outside the interval, \emph{i.e.} $\absv{\xi - \xi_c} > \Delta$. It is not part of $S_{\rm EE}$. It is reached when $\absv{\frac{\ell_{2\,-}}{\ell_{1\,+}}}$ is outside the interval $[e^{-2\Delta\nu}, e^{2\Delta\nu}]$. Inside that interval $z^2 - x^+x^- < 0$, so $e^{2\xi\nu} < 0$, and the point is not on this section. 

\begin{figure}[htbp]
	\centering
	\begin{minipage}[b]{.31\textwidth}\centering
		\begin{tikzpicture}[x=0.8cm,y=0.95cm]
			\draw[figaux] (-1.5708,-0.95)--(-1.5708,2.95);
			\draw[figaux] (1.5708,-0.95)--(1.5708,2.95);
			\draw[figaux,densely dotted] (0,-0.95)--(0,2.95);
			\draw[thick,figT] plot[domain=0.6:2.5416,samples=70] ({rad(asin(min(1,max(-1,cos(deg(\x))/cos(deg(0.6))))))},{\x});
			\node[figpt] at (1.5708,0.6) {};  \node[figlab,right] at (1.5708,0.6) {$u_2$};
			\node[figpt] at (1.5708,-0.6) {}; \node[figlab,right] at (1.5708,-0.6) {$u_1$};
			\node[figcorner] at (-1.5708,2.5416) {};
			\node[figlab,anchor=east,align=right] at (-1.62,2.5416) {antipode\\ of $u_1$};
			\fill[figT!60!black] (0,1.5708) circle (1.3pt);
			\node[figlab,below] at (-1.5708,-0.95) {$\phi_c+\pi$};
			\node[figlab,below] at (1.5708,-0.95) {$\phi_c$};
			\node[figlab,below] at (0,-0.95) {$\rho=0$};
			\draw[figaxis] (-2.05,-0.5)--(-2.05,0.4) node[above,figlab]{$\tau$};
		\end{tikzpicture}
		\figpanel{a}{global, timelike pair}
	\end{minipage}\hfill
	\begin{minipage}[b]{.32\textwidth}\centering
		\begin{tikzpicture}[x=1.25cm,y=1.6cm]
			\draw[figaxis] (-1.55,0)--(1.65,0) node[below,figlab,xshift=-8pt]{$\xi-\xi_c$};
			\draw[figaxis] (0,-1.1)--(0,1.3);
			\node[figlab,right] at (0.02,1.24) {$r_h/r$};
			\node[figlab,right] at (0.02,-1.02) {$r_h/\tilde r$};
			\draw[figaux,densely dotted] (-1.5,1)--(1.55,1);
			\node[figlabg,above] at (-0.95,1) {horizon};
			\draw[very thick,figO] plot[domain=-0.7:0.7,samples=71] ({\x},{sqrt(max(0,1-(cosh(\x)/cosh(0.7))^2))});
			\draw[thick,figO,figimag] plot[domain=0.7:1.17,samples=40] ({\x},{-sqrt(max(0,(cosh(\x)/cosh(0.7))^2-1))});
			\draw[thick,figO,figimag] plot[domain=0.7:1.17,samples=40] ({-\x},{-sqrt(max(0,(cosh(\x)/cosh(0.7))^2-1))});
			\node[figpt] at (-0.7,0) {}; \node[figlab,above left] at (-0.7,0) {$u_1$};
			\node[figpt] at (0.7,0) {};  \node[figlab,above right] at (0.7,0) {$u_2$};
			\path (0,-1.27); % Shared depth range for the two BTZ projections.
		\end{tikzpicture}
		\figpanel{b}{BTZ, equal-time pair}
	\end{minipage}\hfill
	\begin{minipage}[b]{.35\textwidth}\centering
		\begin{tikzpicture}[x=0.64cm,y=1.6cm]
			\draw[figaxis] (-3.3,0)--(3.5,0) node[below,figlab,xshift=-8pt]{$\tau-\tau_c$};
			\draw[figaxis] (0,-1.1)--(0,1.3);
			\draw[figaux,densely dotted] (-3.2,1)--(3.3,1);
			\node[figlabg,above] at (-1.9,1) {horizon};
			\draw[thick,figT] plot[domain=0.6:3.2,samples=80] ({\x},{sqrt(max(0,1-(cosh(0.6)/cosh(\x))^2))});
			\draw[thick,figT] plot[domain=0.6:3.2,samples=80] ({-\x},{sqrt(max(0,1-(cosh(0.6)/cosh(\x))^2))});
			\draw[thick,figO,figimag] plot[domain=-0.6:0.6,samples=41] ({\x},{-sqrt(max(0,(cosh(0.6)/cosh(\x))^2-1))});
			\node[figpt] at (-0.6,0) {}; \node[figlab,below left] at (-0.6,0) {$u_1$};
			\node[figpt] at (0.6,0) {};  \node[figlab,below right] at (0.6,0) {$u_2$};
			\path (0,-1.27); % Shared depth range for the two BTZ projections.
		\end{tikzpicture}
		\figpanel{c}{BTZ, timelike pair}
	\end{minipage}
	\caption{Scalar images in global $\operatorname{AdS}_3$ and in planar BTZ, for $\nu=1$. Colours and dashes are those of \cref{fig:images}. (a) Global $\operatorname{AdS}_3$, a pair at equal position with $\Theta=0.6$, in the plane through the centre that contains $\phi_c$ and $\phi_c+\pi$. The horizontal coordinate is $\arctan\sinh\rho$, with $\rho$ counted negative on the side $\phi_c+\pi$. The on-shell image \cref{eq:global-TEE} is one geodesic, from $u_2$ through the centre to the antipode of $u_1$. (b) Planar BTZ, an equal-time pair with $\Delta=0.7$, with the RT geodesic (solid) and the section with imaginary radius, $r=i\tilde r$, beyond the endpoints (dashed, drawn downwards). (c) Planar BTZ, a pair at equal position with $T_0=0.6$, with the real branches reached by the on-shell map \cref{eq:BTZ-TEE}, which approach the horizon at early and late times (teal), and the section with imaginary radius that joins $u_1$ and $u_2$ (dashed). Panels (b) and (c) share the vertical scale of (b), $r_h/r$ upwards and $r_h/\tilde r$ downwards.}
	\label{fig:btz}
\end{figure}
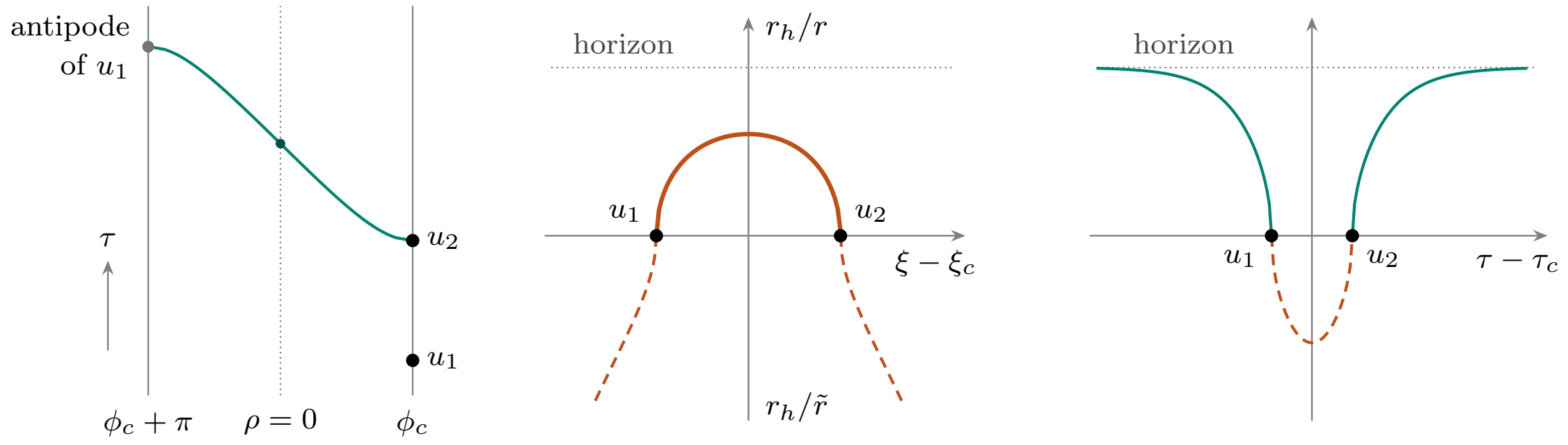

For $u_{1,2} = (\tau_c \mp T_0, \xi_c)$, the null condition at the two corners gives $\xi = \xi_c$ and 
\begin{equation}
	\begin{aligned}
		\text{on-shell map}&: r\in \bbR,\quad &\sqrt g = \frac{\cosh T_0 \nu}{\cosh \nu(\tau-\tau_c)}\,,\\[.5\baselineskip]
	(-+-+), (+-+-)&: r = \mp i\tilde r,\;\; \tilde r\in \bbR,\quad &\sqrt{\tilde g} = \frac{\cosh T_0\nu}{\cosh \nu(\tau-\tau_c)}\,.
	\end{aligned}
\end{equation}
The first line is the real curve of \cref{eq:BTZ-TEE}. In the exterior it has two branches with $\absv{\tau-\tau_c} > T_0$, one from $u_2$ to the future horizon and one from $u_1$ to the past horizon, and it continues in the interiors to $r=0$. Its length gives only $\Re S_{\rm TEE}$, and its exterior parts alone give $\Re S_{\rm TEE} - \frac{cT_0\nu}{3}$. It is reached by the on-shell map. It is not a scalar image of the covariant map in any sign sector. Off shell it belongs to $\mathsf M'$. The second line is the scalar image of the covariant map for this pair at $\absv{\tau-\tau_c} < T_0$ in its two sectors $(-+-+)$ and $(+-+-)$ with $\tilde r > 0$. It is the section at imaginary radius that joins $u_1$ and $u_2$, and its length gives the whole of the thermal $S_{\rm TEE}$. The imaginary part is $\frac{\pi c}{6}$ in $(-+-+)$, and $-\frac{\pi c}{6}$ in $(+-+-)$. \Cref{fig:btz} draws these images together with the corresponding ones in global $\operatorname{AdS}_3$.

For two boundary points separated by $\delta \tau$ and $\delta\xi$, with the thermal cutoff $\epsilon$ at both points, the regulated length is the logarithm of 
\begin{equation}
	-\frac{(u^+_1 - u^+_2)(u^-_1- u^-_2)}{\epsilon_1 \epsilon_2} = \frac{4}{\nu^2 \epsilon^2}\sinh\frac{\nu(\delta\xi + \delta\tau)}{2}\sinh\frac{\nu(\delta\xi - \delta\tau)}{2}\,,
\end{equation}
where $\epsilon_{1,2} = \epsilon e^{\nu\xi_{1,2}}$ are the Poincar\'e cutoffs at the two points. For $\delta\tau =0$, $\delta\xi = 2\Delta$ and for $\delta\tau = 2T_0$, $\delta\xi =0$ this gives with $\nu = \frac{2\pi}{\beta_T}$,
\begin{equation}
	S_{\rm EE} = \frac c3\log\sq*{\frac{\beta_T}{\pi\epsilon}\sinh\frac{2\pi\Delta}{\beta_T}},\qquad S_{\rm TEE} = \frac c3\log\sq*{\frac{\beta_T}{\pi\epsilon}\sinh\frac{2\pi T_0}{\beta_T}}\pm\frac{i\pi c}{6}\,.
\end{equation}

\subsubsection{Two-sided and compact BTZ}\label{subsubsec:compact2sided}
\begin{figure}[htbp]
	\centering
	\begin{minipage}[b]{.47\textwidth}\centering
		\begin{tikzpicture}[scale=1.35]
			\fill[figfloor] (0,0)--(1.7,1.7)--(1.7,-1.7)--cycle;
			\fill[figfloor] (0,0)--(-1.7,1.7)--(-1.7,-1.7)--cycle;
			\draw[figT,line width=.8pt] (-1.7,1.7)--(1.7,-1.7);
			\draw[figB,line width=.8pt] (-1.7,-1.7)--(1.7,1.7);
			\draw[figaxis] (-1.85,0)--(1.95,0) node[right,figlab]{$X$};
			\draw[figaxis] (0,-1.8)--(0,1.95) node[above,figlab]{$T$};
			\draw[black!55,line width=.5pt] plot[domain=-1.1:1.1,samples=40] ({cosh(\x)},{sinh(\x)});
			\draw[black!55,line width=.5pt] plot[domain=-1.1:1.1,samples=40] ({-cosh(\x)},{sinh(\x)});
			\draw[figaux,figflow] ({cosh(-0.75)},{sinh(-0.75)})--({cosh(-0.7)},{sinh(-0.7)});
			\draw[figaux,figflow] ({-cosh(-0.75)},{sinh(-0.75)})--({-cosh(-0.7)},{sinh(-0.7)});
			\draw[thick,densely dashed] (-1.1276,0.5211)--(1.1276,0.5211);
			\node[figpt] at (1.1276,0.5211) {};  \node[figlab,right] at (1.15,0.56) {$u_R$};
			\node[figpt] at (-1.1276,0.5211) {}; \node[figlab,left] at (-1.15,0.56) {$u_L$};
			\node[figlab,anchor=west] at (1.2,-0.62) {$t_R$};
			\node[figlab,anchor=east] at (-1.2,-0.62) {$t_L$};
			\node[figlab,anchor=south east,inner sep=1.5pt] at (1.50,1.65) {$u^-=0$};
			\node[figlab,anchor=south west,inner sep=1.5pt] at (-1.50,1.65) {$u^+=0$};
			\node[figcorner] at (0,0) {};
		\end{tikzpicture}
		\figpanel{a}{boundary}
	\end{minipage}\hfill
	\begin{minipage}[b]{.5\textwidth}\centering
		\begin{tikzpicture}[scale=2.0]
			\fill[figfloor] (-0.5211,0) rectangle (0.5211,1.45);
			\draw[figaxis] (-1.4,0)--(1.5,0) node[right,figlab]{$X$};
			\draw[figaxis] (0,0)--(0,1.6) node[above,figlab]{$z$};
			\draw[figT,line width=.8pt] (-0.5211,0)--(-0.5211,1.45);
			\draw[figB,line width=.8pt] (0.5211,0)--(0.5211,1.45);
			\draw[very thick,figO] (1.1276,0) arc (0:180:1.1276);
			\draw[figO!55,line width=.6pt] (1,0) arc (0:180:1);
			\fill[figO!60!black] (-0.5211,1) circle (1.2pt) (0.5211,1) circle (1.2pt);
			\node[circle,draw=figO!60!black,fill=white,line width=.6pt,inner sep=0pt,minimum size=3.2pt] at (0,1) {};
			\node[figpt] at (1.1276,0) {};  \node[figlab,below] at (1.1276,-0.02) {$u_R$};
			\node[figpt] at (-1.1276,0) {}; \node[figlab,below] at (-1.1276,-0.02) {$u_L$};
			\node[figlab,anchor=south] at (-0.5211,1.45) {$x^+=0$};
			\node[figlab,anchor=south] at (0.5211,1.45) {$x^-=0$};
			\node[figlab,fill=figfloor,inner sep=1.3pt] at (0,0.35) {interior};
		\end{tikzpicture}
		\figpanel{b}{the slice of the pair}
	\end{minipage}
	\caption{A pair with one point on each side of the two-sided planar BTZ black hole, \cref{eq:leftBTZ}, in Poincar\'e coordinates. (a) The right and left boundaries are the two Rindler wedges of the boundary plane (grey), with the times $t_R$ and $t_L$ running along the hyperbolas. A pair at equal $\xi$ and $t_L=t_R=t_b$ is an equal-time pair in Poincar\'e time (dashed line). (b) Its scalar image lies on a semicircle at constant $T$ (thick, for $\nu t_b=0.5$). The future horizons $x^+=0$ and $x^-=0$ cut this slice along the two vertical lines, and the geodesic crosses them and passes through the future interior between them (grey). The thin pale semicircle is the image for $t_b=0$, drawn in the same projection. Its slice is $T=0$, where the two horizons coincide on the bifurcation line, and its top (open dot) lies on that line.}
	\label{fig:twosided}
\end{figure}
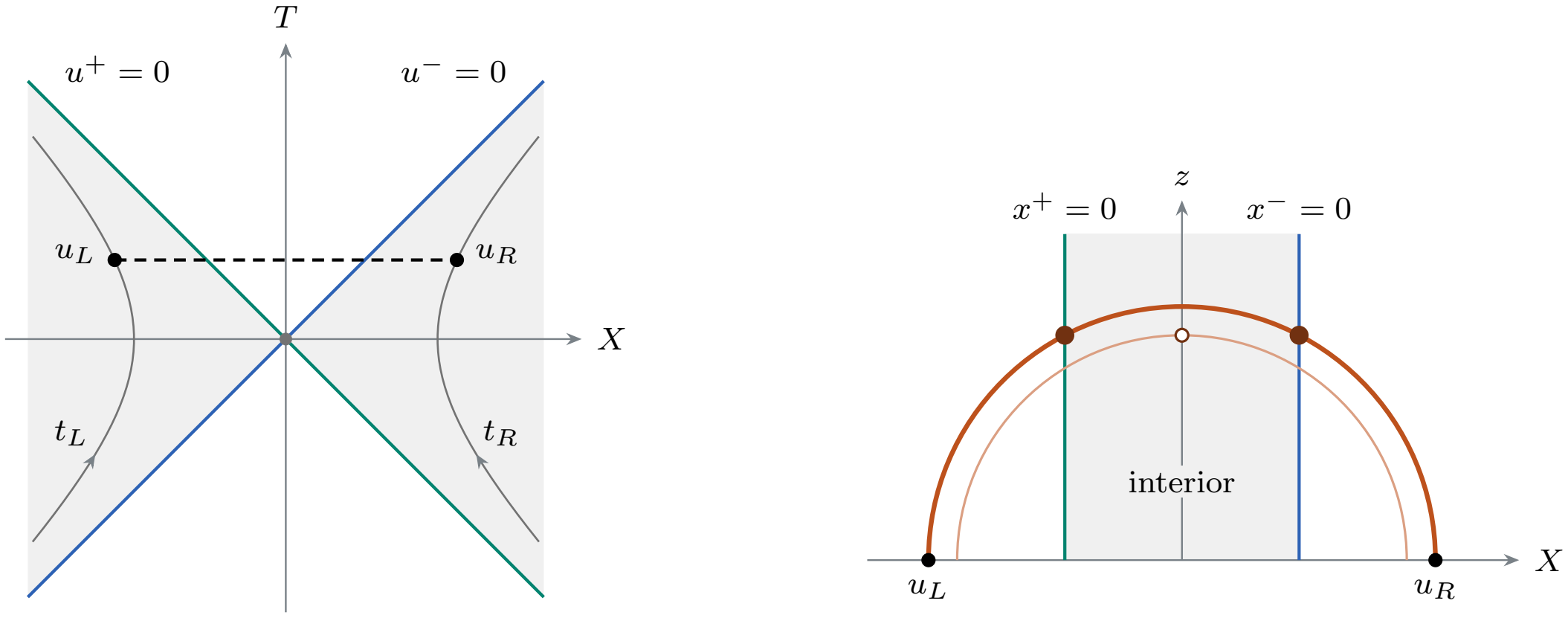

Points on the left boundary of the two-sided black hole~\cite{Maldacena:2001kr} correspond to the left Rindler wedge $x^+ < 0 < x^-$. With $t_L$ denoting the \emph{left} time, increasing towards the future, 
\begin{equation}
	u^+_L = -\frac{e^{\nu(\xi-t_L)}}{\nu},\qquad u^-_L = \frac{e^{\nu(\xi+t_L)}}{\nu}\,,\label{eq:leftBTZ}
\end{equation}
which is \cref{eq:BTZbdy} with $u^\pm \to -u^\pm$ and $\tau \to -t_L$. A forward step of the \emph{right} time is the Poincar\'e boost $u^\pm \to e^{\pm\nu\delta t}u^\pm$ of a right point, and a forward step of the left time is the opposite boost of a left point. The momenta of a left point are defined by the cotangent lift of \cref{eq:leftBTZ} and there $u^+_L$ depends on $\xi - t_L$ and $u^-_L$ on $\xi + t_L$. A pair with one point on each side is a spacelike pair in Poincar\'e coordinates, and its scalar image under the covariant map lies on the geodesic through the Einstein--Rosen (ER) bridge~\cite{Hartman:2013qma}. For a left and right point at the same $\xi$ and at $t_L = t_R = t_b$, 
\begin{equation}
	u_L = \frac{e^{\nu\xi}}{\nu}\pts{-e^{-\nu t_b}, e^{\nu t_b}},\qquad u_R = \frac{e^{\nu\xi}}{\nu}\pts{e^{\nu t_b}, -e^{-\nu t_b}}\,.
\end{equation}
This is an equal-time Poincar\'e pair at $T = e^{\nu\xi}\frac{\sinh \nu t_b}{\nu}$ with centre $X=0$ and half-length $e^{\nu\xi}\frac{\cosh \nu t_b}{\nu}$. Its geodesic stays at this constant $T$. Each exterior has its own future horizon. For the right exterior, $x^+ > 0 > x^-$, it is the null plane $x^- = 0$, and for the left exterior, $x^+ < 0 < x^-$, it is the null plane $x^+ = 0$. The future interior, $x^{\pm} > 0$, lies between the two. For $t_b > 0$, the geodesic leaves the right boundary, crosses $x^- = 0$ at $X = T$, passes through the future interior, and crosses $x^+ = 0$ at $X = -T$ into the left exterior. Both crossings are at the depth $z = \frac{e^{\nu\xi}}{\nu}$. For $t_b < 0$ the same holds with the two past horizons. \Cref{fig:twosided} shows the pair and its geodesic.

The two horizons $x^+ = 0$ and $x^- = 0$ meet on the bifurcation line, the $z$ axis $T = X = 0$. The dilatation $\xi \to \xi + \operatorname{const.}$ has four fixed points on the boundary, $(u^+, u^-) \in \sets{0,\infty}\times \sets{0,\infty}$, on the compactified lightcone axes. At fixed right boundary time, $\xi \to -\infty$ gives $(0,0)$ and $\xi \to +\infty$ gives $(\infty, \infty)$. The mixed fixed points are limits along the null directions. The bifurcation line is $\Gamma(u_1, u_2)$ for the bilocal placed at the origin $(0, 0)$ and at infinity $(\infty, \infty)$, whose corners are the other two fixed points. It is the scalar image of that bilocal under the covariant map. 

The BTZ black hole with compact $\xi\sim \xi + 2\pi$ is the quotient by the dilatation \mbox{$(T, X, z) \to e^{2\pi \nu}(T, X, z)$}~\cite{Banados:1992wn,Banados:1992gq}. The dilatation generator $L_0 + \bar L_0$ contains no $p_\theta$ term so the covariant map commutes with it at all spins and descends to the quotient. On the quotient the two endpoints do not fix how many times the pair winds around the circle. A boundary point of the compact black hole is a class of points of the plane, $u^\pm \sim e^{2\pi\nu n}u^\pm$ with $n$ an integer, since $\xi\to \xi+2\pi$ multiplies $u^+$ and $u^-$ by $e^{2\pi\nu}$. A bilocal on the quotient therefore has the lifts $(u_1, e^{2\pi\nu n}u_2)$ to the plane, one for each $n$. A common dilatation of both points is the identification itself and gives nothing new. Each lift is a bilocal of planar BTZ, and the covariant map sends the lift with label $n$ to the geodesic that winds $n$ times around the horizon. The horizon itself is the closed geodesic obtained from the bilocal at the fixed points of the dilatation. The entropy of a boundary interval is given by the length of the shortest extremal curve, or set of curves, that is homologous to the interval~\cite{Hubeny:2007xt,Wall:2012uf}. Besides the geodesic of the interval itself, the candidates include the geodesic of the complementary interval taken together with the horizon. For a large interval the image of the bilocal at its endpoints, with the winding of the interval, is the connected geodesic, which is the causal information surface~\cite{Hubeny:2012wa}, while the entropy is computed by the geodesic of the complement together with the horizon. The compact black hole thus distinguishes the two surfaces, which coincide for an interval in the vacuum, and the choice between them is made by homology and minimization, which are not part of the map. The covariant map is kinematical. For planar BTZ the thermal state on the line is conformal to the vacuum, so the collective background and the propagator transport as well. For compact BTZ the Euclidean boundary is a torus and the bilocal propagator contains a sum over the copies of a point along both cycles, so a bilocal map onto a genuine black hole requires bilocal dynamics whose thermal saddle is BTZ. For a free model, this is not expected. 

\subsubsection{Probing the horizon}
The horizon of planar BTZ is not at infinity. In Poincar\'e coordinates, which play the role of Kruskal coordinates, it consists of the null planes $x^+ = 0$ and $x^- = 0$. The bilocal sees it in the following ways.
\begin{itemize}
	\item Every on-shell (L,R) ray from the right boundary crosses the future horizon $x^- = 0$ at the finite value
	\begin{equation}
		\zeta_h = -u^-_2 e^y = \frac{1}{\nu}\sqrt{\frac{\ell_{2\,-}}{\ell_{1\,+}}}e^{\nu\frac{v^+_1 - v^-_2}{2}}\,.
	\end{equation}
	In the equal-position gauge the image reaches the future and the past horizon exactly at the two thresholds of \cref{eq:BTZ-TEEranges}. The horizon is a definite locus in the bilocal phase space.
	\item The full covariant image of a one-sided thermal bilocal, over all momenta and spins in the real sector, extends across the future and the past horizon into the two interiors and no image point lies in the left exterior. For two points of the right exterior, $u^+_a > 0 > u^-_a$, and momenta of a common sign, \cref{eq:chiralcentre} gives $\mathcal X^+ > 0 > \mathcal X^-$ and shifts $x^\pm - \mathcal X^\pm$ of equal sign, whereas a point of the left exterior, $x^+ < 0 < x^-$, would need shifts of opposite signs. The map is smooth across the horizon. At nonzero spin these are the canonical positions, which are not covariant.
	\item The scalar RT image stays outside. Its deepest point is at 
	\begin{equation}
		\frac{r_{\rm min}}{r_h} = \coth(\Delta\nu)\,,
	\end{equation}
	by \cref{eq:BTZ-RT} at $\xi = \xi_c$, and it approaches the horizon exponentially as $\Delta$ grows. The horizon then appears through the extensive part $\frac{c\Delta\nu}{3}$ of $S_{\rm EE}$.
	\item The bifurcation line is the scalar image of the bilocal at the origin and at infinity, two fixed points of the dilatation. The image of a two-sided pair crosses the horizons, the future ones for $t_L + t_R > 0$ and the past ones for $t_L + t_R < 0$, and it meets the bifurcation line if and only if $t_L + t_R = 0$.
\end{itemize}

%%%%%%%%%%%%%%%%%%%%%%%%%%%%%%%%%%%%%%%%%%%%%%%%%%%%%%%%%%%
%%%%%%%%%%%%%%%%%%%%%%%%%%%%%%%%%%%%%%%%%%%%%%%%%%%%%%%%%%%
\section{Other patches of de Sitter space}
\label{sec:dS}
%%%%%%%%%%%%%%%%%%%%%%%%%%%%%%%%%%%%%%%%%%%%%%%%%%%%%%%%%%%
On a Euclidean boundary the construction of the bilocal maps gives real maps to $\operatorname{dS}_3$, with the $\operatorname{CFT}_2$ on future infinity $\mathcal I^+$~\cite{Strominger:2001pn}. The conformal group $SO(1,3)$ of the plane is the isometry group of $\operatorname{dS}_3$, and the maps follow from matching the generators of the two, as for $\operatorname{AdS}_3$, without analytic continuation. In the companion paper~\cite{PaperI} we gave them on the planar patch. Here we transport them to global $\operatorname{dS}_3$, to the future wedge of a static patch and to Schwarzschild--de Sitter space. We first recall the two maps and the part of the pseudo entropy that each reproduces. The pseudo entropy is the counterpart of the entanglement entropy for a transition matrix between two states. It is complex in general, and it replaces the holographic entanglement entropy in $\operatorname{dS}_3$~\cite{Doi:2022iyj,Doi:2023zaf}.

\subsection{The two maps to dS\textsubscript{3}}\label{subsec:dSconv}
We set the $\operatorname{dS}$ radius to unity. On the planar patch
\begin{equation}
	\dx s^2 = \frac{-\dx \eta^2 + \dx x \dx \bar x}{\eta^2},\qquad x = x_\parallel - i x_\perp\,,
\end{equation}
with $\mathcal I^+$ at $\eta = 0$. The momenta conjugate to $(x, \bar x, \eta)$ are $(p, \bar p, -p^0)$, and the spin pair is again $(\theta, p_\theta)$. The embedding coordinates, with $-(X^0)^2 + \sum_i(X^i)^2  = 1$, are
\begin{equation}
	X^0 = \frac{1 - \eta ^2 + x\bar x}{2\eta},\qquad X^1 = \frac{x_\parallel}{\eta},\qquad X^2 = \frac{x_\perp}{\eta},\qquad X^3 = \frac{1 + \eta^2 - x\bar x}{2\eta}\,.\label{eq:deSitterEmbedding}
\end{equation}
The coordinates of $\mathcal I^+$ are $w = w_\parallel - iw_\perp$ and $\bar w = w_\parallel + i w_\perp$, the limits of $x$ and $\bar x$ as $\eta\to 0$. A boundary point $a$ is represented by the null vector
\begin{equation}
	U_a\propto \pts{1 + w\bar w, 2w_\parallel, 2w_\perp, 1 - w\bar w}\,,
\end{equation}
and the geodesics $G(a,b)$ and $\Gamma(a,b)$ are defined as in \cref{eq:nullgeodesic,eq:Gammageodesic}. A bilocal is a pair of points $(w_a, \bar w_a)$ with momenta $(k_a, \bar k_a)$ and separation $\Delta = w_2 - w_1$. Its generators are $L_n = \sum_a k_a w_a^{n+1}$ and $\bar L_n = \sum_a \bar k_a \bar w_a^{n+1}$. By real data we mean
\begin{equation}
	\bar w_a = w^\ast_a,\qquad \bar k_a = k^\ast_a\,,\label{eq:dSreality}
\end{equation}
and we also use analytically continued momenta, for which $k_a$ and $\bar k_a$ are real and independent. A sign sector is then the four signs of $(k_1, \bar k_1, k_2, \bar k_2)$. The corners $P = (w_2, \bar w_1)$ and $Q = (w_1, \bar w_2)$ do not obey $\bar w = w^\ast$, so they are points of the complexified plane. For two real points $w_{1,2} = x_c\mp R$,
\begin{equation}
	P = (w_\parallel = x_c, w_\perp = iR),\qquad Q = (w_\parallel = x_c, w_\perp = -iR)\,.\label{eq:dScomplexcorners}
\end{equation}
The roots are $\alpha = \sqrt{k_1}$ and $\beta = \sqrt{k_2}$, with $\sqrt{\bar k_a} = \pts{\sqrt{k_a}}^\ast$ on real data. The bulk generators are \cref{eq:bulkconformalgen} with the substitution $(x^+, x^-, z, p_+, p_-, p_z, p_\theta) \to (x, \bar x, \eta, p, \bar p, -p^0, ip_\theta)$, so that $W^2 = 4p\bar p - (p^0)^2$ and the weights are $h = \frac12(W\eta + ip_\theta)$ and $\bar h = \frac12(W\eta - ip_\theta)$. Lengths are converted into entropies with
\begin{equation}
	S_{\rm GH} = \frac{2\pi}{4G} = \frac{\pi c_{\rm dS}}{3},\qquad c_{\rm dS} = \frac{3}{2G}\,,\label{eq:deSitterEntropy}
\end{equation}
where $S_{\rm GH}$ is the Gibbons--Hawking entropy~\cite{Gibbons:1977mu}.

On real data the matching of the generators has a family of real solutions with a spacelike bulk momentum, related by the flow of a function of the weights, and for two of them, up to a half turn of the flow, the scalar image of a fixed pair lies on a geodesic~\cite{PaperI}.
\begin{resultframe}
A bilocal of the Euclidean plane with points $w_1, w_2$ and momenta $k_1, k_2$, on real data $\bar w_a = w_a^\ast$ and $\bar k_a = k_a^\ast$, goes to the particle of $\operatorname{dS}_3$ at $(x, \bar x, \eta)$ with momenta $(p, \bar p, -p^0)$ and spin variables $(\theta, p_\theta)$ given by
\begin{equation}
	\begin{gathered}
		p = k_1 + k_2\,,\qquad \theta = 2\Im\tan^{-1}\sqrt{\frac{k_2}{k_1}}\,,\qquad p_\theta = 2\Im\pts*{\Delta\sqrt{k_1k_2}}\,,\\
		x = \frac{k_1w_1 + k_2w_2 + \frac12\eta p^0}{k_1+k_2}\,,
	\end{gathered}\label{eq:dScommon}
\end{equation}
with $\Delta = w_2 - w_1$, $\bar p = p^\ast$ and $\bar x = x^\ast$. The horizon map and the observer map differ in $p^0$, $W$ and the time $\eta$,
\begin{align}
	\mathsf M_{\rm hor}\quad & p^0 = 2\pts*{\absv{k_1} - \absv{k_2}},\quad W = 4\Re\pts*{\sqrt{k_1}\,\sqrt{k_2}^{\,\ast}},\quad \eta = \frac{2\Re\pts*{\Delta\sqrt{k_1k_2}}}{W}\,,\label{eq:mapD}\\
	\mathsf M_{\rm obs}\quad & p^0 = 4\Re\pts*{\sqrt{k_1}\,\sqrt{k_2}^{\,\ast}},\quad W = 2\pts*{\absv{k_2} - \absv{k_1}},\quad \eta = \frac{2\Re\pts*{\Delta\sqrt{k_1k_2}}}{W}\,.\label{eq:mapDperp}
\end{align}
Both have the weights $h = \Delta\sqrt{k_1k_2}$ and $\bar h = h^\ast$, and a spacelike bulk momentum. For a pair with zero spin the image of the horizon map lies on the bifurcation circle $\Gamma(P,Q)$ of the static patch defined by the two points, and that of the observer map on the worldlines $\Gamma(w_1, w_2)$ of its observers.
\end{resultframe}
The two maps are also continuations of maps to $\operatorname{AdS}_3$. The horizon map is the exchanged map $\mathsf M_\sigma$, the momentum-space map of~\cite{deMelloKoch:2018ivk}, read with these data, and the observer map is the primed map $\mathsf M'$ read with the same data, up to a constant in $\theta$. The horizon map sends real points and real momenta of the Euclidean boundary to real points of Lorentzian $\operatorname{dS}_3$, with a spacelike bulk momentum. Its scalar image lies on $\Gamma(P,Q)$, the geodesic anchored at the complexified corners. For $w_{1,2} = x_c\mp R$ this is the curve
\begin{equation}
	x_\parallel = x_c,\qquad \eta^2 - x_\perp^2 = R^2\,,\label{eq:dScurve}
\end{equation}
the intersection of the past lightcones of $w_1$ and $w_2$. Its part at $\eta > 0$ is an open half of a great circle of the hyperboloid, of proper length $\pi$ for every $R$, and for $R=1$ it is half of the bifurcation circle of the horizon of a static patch. With Euclidean momenta the image is
\begin{equation}
	x_\parallel = x_c,\qquad x_\perp = R\tan\varphi_k,\qquad \eta = R\sec\varphi_k\,,\qquad \varphi_k = \arg k_1\,,\label{eq:dSangle}
\end{equation}
and $\dx s = \absv{\dx\varphi_k}$, so that the angle $\varphi_k\in\pts*{-\frac\pi2,\frac\pi2}$ plays the role that the corner rapidity plays in \cref{eq:RTrapidity}. The length $\pi$ gives the real part $\frac{\pi}{4G} = \frac{\pi c_{\rm dS}}{6} = \frac12 S_{\rm GH}$ of the pseudo entropy, without a cutoff. With analytically continued momenta the image moves to the sections of \cref{eq:dScurve} with imaginary $x_\perp$, which join the complexified corners or leave them. Their lengths, regulated at $\absv\eta = \epsilon$ at the corners, are $\pm 2i\log\frac{2R}{\epsilon}$ at leading order, and together with the real section they give
\begin{equation}
	S = \frac{\pi c_{\rm dS}}{6}\pm i\frac{c_{\rm dS}}{3}\log\frac{2R}{\epsilon}\,,\label{eq:pseudoentropy}
\end{equation}
which has the form of the pseudo entropy of~\cite{Doi:2022iyj, Doi:2023zaf}. The sign of the imaginary part is not fixed by the map.

The observer map is obtained from the horizon map by the flow of $h+\bar h$ through a quarter turn. Its scalar image lies on $\Gamma(w_1,w_2)$, the geodesic that ends on the two points,
\begin{equation}
	x_\perp = 0\,,\qquad x_\parallel - x_c = R\coth y,\qquad \eta = R\operatorname{csch} y\,,\qquad e^y = \frac{\sqrt{\bar k_2}}{\sqrt{k_1}}\,.\label{eq:dSobserverimage}
\end{equation}
Its real section consists of the worldlines of the static-patch observers that end at $w_1$ and $w_2$, which are the timelike geodesics of~\cite{Doi:2022iyj, Doi:2023zaf}. The two worldlines are joined by a section at complex momenta, the connector, of real length $\pi$. With the cutoff at the two points each worldline contributes an imaginary length $\pm i\log\frac{2R}{\epsilon}$, and the connector contributes the real part, so that \cref{eq:pseudoentropy} is reproduced. The conformal group does not choose between the two maps.

The two maps are transported as in \cref{subsec:transport}. The boundary is Euclidean, the change of coordinates on $\mathcal I^+$ is holomorphic, $w = f(w')$, and the cotangent lift is $k' = kf'(w')$, which preserves the reality condition \cref{eq:dSreality}.

\subsection{Global dS\textsubscript{3}}\label{subsubsec:globaldS}
In global $\operatorname{dS}_3$ future infinity is a sphere, and the scalar image of the horizon map completes to a whole great circle of the hyperboloid. The global coordinates are 
\begin{equation}
	X^0 = \sinh t,\qquad (X^1, X^2, X^3) = \cosh t\,\hat n,\quad \hat n \in S^2\,.
\end{equation}
Future infinity is the sphere, reached from the plane by the inverse stereographic projection, 
\begin{equation}
	\hat n = \frac{(2w_\parallel, 2w_\perp, 1 - w\bar w)}{1+w\bar w}\,.
\end{equation}
A point of $\mathcal I^+$ is represented by the null vector $U_a = (1, \hat n_a)$, and 
\begin{equation}
	X\cdot U_a = 0\Longleftrightarrow \tanh t = \hat n\cdot \hat n_a\,.
\end{equation}
Take two points $\hat n_{1,2} = \cos\Theta\,\hat m\mp \sin\Theta\,\hat\mu$ at angle $2\Theta$, with $\Theta \in \pts*{0 , \frac\pi 2}$, where $\hat m$ is the midpoint direction and $\hat\mu$ a unit vector orthogonal to it. Let $\hat e$ denote the unit vector orthogonal to both $\hat m$ and $\hat \mu$. The scalar image of the horizon map is the curve
\begin{equation}
	\hat n = \cos\psi\, \hat m + \sin\psi\,\hat e,\qquad \tanh t = \cos\Theta\cos\psi,\quad \psi\in[0,2\pi)\,.\label{eq:dSgreatcircle}
\end{equation}
This is the whole great circle, of length $2\pi$ (\cref{fig:dSglobal}). For antipodal endpoints the two null conditions give $t= 0$ and $\hat n\cdot \hat n_1 = 0$, which is again a great circle. With Euclidean momenta, in a plane chart in which both endpoints are finite and separated along the real axis, one open half of the circle is reached for $\Re k_a > 0$ and the other for $\Re k_a < 0$. The former half always has $\eta > 0$. It is the half in the expanding Poincar\'e patch, and the latter half consists of antipodal points. The two points between them, where $\Re k_a = 0$ and $W = 0$, are not in the chart of the map. They are regular points of the embedding space and are reached as limits, and thus the full circle is the completion of the image. For two points $x_c \mp R$ of the plane with the arc-length parameter $\varphi_k$ of \cref{eq:dSangle},
\begin{equation}
	\sinh t = \frac{1 + x_c^2 - R^2}{2R}\cos\varphi_k\,,
\end{equation}
so the half with $\Re k_a > 0$ is the half with $t> 0$ if and only if $R^2 < 1 + x^2_c$.

\begin{figure}[htbp]
	\centering
	\begin{minipage}[b]{.44\textwidth}\centering
		% the three coordinates are the components along \hat\mu, \hat e, \hat m, seen from the direction with azimuth 25 and elevation 20 degrees
		\begin{tikzpicture}[x={(1.3595cm,-0.2168cm)},y={(0cm,1.4095cm)},z={(-0.6339cm,-0.4650cm)}]
			\fill[figfloor] (0,0,0) circle[radius=1.5cm];
			\draw[black!60] (0,0,0) circle[radius=1.5cm];
			% great circle through the two points, front and back
			\draw[figaux] plot[domain=-65:115,samples=60] ({sin(\x)},0,{cos(\x)});
			\draw[figaux,densely dotted] plot[domain=115:295,samples=60] ({sin(\x)},0,{cos(\x)});
			% directions of the image: front and back parts of the half with t>0 and of the half with t<0
			\draw[figT!45,line width=.6pt] plot[domain=111.88:270,samples=60] (0,{sin(\x)},{cos(\x)});
			\draw[figT,line width=.6pt] plot[domain=90:111.88,samples=20] (0,{sin(\x)},{cos(\x)});
			\draw[figT!45,line width=1.4pt] plot[domain=-90:-68.12,samples=20] (0,{sin(\x)},{cos(\x)});
			\draw[figT,line width=1.4pt] plot[domain=-68.12:90,samples=60] (0,{sin(\x)},{cos(\x)});
			\draw[line width=1.3pt] plot[domain=-45:45,samples=40] ({sin(\x)},0,{cos(\x)});
			\node[figpt] at ({-sin(45)},0,{cos(45)}) {}; \node[figlab,anchor=north east,inner sep=2pt] at ({-sin(45)},0,{cos(45)}) {$\hat n_1$};
			\node[figpt] at ({sin(45)},0,{cos(45)}) {};  \node[figlab,anchor=north west,inner sep=2pt] at ({sin(45)},0,{cos(45)}) {$\hat n_2$};
			\node[figcorner] at (0,0,1) {}; \node[figlab,anchor=north east,inner sep=2.5pt] at (0,0,1) {$\hat m$};
			\node[figcorner] at (0,1,0) {}; \node[figlab,anchor=south west,inner sep=2pt] at (0,1,0) {$\hat e$};
			\node[circle,fill=figT!60!black,inner sep=0pt,minimum size=3.4pt] at (0,{sin(40)},{cos(40)}) {};
			\node[figlab,anchor=west,inner sep=3pt] at (0,{sin(20)},{cos(20)}) {$\psi$};
			\node[figlab,anchor=east,inner sep=3pt] at (0,{sin(50)},{cos(50)}) {$t>0$};
			\node[figlab,anchor=west,inner sep=3pt] at (0,{sin(192)},{cos(192)}) {$t<0$};
		\end{tikzpicture}
		\figpanel{a}{the directions on $\mathcal I^+$}
	\end{minipage}\hfill
	\begin{minipage}[b]{.54\textwidth}\centering
		% the coordinates are (X\cdot\hat m, X\cdot\hat e, X^0); the depth axis \hat e is drawn upwards, shortened by the factor 0.32
		\begin{tikzpicture}[x={(1.05cm,0cm)},y={(0cm,0.336cm)},z={(0cm,1.05cm)}]
			\fill[figfloor] plot[domain=-1.3:1.3,samples=30] ({-sqrt(1+0.8976*\x*\x)},{-0.32*\x},{\x})
			--plot[domain=194.69:-14.69,samples=60] ({1.6401*cos(\x)},{1.6401*sin(\x)},1.3)
			--plot[domain=1.3:-1.3,samples=30] ({sqrt(1+0.8976*\x*\x)},{-0.32*\x},{\x})
			--plot[domain=374.69:165.31,samples=60] ({1.6401*cos(\x)},{1.6401*sin(\x)},-1.3)--cycle;
			\draw[black!60] plot[domain=-1.3:1.3,samples=30] ({-sqrt(1+0.8976*\x*\x)},{-0.32*\x},{\x});
			\draw[black!60] plot[domain=-1.3:1.3,samples=30] ({sqrt(1+0.8976*\x*\x)},{-0.32*\x},{\x});
			\draw[black!60] plot[domain=0:360,samples=90] ({1.6401*cos(\x)},{1.6401*sin(\x)},1.3);
			\draw[black!60] plot[domain=165.31:374.69,samples=60] ({1.6401*cos(\x)},{1.6401*sin(\x)},-1.3);
			\draw[black!60,densely dotted] plot[domain=14.69:165.31,samples=40] ({1.6401*cos(\x)},{1.6401*sin(\x)},-1.3);
			\draw[figaux] plot[domain=180:360,samples=50] ({cos(\x)},{sin(\x)},0);
			\draw[figaux,densely dotted] plot[domain=0:180,samples=50] ({cos(\x)},{sin(\x)},0);
			% the image for Theta = 45: (cos u / sin Theta, sin u, cot Theta cos u), with u the arc length; it is in front for 162.26 < u < 342.26
			\draw[figT!45,line width=.6pt] plot[domain=90:162.26,samples=30] ({1.4142*cos(\x)},{sin(\x)},{cos(\x)});
			\draw[figT!45,line width=1.4pt] plot[domain=-17.74:90,samples=40] ({1.4142*cos(\x)},{sin(\x)},{cos(\x)});
			\draw[figT,line width=.6pt] plot[domain=162.26:270,samples=40] ({1.4142*cos(\x)},{sin(\x)},{cos(\x)});
			\draw[figT,line width=1.4pt] plot[domain=-90:-17.74,samples=30] ({1.4142*cos(\x)},{sin(\x)},{cos(\x)});
			\node[circle,draw=figT!45,fill=white,line width=.6pt,inner sep=0pt,minimum size=3.6pt] at (0,1,0) {};
			\node[circle,draw=figT,fill=white,line width=.6pt,inner sep=0pt,minimum size=3.6pt] at (0,-1,0) {};
			\node[figlab] at (0,0,1.72) {$\mathcal I^+$};
			\node[figlab] at (0,0,-2.02) {$\mathcal I^-$};
			\node[figlab,anchor=west,inner sep=2pt] at (1.02,0,-0.08) {$t=0$};
			\node[figlab,anchor=west,inner sep=2pt] at (1.42,0,0.72) {$t>0$};
			\node[figlab,anchor=north west,inner sep=1.5pt] at (-0.9,-0.75,-0.6) {$t<0$};
			\draw[figaxis] (-2.05,0,-0.45)--(-2.05,0,0.45) node[above,figlab]{$X^0$};
			\draw[figaxis] (1.75,0,-1.0)--(2.35,0,-1.0) node[right,figlab]{$\hat m$};
		\end{tikzpicture}
		\figpanel{b}{the great circle on the hyperboloid}
	\end{minipage}
	\caption{The scalar image of the horizon map in global $\operatorname{dS}_3$, \cref{eq:dSgreatcircle}, for two points at the angle $2\Theta=\frac\pi2$. (a) The sphere $\mathcal I^+$ of the directions $\hat n$. The directions of the image form the great circle through the midpoint $\hat m$ and $\hat e$ (teal), which bisects the arc between $\hat n_1$ and $\hat n_2$ (thick black) at a right angle. At the angle $\psi$ from $\hat m$ the image is at the time $\tanh t=\cos\Theta\cos\psi$, so the half nearer to $\hat m$ has $t>0$ (thick) and the other half has $t<0$ (thin). Paler parts are on the far side of the sphere. (b) The image on the hyperboloid, drawn in the section $\hat n\cdot\hat\mu=0$ that contains it, with the time $X^0$ upwards and with the same marking of the two halves and of the far side. The hyperboloid is drawn up to a finite $\absv{X^0}$, so $\mathcal I^\pm$ lie beyond its rims. It is the section by the plane $X^0=\cos\Theta\,X\cdot\hat m$, a closed geodesic of length $2\pi$ that stays at finite time. The two halves have length $\pi$ each and meet at the two points with $t=0$ (open dots).}
	\label{fig:dSglobal}
\end{figure}

Each half has length $\pi$ and reproduces the real part $\frac{\pi c_{\rm dS}}{6}$ of the pseudo entropy, and the full circle gives $S_{\rm GH}$. With analytically continued momenta the image moves to the complex sections, and the pseudo entropy is 
\begin{equation}
	S = \frac{\pi c_{\rm dS}}{6} \pm i\frac{c_{\rm dS}}{3}\log\pts*{\frac 2\epsilon\sin\Theta}\,,\label{eq:dSglobalpseudo}
\end{equation}
with the cutoff at the global time $t_\infty$, $e^{t_{\infty}} = \frac2\epsilon$. For $\Theta\ll 1$, it reduces to \cref{eq:pseudoentropy}, with the cutoff rescaled by the conformal factor of the stereographic projection. The imaginary part of \cref{eq:dSglobalpseudo} is the result of~\cite{Doi:2022iyj, Doi:2023zaf}, whose timelike geodesics end at the two points. The complex sections of the horizon map end instead at the complexified corners. Their null vectors, normalized with $U^0 = 1$, are 
\begin{equation}
	U_{P, Q} = \pts*{1, \frac{\hat m \pm i\sin \Theta\,\hat e}{\cos\Theta}}\,,\qquad U_P\cdot U_Q = 2\tan^2 \Theta\,,
\end{equation}
and with the global cutoff placed at the corners, the regulated length is $\pm 2i\log\pts*{\frac2\epsilon\tan\Theta}$ at leading order. At the two points, where $U_{w_1} \cdot U_{w_2} = -2\sin^2\Theta$, the length is $\pi\pm 2i\log\pts*{\frac 2\epsilon\sin\Theta}$. The two imaginary parts agree only with the cutoff rule 
\begin{equation}
	\epsilon_P\epsilon_Q = \frac{\epsilon^2}{\cos^2\Theta}\,,
\end{equation}
which is a prescription and is not derived by the comparison. With the observer map the cutoff sits at the two points $w_{1,2}$ themselves. At antipodal separation $\cos\Theta = 0$, and the normalized corner vectors and the corner cutoff are singular, while the endpoint result has a finite limit at fixed cutoff. In the plane and on the cylinder of the future wedge below, no cutoff rule is needed.

\subsection{Future wedge of the static patch}\label{subsec:staticwedge}
\begin{figure}[htbp]
	\centering
	\begin{minipage}[b]{.42\textwidth}\centering
		\begin{tikzpicture}[scale=1.25]
			% horizontal: polar angle chi from 0 to 180 degrees; vertical: conformal time sigma from -90 to 90 degrees
			\fill[figfloor] (0,3)--(3,3)--(1.5,1.5)--cycle;
			\draw[black!60] (0,0)--(3,0)--(3,3)--(0,3)--cycle;
			\draw[figaux,dashed] (0,0)--(3,3) (0,3)--(3,0);
			% the surface r = csc(Theta): cos(sigma) = sin(chi) sin(Theta)
			\draw[figaux] plot[domain=0:180,samples=60] ({3*\x/180},{3*(acos(sin(\x)*sin(40))/180+0.5)});
			% the great circle for Theta = 40 and t_0 = 0: sin(sigma) = +-cos(Theta) sin(chi)
			\draw[figT,line width=.6pt] plot[domain=0:180,samples=60] ({3*\x/180},{3*(asin(cos(40)*sin(\x))/180+0.5)});
			\draw[figT,line width=.6pt] plot[domain=0:180,samples=60] ({3*\x/180},{3*(-asin(cos(40)*sin(\x))/180+0.5)});
			\draw[very thick,figT] plot[domain=52.55:127.45,samples=40] ({3*\x/180},{3*(asin(cos(40)*sin(\x))/180+0.5)});
			\node[figpt] at (1.5,3) {};
			\node[figlab,above] at (1.5,3.03) {$w_1,w_2$};
			\node[figlab,above] at (0.6,3.0) {$\mathcal I^+$};
			\node[figlab,below] at (1.5,0) {$\mathcal I^-$};
			\node[figlab,anchor=south east,inner sep=1pt] at (0,3.05) {$w=0$};
			\node[figlab,anchor=south west,inner sep=1pt] at (3,3.05) {$w=\infty$};
			\node[figlab] at (1.5,2.66) {$r>1$};
			\node[figlab,anchor=west,inner sep=2pt] at (3.05,2.0) {$\phi=\phi_c$};
			\node[figlab,anchor=west,inner sep=2pt] at (3.05,1.0) {$\phi=\phi_c+\pi$};
		\end{tikzpicture}
		\figpanel{a}{Penrose diagram}
	\end{minipage}\hfill
	\begin{minipage}[b]{.54\textwidth}\centering
		\begin{tikzpicture}[x=1.1cm,y=2.8cm]
			\draw[figaxis] (-2.4,0)--(2.6,0) node[right,figlab]{$t-t_0$};
			\draw[figaxis] (0,0)--(0,1.24) node[above,figlab]{$1/r$};
			\draw[figaux,densely dotted] (-2.35,1)--(2.45,1);
			\node[figlabg,above] at (-1.75,1) {horizon};
			\node[figlabg,below] at (2.0,0) {$\mathcal I^+$};
			\foreach \T in {15,65}{
				\draw[figT,line width=.6pt] plot[domain=-2.35:2.35,samples=81] ({\x},{sqrt(max(0,1-(cos(\T)/cosh(\x))^2))});
			}
			\draw[very thick,figT] plot[domain=-2.35:2.35,samples=81] ({\x},{sqrt(max(0,1-(cos(40)/cosh(\x))^2))});
			\node[figlab,anchor=north west,inner sep=2pt] at (0.02,0.259) {$\Theta=15^\circ$};
			\node[figlab,anchor=north west,inner sep=2pt] at (0.02,0.643) {$40^\circ$};
			\node[figlab,anchor=north west,inner sep=2pt] at (0.02,0.906) {$65^\circ$};
		\end{tikzpicture}
		\figpanel{b}{the future wedge}
	\end{minipage}
	\caption{The scalar image of the horizon map in the future wedge of a static patch, for two points of $\mathcal I^+$ at equal time $t_0$ and at the angles $\phi_c\mp\Theta$. (a) The Penrose diagram of $\operatorname{dS}_3$ adapted to the patch, for $\Theta=40^\circ$ and $t_0=0$. Each point of the diagram is a circle in the angle $\phi$, which shrinks to a point on the left and right edges, the worldlines of the two poles. The future wedge $r>1$ is shaded, its top edge is the cylinder $\mathcal I^+$, and the dashed lines are the horizons. The great circle \cref{eq:dSgreatcircle} appears as two arches, at $\phi=\phi_c$ and at $\phi=\phi_c+\pi$, which meet on the two edges. Its part inside the wedge (thick) lies between the two future horizons and touches the surface $r=\csc\Theta$ (grey) at $t=t_0$. (b) The same part in the coordinates of the wedge, as $1/r$ against $t-t_0$, for three values of $\Theta$ (the thick curve is that of (a)). The image comes closest to $\mathcal I^+$ at $t=t_0$, where $r=\csc\Theta$, and it approaches the horizon $r=1$ as $t\to\pm\infty$.}
	\label{fig:dSwedge}
\end{figure}
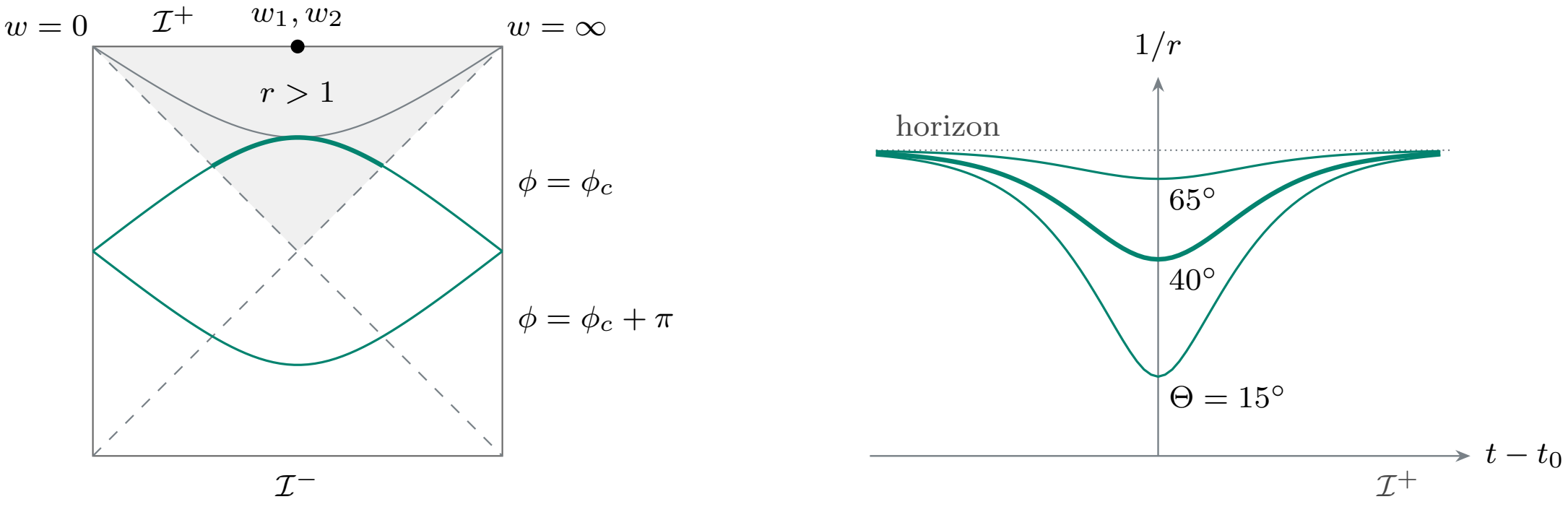

The region beyond the cosmological horizon of a static patch is 
\begin{equation}
	X^0 = \sqrt{r^2 - 1}\cosh t,\qquad X^3 = \sqrt{r^2 - 1}\sinh t,\qquad X^1 + iX^2 = re^{i\phi}\,,
\end{equation}
and 
\begin{equation}
	\dx s^2 = -\frac{\dx r^2}{r^2 - 1} + (r^2 - 1)\dx t^2 + r^2\dx \phi^2\,,
\end{equation}
with $r>1$ timelike. Its future infinity is a Euclidean cylinder $(t, \phi)$, related to the plane by 
\begin{equation}
	\bar w = w_\parallel + i w_\perp = e^{-t + i\phi}\,.
\end{equation}
This is the $\operatorname{dS}$ counterpart of the map to the BTZ chart in \cref{subsec:BTZ}, in which $i\phi$ plays the role of $\nu\xi$ and $t$ that of $\nu\tau$. The null condition is
\begin{equation}
	\sqrt{1 - \frac{1}{r^2}} = \frac{\cos(\phi - \phi_a)}{\cosh(t - t_a)}\,,
\end{equation}
which is the analogue of \cref{eq:BTZnull}, in which the spatial factor $\cosh \nu(\xi-\xi_a)$ becomes $\cos(\phi - \phi_a)$. For two points at equal time $t_0$ and shorter angular separation $2\Theta$, with $0 < \Theta < \frac\pi2$, the scalar image of the horizon map inside the wedge is 
\begin{equation}
	\phi = \phi_c,\qquad \sqrt{1 - \frac{1}{r^2}} = \frac{\cos\Theta}{\cosh(t-t_0)}\,,
\end{equation}
with the largest $r = \csc\Theta$ at $t=t_0$ and $r\to 1$ as $t\to \pm\infty$. It is the portion of the great circle \cref{eq:dSgreatcircle} that lies between the future horizons (\cref{fig:dSwedge}). The pseudo entropy in this frame is 
\cref{eq:dSglobalpseudo}, unchanged for two points at equal $t$, and with $\sin\Theta \to \sinh\frac{t_2 - t_1}2$ for two points at equal $\phi$.

\subsection{Schwarzschild--de Sitter space}\label{subsec:SdS}
\begin{figure}[htbp]
	\centering
	\begin{minipage}[b]{.46\textwidth}\centering
		\begin{tikzpicture}[scale=1.2]
			% a = 1/3 and physical separation 90 degrees: w_1, w_2 at the covering angles -15, 15 on the circle t = t_0
			\fill[figfloor] (0,0) circle (1.5);
			\fill[figshade] (0,0)--(-60:1.5) arc (-60:60:1.5)--cycle;
			\foreach \a in {60,180,300}{
				\draw[figaux,dashed] (0,0)--(\a:1.5);
			}
			\draw[figaux] (0,0) circle (1);
			\draw[figaux,figflow] (60:1.2)--(60:1.4);
			\draw[figaux,figflow] (-60:1.2)--(-60:1.4);
			\draw[figflow,line width=.5pt] (22:1.17) arc (22:112:1.17);
			\node[figlab] at (90:1.34) {$\mathcal R_a$};
			\node[figlabg,anchor=west,inner sep=2pt] at (0:1.5) {$2\pi a$};
			\node[figpt] at (-15:1) {}; \node[figlab,anchor=east,inner sep=3pt] at (-15:1) {$w_1$};
			\node[figpt] at (15:1) {};  \node[figlab,anchor=east,inner sep=3pt] at (15:1) {$w_2$};
			\node[circle,draw=black,fill=white,line width=.8pt,inner sep=0pt,minimum size=4.3pt] at (135:1) {};
			\node[circle,draw=black,fill=white,line width=.8pt,inner sep=0pt,minimum size=4.3pt] at (-105:1) {};
			\node[figlab,anchor=south east,inner sep=2.5pt] at (135:1.02) {$\mathcal R_aw_2$};
			\node[figlab,anchor=north,inner sep=4pt] at (-105:1.02) {$\mathcal R_a^{-1}w_2$};
			\node[figcorner] at (0,0) {}; \node[figlab,anchor=north east,inner sep=2pt] at (-0.02,-0.02) {$w=0$};
		\end{tikzpicture}
		\figpanel{a}{the plane of $\bar w$}
	\end{minipage}\hfill
	\begin{minipage}[b]{.5\textwidth}\centering
		\begin{tikzpicture}[scale=1.25]
			\draw[black!60] (0,0)--(3,0) (0,3)--(3,3);
			\draw[figaux,dashed] (0,0)--(3,3) (0,3)--(3,0);
			% great circles of G(w_1, R_a^n w_2): sin(sigma) = +-cos(Theta_n) sin(chi), Theta_n = 15, 45, 75 for n = 0, -1, 1
			\foreach \T in {15,45,75}{
				\draw[figT!50,line width=.6pt] plot[domain=0:180,samples=60] ({3*\x/180},{3*(-asin(cos(\T)*sin(\x))/180+0.5)});
				\draw[figT,line width=.7pt] plot[domain=0:180,samples=60] ({3*\x/180},{3*(asin(cos(\T)*sin(\x))/180+0.5)});
			}
			\draw[line width=1.4pt] (0,0)--(0,3) (3,0)--(3,3);
			\node[circle,fill=figT,inner sep=0pt,minimum size=5pt] at (1.5,1.5) {};
			\fill (0,1.5) circle (1.5pt); \node[figlab,left] at (0,1.5) {$X_N$};
			\fill (3,1.5) circle (1.5pt); \node[figlab,right] at (3,1.5) {$-X_N$};
			\node[figpt] at (1.5,3) {};
			\node[figlab,above] at (1.5,3.03) {$w_1,w_2$};
			\node[figlab,above] at (0.6,3.0) {$\mathcal I^+$};
			\node[figlab,below] at (1.5,0) {$\mathcal I^-$};
			\node[figlab,anchor=south,inner sep=1.5pt] at (1.5,2.75) {$n=0$};
			\node[figlab,anchor=south,inner sep=1.5pt] at (1.5,2.25) {$-1$};
			\node[figlab,anchor=south,inner sep=1.5pt] at (1.5,1.75) {$1$};
			\draw[figaux] (1.5,1.5)--(1.5,0.62); \node[figlab,fill=white,inner sep=1pt] at (1.5,0.5) {$G(0,\infty)$};
		\end{tikzpicture}
		\figpanel{b}{the images of a pair at equal time}
	\end{minipage}
	\caption{Schwarzschild--de Sitter space with $a=\frac13$, and two points of $\mathcal I^+$ at equal time $t_0=0$ with the physical separation $\vartheta_0=\frac\pi2$. (a) The plane of $\bar w=e^{-t+i\phi}$. The cylinder $\mathcal I^+$ of the quotient is the shaded sector of opening $2\pi a$ with its two edges identified (arrows), and the circle is $t=t_0$. The rotation $\mathcal R_a$ fixes $w=0$ and $w=\infty$, and the bilocal has the images $(w_1,\mathcal R_a^nw_2)$ (open dots for $n=\pm1$). (b) The Penrose diagram of the covering $\operatorname{dS}_3$ adapted to the static patch, with the two defects on its edges (thick). The two points $w_1, w_2$ share one dot on $\mathcal I^+$ because the angle $\phi$ is suppressed. The real sections of the images $G(w_1,\mathcal R_a^nw_2)$ for $n=0$, $-1$ and $1$ are great circles, each drawn as an arch and as its antipodal arch (paler), which lies at the opposite angle $\phi$. All of them pass through the points $X_N$ and $-X_N$ on the two defects. The teal dot is the bifurcation circle $G(0,\infty)$ of the static patch, the scalar image of the bilocal at the two fixed points, which has the length $2\pi a$ after the identification.}
	\label{fig:SdS}
\end{figure}
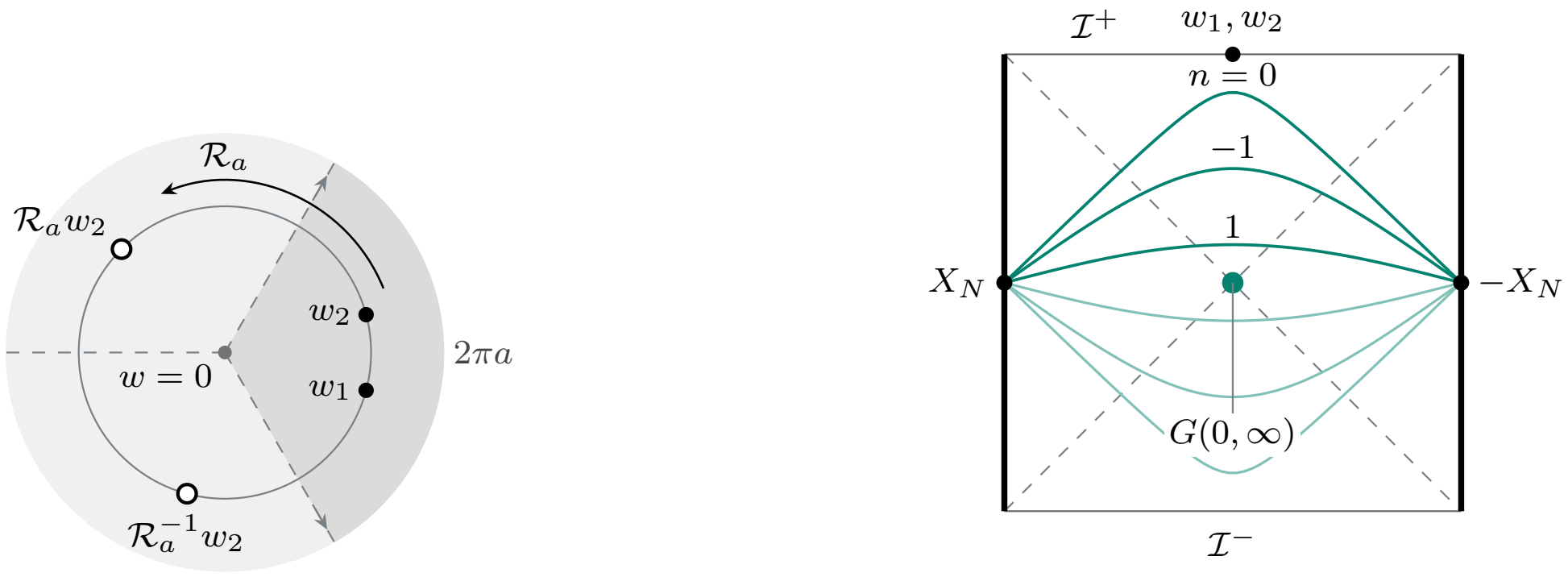

The three-dimensional Schwarzschild--de Sitter (SdS) solution~\cite{Deser:1983nh},
\begin{equation}
	\dx s^2 = -(a^2 - \tilde r^2)\dx\tilde t^2 + \frac{\dx \tilde r^2}{a^2 - \tilde r^2} + \tilde r^2 \dx \vartheta^2,\qquad \vartheta\sim \vartheta + 2\pi,\quad a^2 = 1 - 8GM\,,
\end{equation}
has no black hole. It is $\operatorname{dS}_3$ with conical defects at the two poles of the static patch. With $\tilde r = ar, \tilde t = \frac ta$ and $\vartheta = \frac\phi a$, it becomes $\operatorname{dS}_3$ in static coordinates with $\phi\sim \phi + 2\pi a$. The cosmological horizon has circumference $2\pi a$ and entropy $aS_{\rm GH}$. This is the $\operatorname{dS}$ counterpart of compact BTZ in \cref{subsubsec:compact2sided}. BTZ is a quotient of $\operatorname{AdS}_3$ by a boost whereas SdS (with integer $\frac 1a$) is a quotient of $\operatorname{dS}_3$ by a rotation. For other $a$ the remarks of \cref{subsec:defect} apply. In the frame of the future wedge, $\mathcal I^+$ is a cylinder of circumference $2\pi a$ in $\phi$, and the identification acts on the plane as the rotation $\bar w \to e^{2\pi ia}\bar w$. For a positive angular displacement $\delta \phi$,
\begin{equation}
	\delta w = -iw\delta\phi,\qquad \delta\bar w = i\bar w\delta\phi\,.
\end{equation}
The real angular generator is therefore $-i(L_0 - \bar L_0)$, which contains no $p_\theta$ term, so the horizon map commutes with it at every spin, provided the roots are analytically continued along the rotation. With principal roots, a finite rotation that takes a momentum across the negative real axis reverses $(W, \theta, p_\theta)$ at a fixed bulk point. A bilocal has the images $(w_1, \mathcal R^n_a w_2)$, with $\mathcal R_a$ denoting this rotation and $n \in \bbZ$ the winding, and the scalar images $G(w_1, \mathcal R^n_a w_2)$. Three features follow.
\begin{itemize}
	\item For the imaginary part, the physical frame on $\mathcal I^+$ is $(\tilde t, \vartheta)$, and its cutoff is $a\epsilon$ in the covering frame. For two points at equal $t$ and physical separation $\vartheta_0$, 
	\begin{equation}
		S = \frac{\pi c_{\rm dS}}{6} \pm i\frac{c_{\rm dS}}{3}\log\sq*{\frac{2}{a\epsilon}\sin\frac{a\vartheta_0}{2}}\,,
	\end{equation}
	on the principal branch of the admissible windings. The defect enters through $a$, as for the conical defect of $\operatorname{AdS}_3$.
	\item For the real part, the real section of every image lies on a great circle of the covering $\operatorname{dS}_3$, and the half reached in the expanding patch has length $\pi$ in the covering space, for every $a$. For two points at unequal times the great circle misses both defect worldlines, the identification is a local isometry along it, and the real part is $\frac{\pi c_{\rm dS}}{6}$. For two points at equal $t_0$, the completed great circle meets both defect worldlines. The point $X_N = (\sinh t_0, 0, 0, \cosh t_0)$ and its antipode $-X_N$ are orthogonal to every $U$ at time $t_0$, so they lie on the great circle of $G(w_1, \mathcal R^n_aw_2)$ for every $n$ (\cref{fig:SdS}). The half in the expanding patch, where $X^0 + X^3 = \frac{1}{\eta}> 0$, contains $X_N$ and not $-X_N$. In SdS the real section reached by the map then passes through one defect, and the completed circle through both. The value $\pi$ is in that case a statement about the covering space, since the curve runs through the conical singularity.
	\item For the horizon, the bifurcation circle of the static patch is the scalar image of the bilocal at the fixed points of the rotation $w=0$ and $w=\infty$. With $U_0\propto (1,0,0,1)$ and $U_\infty\propto (1,0,0,-1)$,
	\begin{equation}
		G(0,\infty) = \sets*{X^0 = X^3 = 0} = \sets*{(X^1)^2 + (X^2)^2 = 1}\,,
	\end{equation}
	of length $2\pi a$ after the identification, which gives the horizon entropy $a S_{\rm GH}$.
\end{itemize}
The deficit thus appears in the imaginary part and in the horizon obtained from the fixed points, while the length of the real section produced by an ordinary bilocal remains $\pi$ in the covering space. For two points at equal time this section runs through a defect, and a prescription for the saddle on the quotient is needed before its length can be read as the real part $\frac{\pi c_{\rm dS}}{6}$ of a pseudo entropy. Half of the horizon, $\frac{a\pi c_{\rm dS}}{6}$, would require the real section to run along the bifurcation circle, and the map produces that circle only from the fixed-point pair $w = 0,\infty$, not from any other bilocal at two points of $\mathcal I^+$. Which of the two is the real part of the pseudo entropy is a question about the saddle, not about the kinematical map.

%%%%%%%%%%%%%%%%%%%%%%%%%%%%%%%%%%%%%%%%%%%%%%%%%%%%%%%%%%%
\section{Spread complexity of a local quench}
\label{sec:spreadcomplexity}
%%%%%%%%%%%%%%%%%%%%%%%%%%%%%%%%%%%%%%%%%%%%%%%%%%%%%%%%%%%
This section applies the covariant map to the spread complexity of a state excited by a local operator. Two relations between this complexity and an infalling particle in the bulk are already known. The rate of the spread complexity is the proper radial momentum with which an infalling particle falls inward, divided by the smearing scale~\cite{Caputa:2024sux}, and the complexity plus the dimension $\Delta$ is the energy of the particle measured by a bulk observer~\cite{Li:2025fqz}. In previous work the particle is introduced on the bulk side, as a probe in the dual geometry. Here it is the image of a bilocal under the covariant map, and the map does not depend on the state. We derive the two relations from the description of Krylov complexity by $SL(2,\bbR)$ coherent states~\cite{Caputa:2021sib}, and the bilocal description gives us three new results. First, the equal-time bilocal is fixed by the conformal charges of the state (\cref{subsec:quenchcharges}). Second, the particle falls inward with a proper momentum equal to the difference between the energies of the two corners of the bilocal, as measured at the particle (\cref{subsec:quenchimage,subsec:quenchthermal}). And finally, the complexity measures how much the bilocal has spread out from the insertion point, with each endpoint weighted by its energy (\cref{subsubsec:quenchsize}). \Cref{subsec:spreadreview} recalls the spread complexity of the quench and its $SL(2,\bbR)$ form. \Cref{subsec:quenchcharges} finds the bilocal with the charges of the state, \cref{subsec:quenchimage} maps it to the bulk, \cref{subsec:quenchkilling} relates the three forms of the complexity, and \cref{subsec:quenchthermal} extends the relations to finite temperature and to the circle.

\subsection{Spread complexity of the quench}\label{subsec:spreadreview}
Let $\ketv{\psi_0}$ be a state and $H$ the Hamiltonian. The Lanczos algorithm builds an orthonormal basis $\ketv{K_n}$ of the span of the states $H^n\ketv{\psi_0}$, starting from $\ketv{K_0} = \ketv{\psi_0}$. In this basis, also called the \emph{Krylov basis}, $H$ is tridiagonal,
\begin{equation}
	H\ketv{K_n} = b_{n+1}\ketv{K_{n+1}} + a_n\ketv{K_n} + b_n\ketv{K_{n-1}}\,,
\end{equation}
with $b_0 = 0$. Solved for $\ketv{K_{n+1}}$ this equation determines each basis vector from the two before it, with $a_n = \braketv{K_n}{H}{K_n}$ and $b_{n+1}> 0$ fixed by normalization. The spread complexity~\cite{Balasubramanian:2022tpr} is the mean position on the chain, 
\begin{equation}
	e^{-iHt}\ketv{\psi_0} = \sum_n \psi_n(t)\ketv{K_n},\qquad C_K(t) = \sum_n n\absv{\psi_n(t)}^2\,.
\end{equation}
The Lanczos coefficients are determined by the moments of the return amplitude\footnote{For operators one uses the Liouvillian and an inner product. The autocorrelation function then plays the role of $S(t)$, and the mean position on the chain is the Krylov operator complexity~\cite{Parker:2018yvk}.}
\begin{equation}
	S(t) = \braketv{\psi_0}{e^{iHt}}{\psi_0}\,.
\end{equation}

When the dynamics closes on $SL(2,\bbR)$, the coefficients take the form
\begin{equation}
	a_n = \hat \gamma (n + \hat h),\qquad b_n = \hat\alpha\sqrt{n(n-1+2\hat h)}\,,\label{eq:lanczos}
\end{equation}
and the Krylov basis is a discrete series representation of weight $\hat h$. $\hat \alpha$ and $\hat \gamma$ are Lanczos parameters, and we specifically call $\hat\alpha$ the hopping scale. The $\mathfrak{sl}(2)$ algebra acts on the chain as, 
\begin{equation}
	\begin{gathered}
		\hat L_+\ketv{K_n} = \sqrt{(n+1)(n+2\hat h)}\ketv{K_{n+1}},\qquad \hat L_-\ketv{K_n} = \sqrt{n(n-1+2\hat h)}\ketv{K_{n-1}}\,,\\
		\hat L_0\ketv{K_n} = (\hat h + n)\ketv{K_n}\,.
	\end{gathered}
\end{equation}
And these generators satisfy
\begin{equation}
	[\hat L_0, \hat L_\pm] = \pm \hat L_\pm,\qquad [\hat L_-, \hat L_+] = 2\hat L_0\,.
\end{equation}
It follows that 
\begin{equation}
	H = \hat\gamma \hat L_0 + \hat\alpha(\hat L_+ + \hat L_-),\qquad C_K(t) = \braketv{\psi(t)}{\hat L_0}{\psi(t)} - \hat h\,.\label{eq:CKgenerator}
\end{equation}
The first equation tells us that the operator which measures the position on the chain belongs to the same algebra as the Hamiltonian, and the second equation says that complexity is the expectation value of a generator. If we define, 
\begin{equation}
	\hat\omega^2 = 4\hat\alpha^2 - \hat\gamma^2\,,
\end{equation}
then in terms of the Lanczos coefficients we have
\begin{equation}
	S(t) = \sq*{\cosh \frac{\hat\omega t}{2} - \frac{i\hat\gamma}{\hat\omega}\sinh\frac{\hat\omega t}{2}}^{-2\hat h},\qquad C_K(t) = \frac{8\hat \alpha^2}{\hat \omega^2}\hat h\sinh^2\frac{\hat \omega t}{2}\,.\label{eq:sl2amplitude}
\end{equation}
For $\hat \omega = 0$, the continuous limit gives
\begin{equation}
	S(t) = \pts*{1 - \frac{i\hat \gamma t}{2}}^{-2\hat h},\qquad C_K(t) = 2\hat h\hat\alpha^2 t^2\,.
\end{equation}
This is the limit that the local quench on the line realizes. 

A primary $O$ of weights $(h, \bar h)$ and dimension $\Delta = h + \bar h$ is inserted at $x_0$ and smeared over a scale $\epsilon$. In this section $\epsilon$ is the smearing scale and not the holographic cutoff of \cref{eq:regulatedGeodesicLength}. The state is 
\begin{equation}
	\ketv{\psi(t)} \propto e^{-iHt}e^{-\epsilon H}O(x_0)\ketv{\psi_\beta}\,,\label{eq:quenchstate}
\end{equation}
normalized such that $\inner{\psi(t)}{\psi(t)} = 1$. The reference state $\ketv{\psi_\beta}$ depends on the background, and we treat three cases. These are the vacuum on the line, the vacuum on a circle of circumference $2\pi$, and the thermofield double at inverse temperature $\beta_T$, with $\nu = \frac{2\pi}{\beta_T}$. On the line $\ketv{\psi(0)}$ is the state $\ketv{\psi}$ of \cref{subsec:scalarfamilyexactmap}. For the vacua, $H$ is the Hamiltonian with $H\ketv{\psi_\beta} = 0$. For the thermofield double, $O$ acts on the right copy and $H = H_R - H_L$, so that again $H\ketv{\psi_\beta} = 0$. At finite temperature we take $0 < \nu\epsilon < \frac\pi 2$. We write $t$ for the time of each frame, which is $\tau$ in \cref{subsec:globalAdS,subsec:BTZ}. The three backgrounds are the vacuum on the line written in other boundary coordinates, those of \cref{eq:BTZbdy} at finite temperature and $u^\pm = \tan\frac{v^\pm}{2}$ of \cref{eq:globalbdy} on the circle. Under $\beta_T \to 2\pi i$, \emph{i.e.} $\nu \to -i$, the finite temperature expressions below for the Lanczos data, the energy $E$, complexity and the proper momentum become those on the circle. The hyperbolic functions of $\nu t$ and $\nu x$ turn into trigonometric functions of $t$ and $x$ and the trigonometric functions of $\nu\epsilon$ into hyperbolic functions of $\epsilon$. In this sense, the circle is obtained from the thermal case. The same $\epsilon$ regulates both chiral sectors.

The return amplitude $S(t)$ is a ratio of two-point functions, and the Lanczos coefficients have the form \cref{eq:lanczos} with $\hat h = \Delta$ (\cref{app:quenchdetails}). In the three cases, 
\begin{equation}
	\begin{aligned}
		&\text{line:} &&\hat\gamma = \frac1\epsilon, &&\hat\alpha = \frac{1}{2\epsilon}, &&\hat\omega^2 = 0, &&E = \frac\Delta\epsilon, &&C_K = \frac{\Delta t^2}{2\epsilon^2}\,,\\[.5\baselineskip]
		&\text{thermal:} &&\hat\gamma = \nu\cot\nu\epsilon, &&\hat\alpha = \frac{\nu}{2\sin\nu\epsilon}, &&\hat\omega^2 = \nu^2, &&E = \Delta\nu\cot\nu\epsilon, &&C_K = \frac{2\Delta\sinh^2\frac{\nu t}{2}}{\sin^2\nu\epsilon}\,,\\[.5\baselineskip]
		&\text{circle:} &&\hat\gamma = \coth\epsilon, &&\hat\alpha = \frac{1}{2\sinh\epsilon}, &&\hat\omega^2 = -1, &&E = \Delta\coth\epsilon, &&C_K = \frac{2\Delta\sin^2\frac t2}{\sinh^2\epsilon}\,.
	\end{aligned}\label{eq:lanczosdata}
\end{equation}
Here $E = a_0 = \hat \gamma\Delta$ is the expectation value of $H$ in the state. For the thermofield double, $E$ is the boost energy conjugate to the Killing time. 

In the bulk the state is described by a classical particle of mass $m\simeq \Delta$ released at rest near the boundary and falling along a radial geodesic, on the Poincar\'e patch~\cite{Nozaki:2013wia} and in planar BTZ and global $\operatorname{AdS}_3$~\cite{Caputa:2024sux},
\begin{equation}
	\begin{aligned}
		\text{Poincar\'e}&:\qquad z(t) = \sqrt{t^2 + \epsilon^2}\,,\\
		\text{planar BTZ}&:\qquad \cosh\nu t = \frac{\tanh\rho_\Lambda}{\tanh\rho},\qquad \cosh\rho =\frac{r}{\nu}\,,\\
		\text{global $\operatorname{AdS}_3$}&:\qquad \cos t = \frac{\tanh\rho_s}{\tanh\rho_\Lambda}\,.
	\end{aligned}\label{eq:infall}
\end{equation}
Here $\rho_\Lambda$ is the radius at which the particle is released at rest at $t= 0$, the counterpart of $z(0) = \epsilon$ on the Poincar\'e patch. It is large for small $\epsilon$ and we fix its value in \cref{subsec:quenchthermal}. In global $\operatorname{AdS}_3$ the particle oscillates through the centre. There $\rho_s$ is the signed proper distance along the diameter through the point of release. The radius $\rho$ in \cref{subsec:globalAdS} is $\absv{\rho_s}$, and the azimuth changes by $\pi$ when the particle passes the centre. The proper momentum $P_\rho$ is conjugate to the proper radial coordinate $\rho$, or $\rho_s$ in global $\operatorname{AdS}_3$. On the Poincar\'e patch $z = e^{-\rho}$ and $P_\rho = zp_z$. It is the canonical momentum $\pd{S}{\rho}$ conjugate to $\rho$, which with the momenta of \cref{subsec:signs} is minus the component $p_\rho = -zp_z$. Reference~\cite{Caputa:2024sux} shows 
\begin{equation}
	\dot C_K = -\frac{P_\rho}{\epsilon}\,,
\end{equation}
for the line, the circle and the thermal state in the semiclassical regime $\Delta\gg 1$, $\epsilon\ll 1$, in which the mass of the particle is $m\simeq \Delta$. In \cref{subsec:quenchthermal}, we compare this result with the relation that the bilocal map gives.

\subsection{The charges and the bilocal}\label{subsec:quenchcharges}
The expectation value of the stress tensor in the state \cref{eq:quenchstate} is fixed by the conformal Ward identity. In $e^{-\epsilon H}O(x_0)\ketv 0$, the operator sits at Euclidean time $-\epsilon$ and its conjugate at the time $+\epsilon$. So in the coordinate $u^+$ the two insertions are at $u^+_0 = x_0 + i\epsilon$ and its conjugate $\bar u^+_0$, and
\begin{equation}
	\frac{\avg{O^\dagger T(u^+) O}}{\avg{O^\dagger O}} = \frac{h (u^+_0 - \bar u^+_0)^2}{(u^+ - u^+_0)^2(u^+ - \bar u^+_0)^2}\,,
\end{equation}
with $T_{++} = -\frac{T}{2\pi}$, and similarly in the minus sector. On the line, after subtracting the vacuum,
\begin{equation}
	\avg{T_{++}(u^+)} = \frac{2h\epsilon^2}{\pi}\frac{1}{\pts*{(u^+-x_0)^2 + \epsilon^2}^2},\qquad \avg{T_{--}(u^-)} = \frac{2\bar h\epsilon^2}{\pi}\frac{1}{\pts*{(u^- + x_0)^2 + \epsilon^2}^2}\,.\label{eq:Tprofile}
\end{equation}
The energy is concentrated in two pulses of width $\epsilon$, one in each chiral sector. The left-moving pulse $\avg{T_{++}}$ is centred at $x_0 - t$ and the right-moving one $\avg{T_{--}}$ at $x_0 + t$. Both move at the speed of light without changing shape. The global charges of each sector,
\begin{equation}
	L^{(+)}_{n} = \int\dx u^+ (u^+)^{n+1}\avg{T_{++}},\qquad L^{(-)}_{n} = \int\dx u^- (u^-)^{n+1}\avg{T_{--}},\quad n=-1,0,1\,,
\end{equation}
are exactly
\begin{equation}
	L^{(+)}_{-1,0,1} = \frac h \epsilon\pts*{1,\,x_0,\, x^2_0 + \epsilon^2},\qquad L^{(-)}_{-1,0,1} = \frac {\bar h} \epsilon\pts*{1,\,-x_0,\, x^2_0 + \epsilon^2}\,.\label{eq:quenchcharges}
\end{equation}
These are conserved. The Casimirs of these mean charges are $h^2$ and $\bar h^2$, and the energy is 
\begin{equation}
	L^{(+)}_{-1} + L^{(-)}_{-1} = \frac{\Delta}{\epsilon}\,.
\end{equation}
The Casimir operator of the representation is $h(h-1)$, and the two agree at large weights. On the circle and at finite temperature the same holds in the Minkowski frame of the Poincar\'e patch. The pulse of each sector is centred at the real part of the image of the complex insertion point $v^\pm = \pm x_0 + i\epsilon$ under \cref{eq:globalbdy} or \cref{eq:BTZbdy}, and its width is the imaginary part.

The relation between the three charges of a sector is not a classical approximation. It expresses that the state is an $SL(2,\bbR)$ coherent state, which can be seen in its bilocal wavefunction \cref{eq:singlequantum}. Take $N$ free Dirac fermions and the bilocal of type (L,R) built from a left-moving and a right-moving fermion, with weights $(\frac12, 0)$ and $(0,\frac12)$, normalized by $N^{-\frac12}$. On shell it is a local scalar operator at the corner $Q$, with $h = \bar h = \frac12$. At leading order in $\frac1N$, the state \cref{eq:quenchstate} on the line contains one particle of this bilocal, with the wavefunction
\begin{equation}
	\Psi(u^+_1, u^-_2) \propto \pts*{u^+_1 - x_0 - i\epsilon}^{-2h}\pts*{u^-_2 + x_0 - i\epsilon}^{-2\bar h}\,.\label{eq:quenchbilocalwave}
\end{equation}
Each factor is a function of one lightcone coordinate with a single pole at the point $u^\pm_0 = \pm x_0 + i\epsilon$ of the upper half plane. In the momentum representation the first factor is 
\begin{equation}
	\tilde f(k) = k^{2h-1}e^{iu^+_0 k}\quad (k>0)\,,
\end{equation}
and the invariant inner product is $\int_0^\infty \dx k k^{1-2h} \tilde f^\ast \tilde g$. In one chirality a constituent of weight $j$ is represented on functions of its momentum $k>0$ by
\begin{equation}
	L_{-1} = k,\qquad L_0 = -i(k\partial_k + 1-j),\qquad L_1 = -(k\partial_k^2 + (2-2j)\partial_k)\,.\label{eq:generatorsweightj}
\end{equation}
With $j = h$ their expectation values in $\tilde f$ are exactly \cref{eq:quenchcharges} with 
\begin{equation}
	\avg{L_{-1}}\avg{L_1}-\avg{L_0}^2 = h^2\label{eq:avgCasimir}
\end{equation}
for every $h$ and not only for large $h$. We emphasize that it is the Casimir \emph{operator} with value $h(h-1)$, that differs from $h^2$ at finite weight. The distribution of the momentum is $k^{2h-1}e^{-2\epsilon k}$, whose orthogonal polynomials are the Laguerre polynomials. This is the origin of the $SL(2,\bbR)$ form of the Lanczos coefficients. 

The wavefunction \cref{eq:quenchbilocalwave} depends only on $u^+_1$ and $u^-_2$, so its Fourier transform is supported on $k_{1\,-} = k_{2\,+} = 0$, where $W=0$ and thus \cref{eq:mapkernel} is undefined. Its projection onto the family of $O$ nevertheless has an exact bulk wavefunction. For a scalar operator it is \cref{eq:quenchwave}, the bulk-to-boundary propagator from the complex point $u^\pm_0$. A transform of the full wavefunction would have to be defined on the reduced sector $k_{1\,-}=k_{2\,+}=0$. It could be built on the on-shell map, which there gives a null momentum and leaves the position free along a ray, or on the kernel \cref{eq:mapkernel} extended to $W=0$ as a distribution. In either case the measure and the representation would have to be specified. A classical bilocal on that sector has vanishing Casimirs \cref{eq:casimireigenvalues}, whereas those of the mean charges are $h^2$ and $\bar h^2$, so a classical bilocal with the charges of the state is necessarily off shell. The wavefunction \cref{eq:quenchbilocalwave} is not concentrated near a classical bilocal. Each constituent is a wave packet of width $\epsilon$ in position, and the width of its momentum distribution is comparable with its mean. What is known exactly is the set of the six expectation values, and we now reproduce them by a classical bilocal in the sense described in \cref{sec:bilocalbulk}. Such a bilocal has four positive momenta at every finite $t$, so it lies on the regular chart of the covariant map although the support of the wavefunction does not. The total momenta $p_\pm$ that it carries are means, not sharp values. The momentum distribution $k^{2h-1}e^{-2\epsilon k}$ has mean $\frac h \epsilon$ and variance $\frac{h}{2\epsilon^2}$, so its width scales as $\frac 1\epsilon$ and at $h = \frac12$ it equals the mean.

In the physical sector the matching is $L^{(+)}_n = L_n$ and $L^{(-)}_n = \bar L_n$, with $L_n, \bar L_n$ defined as in \cref{eq:bilocalconformalgen}. We look for an equal-time bilocal at time $t$ with the charges \cref{eq:quenchcharges}. A general bilocal has eight phase-space coordinates. The equal-time ansatz at a given $t$ leaves six unknowns, the centre $x_c$, the half-length of separation $R$ and the four momenta, and the six charges give six equations. Put $u_{1,2} = (t, x_c\mp R)$. The charges $L^{(\pm)}_{-1}$ fix the total momentum of each sector, so that the fractions,
\begin{equation}
	\lambda_a\equiv \frac{\epsilon k_{a\,+}}{h},\qquad \bar\lambda_a\equiv \frac{\epsilon k_{a\,-}}{\bar h}\,,
\end{equation}
satisfy $\lambda_1 + \lambda_2 = \bar\lambda_1 + \bar\lambda_2 = 1$. And the charges $L^{(\pm)}_0$ and $L^{(\pm)}_1$ then fix the mean and the variance of the points in each sector,
\begin{equation}
	\sum_a \lambda_a u^+_a = x_0,\qquad 4\lambda_1\lambda_2 R^2 = \epsilon^2,\qquad \sum_a\bar\lambda_a u^-_a = -x_0,\qquad 4\bar\lambda_1\bar\lambda_2 R^2 = \epsilon^2\,.\label{eq:quenchmoments}
\end{equation}
The variances force $\sets{\lambda_1, \lambda_2} = \sets{\bar\lambda_1,\bar\lambda_2}$. The choice $\lambda_a = \bar\lambda_a$ is consistent with the means only at $t=0$. The choice $\lambda_1 = \bar\lambda_2$ gives 
\begin{equation}
	\lambda_1 - \lambda_2 = \frac tR,\qquad x_c = x_0,\qquad R^2 = t^2 + \epsilon^2\,.
\end{equation}
Within the equal-time ansatz, for $t\neq 0$ the solution is unique up to the labels of the two points,
\begin{equation}
	\begin{gathered}
		u_{1,2} = (t, x_0\mp R(t)),\qquad R(t) = \sqrt{t^2 + \epsilon^2}\,,\\
		k_{1\,+} = \frac{h}{2\epsilon}\pts*{1 + \frac tR},\quad k_{2\,+} = \frac{h}{2\epsilon}\pts*{1 - \frac tR},\quad k_{1\,-} = \frac{\bar h}{2\epsilon}\pts*{1 - \frac tR},\quad k_{2\,-} = \frac{\bar h}{2\epsilon}\pts*{1 + \frac tR}\,.
	\end{gathered}\label{eq:quenchbilocalmap}
\end{equation}
At $t=0$ there is a one-parameter family of solutions. With $0<\lambda_1<1$ and
\begin{equation}
    R = \frac{\epsilon}{2\sqrt{\lambda_1\lambda_2}},\qquad x_c = x_0 + (\lambda_1 - \lambda_2)R\,,
\end{equation}
one can take $\bar \lambda_a = \lambda_a$. Continuity in $t$ selects $\lambda_1 = \lambda_2 = \frac12$, which is the limit of \cref{eq:quenchbilocalmap}.

\begin{figure}[htbp]
	\centering
	\begin{minipage}[b]{.47\textwidth}\centering
		\begin{tikzpicture}[x=0.86cm,y=1.4cm]
			\begin{scope}
				\clip (-3.4,0) rectangle (3.4,3);
				\fill[figT!22] (-0.4,0)--(0.4,0)--(-2.6,3)--(-3.4,3)--cycle;
				\fill[figB!22] (-0.4,0)--(0.4,0)--(3.4,3)--(2.6,3)--cycle;
				\draw[figaux,dashed] (0,0)--(-3,3) (0,0)--(3,3);
				\draw[very thick,figO] plot[domain=0:3,samples=60] ({-sqrt(\x*\x+0.16)},{\x});
				\draw[very thick,figO] plot[domain=0:3,samples=60] ({sqrt(\x*\x+0.16)},{\x});
			\end{scope}
			\draw[figaxis] (-3.5,0)--(3.65,0) node[right,figlab]{$x$};
			\draw[figaxis] (-3.4,0)--(-3.4,3.25) node[above,figlab]{$t$};
			\foreach \t in {0.6,2.2}{ \draw[figaux,densely dotted] (-3.4,\t)--(3.4,\t); }
			\foreach \t in {0,0.6,2.2}{
				\draw[figaux] (-3.4,\t)--(-3.48,\t);
				\node[figlabg,anchor=east,inner sep=1.5pt] at (-3.49,\t) {$\t$};
			}
			\draw[thick] ({-sqrt(0.36+0.16)},0.6)--({sqrt(0.36+0.16)},0.6);
			\draw[thick] ({-sqrt(4.84+0.16)},2.2)--({sqrt(4.84+0.16)},2.2);
			\draw[thick] (-0.4,0)--(0.4,0);
			\foreach \t in {0,0.6,2.2}{ \node[figpt,minimum size=3pt] at ({-sqrt(\t*\t+0.16)},\t) {}; \node[figpt,minimum size=3pt] at ({sqrt(\t*\t+0.16)},\t) {}; }
			\node[figlab,below] at (0,-0.02) {$x_0$};
			\node[figlab] at (-1.55,2.72) {$T_{++}$};
			\node[figlab] at (1.55,2.72) {$T_{--}$};
		\end{tikzpicture}
		\figpanel{a}{the pulses and the bilocal}
	\end{minipage}\hfill
	\begin{minipage}[b]{.5\textwidth}\centering
		\begin{tikzpicture}[x=0.86cm,y=0.85cm]
			% three snapshots, t = 2.2, 0.6, 0 from top to bottom; (time, half-length R, fraction lambda_1, vertical shift)
			% samples=341 puts a sample at x = 0, +-0.6 and +-2.2, the centres of the pulses
			\foreach \t/\R/\w/\s in {2.2/2.2361/0.9919/4.2, 0.6/0.7211/0.9160/2.1, 0/0.4/0.5/0}{
				\begin{scope}[shift={(0,\s)}]
					\fill[figT!25] plot[domain=-3.4:3.4,samples=341] ({\x},{0.0256/((\x+\t)^2+0.16)^2}) -- (3.4,0) -- (-3.4,0) -- cycle;
					\fill[figB!25,fill opacity=.8] plot[domain=-3.4:3.4,samples=341] ({\x},{0.0256/((\x-\t)^2+0.16)^2}) -- (3.4,0) -- (-3.4,0) -- cycle;
					\draw[figT,line width=.85pt] plot[domain=-3.4:3.4,samples=341] ({\x},{0.0256/((\x+\t)^2+0.16)^2});
					\draw[figB,line width=.8pt,dash pattern=on 2.4pt off 1.5pt] plot[domain=-3.4:3.4,samples=341] ({\x},{0.0256/((\x-\t)^2+0.16)^2});
					\draw[figaux] (-3.4,0)--(3.4,0);
					% the two points of the bilocal, marked as in panel (a)
					\node[figpt,minimum size=3pt] at ({-\R},0) {};
					\node[figpt,minimum size=3pt] at ({\R},0) {};
					% shares below each point, on their own scale: teal = lambda_a, blue = bar lambda_a, outline = a full share
					\fill[figT] ({-\R-0.135},-0.6) rectangle ({-\R-0.015},{-0.6+0.48*\w});
					\fill[figB] ({-\R+0.015},-0.6) rectangle ({-\R+0.135},{-0.6+0.48*(1-\w)});
					\fill[figT] ({\R-0.135},-0.6) rectangle ({\R-0.015},{-0.6+0.48*(1-\w)});
					\fill[figB] ({\R+0.015},-0.6) rectangle ({\R+0.135},{-0.6+0.48*\w});
					\draw[figaux,line width=.3pt] ({-\R-0.135},-0.6) rectangle ({-\R-0.015},-0.12) ({-\R+0.015},-0.6) rectangle ({-\R+0.135},-0.12)
					({\R-0.135},-0.6) rectangle ({\R-0.015},-0.12) ({\R+0.015},-0.6) rectangle ({\R+0.135},-0.12);
					\node[figlab,below] at ({-\R},-0.61) {$1$};
					\node[figlab,below] at ({\R},-0.61) {$2$};
					\node[figlab,anchor=east] at (-3.45,0.45) {$t=\t$};
				\end{scope}
			}
		\end{tikzpicture}
		\figpanel{b}{snapshots}
	\end{minipage}
	\caption{The energy density of the quench state and the bilocal \cref{eq:quenchbilocalmap}, for $\epsilon = 0.4$. (a) The left-moving and the right-moving pulse of \cref{eq:Tprofile} follow the two light rays from the insertion point $x_0$, in bands of width $2\epsilon$. The two points of the bilocal (orange curves, and the bilocal at three times) are at $x_0\mp\sqrt{t^2 + \epsilon^2}$. (b) The profiles of the two pulses at the same three times, each normalized to its maximum, with the two points of the bilocal (dots) marked $1$ and $2$. The bars under each point give its share of the left-moving momentum (teal) and of the right-moving momentum (blue), the fractions $\lambda_a$ and $\bar\lambda_a$ of \cref{eq:quenchmoments}, on a scale of their own. An outline marks a full share. At $t = 0$ the two profiles coincide and the two points share both sectors equally, and for $t\gg\epsilon$ each point carries one sector and follows its pulse.}
	\label{fig:pulses}
\end{figure}
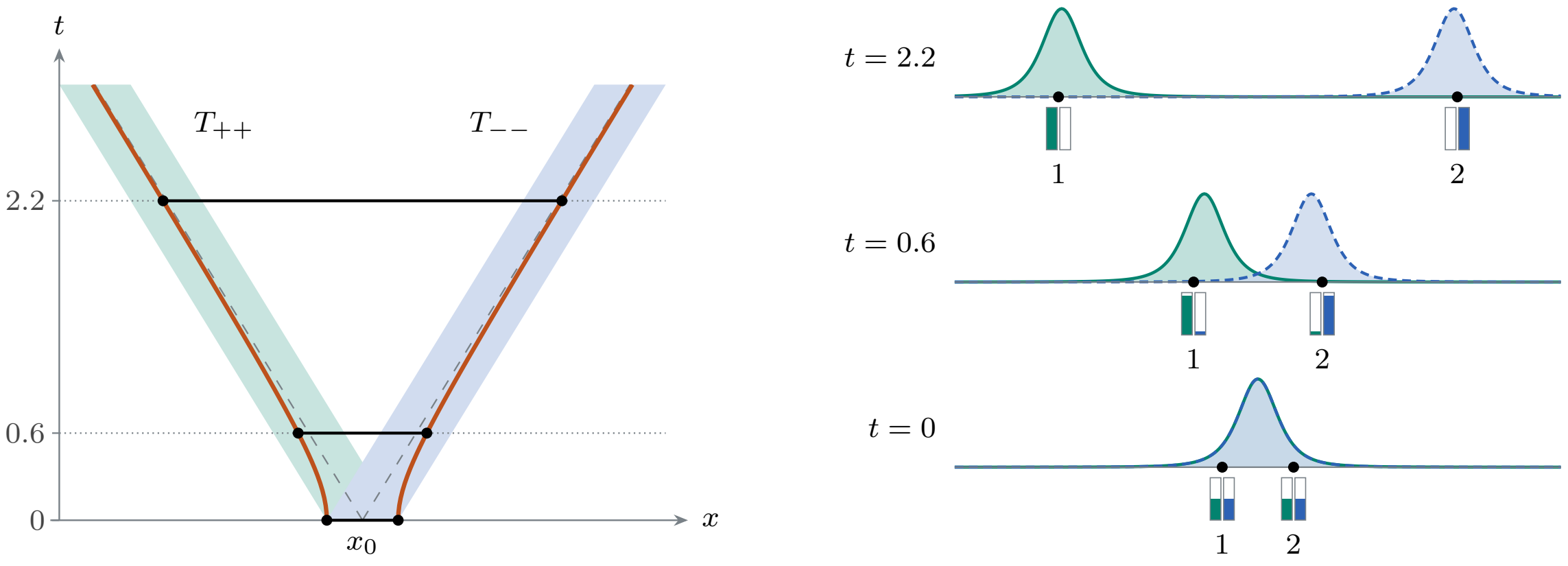

The weights $h$ and $\bar h$ are positive and need not be equal. The two points of \cref{eq:quenchbilocalmap} should not be identified with the two pulses of \cref{eq:Tprofile} (\cref{fig:pulses}). Each pulse is one chiral sector, centred at $x_0\mp t$ with width $\epsilon$, and each point of the bilocal carries momentum of both sectors. With the fractions $\lambda_a$ the pair of points reproduces the total momentum, the mean position and the width of the left-moving pulse, and with the fractions $\bar \lambda_a$ those of the right-moving pulse. At $t=0$ the two points are at $x_0\mp \epsilon$ and share both sectors equally. For $t\gg \epsilon$ the left point carries almost all of the left-moving momentum, $\lambda_1 \to 1$, and the right point carries most of the right-moving momentum, so that the endpoints follow the two pulses. The corner momentum $K_Q$ is made of the components with which the two points move apart, and $K_P$ of those with which they approach each other. The bilocal \cref{eq:quenchbilocalmap} is the equal-time member of the two-parameter family of bilocals with the charges \cref{eq:quenchcharges}, and the others are obtained from it by the flows of $h$ and $\bar h$. It is a representative of the six charges of the state, and it is \emph{not} a statement that the state is localized at two points.

\subsection{Infalling image}\label{subsec:quenchimage}
\begin{resultframe}
For a scalar primary of dimension $\Delta$, with $h = \bar h = \frac\Delta2$, inserted at $x_0$ on the line and smeared over the scale $\epsilon$, the state has the energy $E = \frac\Delta\epsilon$. At the time $t$ the bilocal \cref{eq:quenchbilocalmap} with the six conformal charges of the state has its points at $x_0\mp R(t)$, with $R(t) = \sqrt{t^2+\epsilon^2}$, and positive momenta. The covariant map sends it to the particle
\begin{equation}
	x^\pm = t\pm x_0,\qquad z = R(t),\qquad p_\pm = \frac E2,\qquad p_z = -\frac{Et}{R(t)}\,,\qquad \theta = p_\theta = 0\,,\label{eq:quenchimage}
\end{equation}
of mass $\Delta$, which falls into the bulk at $X = x_0$ and sits at the maximum of the exact bulk wavefunction \cref{eq:quenchwave} at every time.
\end{resultframe}
\Cref{app:spinningquench} gives the image for general $h$ and $\bar h$. \Cref{eq:quenchimage} is the phase-space point of the infalling particle at time $t$, with depth $z(t) = \sqrt{t^2 + \epsilon^2}$, energy $p_+ + p_- = E$ and momentum into the bulk $-p_z = \frac{Et}{R}$. The worldline action of a particle of mass $m$ on the Poincar\'e patch, with $t$ as parameter and at fixed $X$, has the Lagrangian
\begin{equation}
	\mathcal L = -\frac mz\sqrt{1 - \dot z^2}\,.
\end{equation}
It follows that the canonical momentum is 
\begin{equation}
	\pd{\mathcal L}{\dot z} = \frac{m\dot z}{z\sqrt{1-\dot z^2}}\,.
\end{equation}
For $z = \sqrt{t^2 + \epsilon^2}$, this gives $\frac{mt}{\epsilon z}$ which agrees with $-p_z$ for $m = \epsilon E = \Delta$.

Three properties of the image follow from \cref{subsec:mapstructure}. The particle is on the RT geodesic of the bilocal, as every scalar image is. It sits at the top of that geodesic, because its proper position along the geodesic is the mean rapidity $\bar y$ of \cref{eq:meanrapidity}, and both corner rapidities vanish when $k_{1\,+} = k_{2\,-}$ and $k_{2\,+} = k_{1\,-}$, in particular $y = 0$. And its mass is the dimension, $m = Wz = \Delta$ with $W = \frac\Delta R$, which is the classical form of the relation between mass and dimension. This step uses the fact that the map intertwines the conformal generators. The bilocal and the particle carry the same six charges, and a massive geodesic together with the time $t$ is fixed by them. The comparison is classical. The particle is a probe of mass $m = \Delta$ released with the energy $E = a_0$. The image \cref{eq:quenchimage} is that of the classical representative \cref{eq:quenchbilocalmap} of the six mean charges. It is \emph{not} the image of the wavefunction \cref{eq:quenchbilocalwave} under the transformation \cref{eq:mapkernel} which is not defined in this regime. For a scalar operator it is nevertheless where the exact bulk wavefunction of the family of $O$ is the largest. By \cref{eq:quenchpeak,eq:quenchmomentum}, at every bulk time $T = t$ the magnitude of \cref{eq:quenchwave} is largest at $X = x_0$, $z = R(t)$, and the gradient of its phase there is the momentum of \cref{eq:quenchimage}. This holds for every $\Delta$, also when the wave is broad. The probe has mass $m = \Delta$, while the field has squared mass $\Delta(\Delta-2)$.

\begin{figure}[htbp]
	\centering
	\begin{minipage}[b]{.33\textwidth}\centering
		\begin{tikzpicture}[x=0.82cm,y=1.35cm]
			\begin{scope}
				\clip (-2.35,-0.45) rectangle (2.35,2.3);
				\foreach \t/\R in {0/0.4,0.8/0.8944,1.6/1.6492}{
					\draw[black!35,line width=.4pt] (-\R,\t)--(0,{\t+\R})--(\R,\t)--(0,{\t-\R})--cycle;
				}
				\draw[figaux,dashed] (0,0)--(-2.35,2.35) (0,0)--(2.35,2.35);
				\draw[very thick,figO] plot[domain=-0.45:2.3,samples=70] ({-sqrt(\x*\x+0.16)},{\x});
				\draw[very thick,figO] plot[domain=-0.45:2.3,samples=70] ({sqrt(\x*\x+0.16)},{\x});
				\foreach \t/\R in {0/0.4,0.8/0.8944,1.6/1.6492}{ \draw[thick] (-\R,\t)--(\R,\t); }
			\end{scope}
			\draw[figaxis] (-2.4,-0.45)--(2.55,-0.45) node[right,figlab]{$x$};
			\draw[figaxis] (-2.35,-0.45)--(-2.35,2.5) node[above,figlab]{$t$};
			\foreach \t in {0,0.8,1.6}{ \draw[figaux] (-2.35,\t)--(-2.42,\t); \node[figlab,left] at (-2.4,\t) {$\t$}; }
			\draw[figaux] (0,-0.45)--(0,-0.5); \node[figlab,below] at (0,-0.48) {$x_0$};
		\end{tikzpicture}
		\figpanel{a}{boundary}
	\end{minipage}\hfill
	\begin{minipage}[b]{.31\textwidth}\centering
		\begin{tikzpicture}[x=0.98cm,y=0.98cm]
			\draw[figaxis] (-2.0,0)--(2.2,0) node[right,figlab]{$X$};
			\draw[figaxis] (-1.9,0)--(-1.9,2.1) node[above,figlab]{$z$};
			\foreach \R in {0.4,0.8944,1.6492}{ \draw[black!45,line width=.6pt] (\R,0) arc (0:180:\R); }
			\draw[figO,line width=.8pt,figflow] (0,0.4)--(0,2.0);
			\foreach \R/\t in {0.4/0,0.8944/0.8,1.6492/1.6}{ \node[figdot] at (0,\R) {}; \node[figlab,anchor=west,inner sep=1pt] at (0.2,{\R+0.15}) {$t=\t$}; }
			\draw[figaux] (0,0)--(0,-0.06); \node[figlab,below] at (0,-0.04) {$x_0$};
		\end{tikzpicture}
		\figpanel{b}{bulk}
	\end{minipage}\hfill
	\begin{minipage}[b]{.33\textwidth}\centering
		\begin{tikzpicture}[x=0.56cm,y=2.4cm]
			\fill[figO!18] plot[domain=0:6,samples=60] ({\x},{0.5+0.5*\x/sqrt(\x*\x+1)}) -- plot[domain=6:0,samples=60] ({\x},{0.5-0.5*\x/sqrt(\x*\x+1)}) -- cycle;
			\draw[figaxis] (0,0)--(6.5,0) node[right,figlab]{$t/\epsilon$};
			\draw[figaxis] (0,0)--(0,1.15);
			\foreach \x in {2,4,6}{ \draw[figaux] (\x,0)--(\x,-0.025); \node[figlab,below] at (\x,-0.02) {$\x$}; }
			\foreach \y/\l in {0/0,0.5/{\frac12},1/1}{ \draw[figaux] (0,\y)--(-0.12,\y); \node[figlab,left] at (-0.1,\y) {$\l$}; }
			\draw[figaux,densely dotted] (0,1)--(6.3,1);
			\draw[thick,figT] plot[domain=0:6,samples=60] ({\x},{0.5+0.5*\x/sqrt(\x*\x+1)});
			\draw[thick,figB] plot[domain=0:6,samples=60] ({\x},{0.5-0.5*\x/sqrt(\x*\x+1)});
			\node[figlab,above] at (3.6,0.985) {$E_Q/E$};
			\node[figlab,above] at (3.6,0.03) {$E_P/E$};
			\draw[{Stealth[length=3pt]}-{Stealth[length=3pt]},line width=.4pt] (4.6,0.03)--(4.6,0.985);
			\node[figlab,right] at (4.6,0.5) {$-\frac{p_z}{E}$};
		\end{tikzpicture}
		\figpanel{c}{corner energies}
	\end{minipage}
	\caption{The bilocal of a local quench on the line. (a) The points of the bilocal (orange) approach the light rays from the insertion point (dashed). The horizontal segments are the bilocal at $t = 0$, $0.8$ and $1.6$ for $\epsilon = 0.4$, with their causal diamonds. (b) The RT geodesics of these three bilocals. The infalling particle (dots) is at their tops, at the depth $z = R(t)$ of \cref{eq:quenchimage}. The size of the bilocal in (a) is the depth of the particle in (b), and its square measures the complexity (\cref{subsubsec:quenchsize}). (c) The corner energies of \cref{eq:quenchcornerenergies} in units of the energy $E$ of the state. Their sum is constant, $E_P$ decays, and their difference (shaded) is the momentum of the particle into the bulk, $-p_z = E_Q - E_P$.}
	\label{fig:quench}
\end{figure}
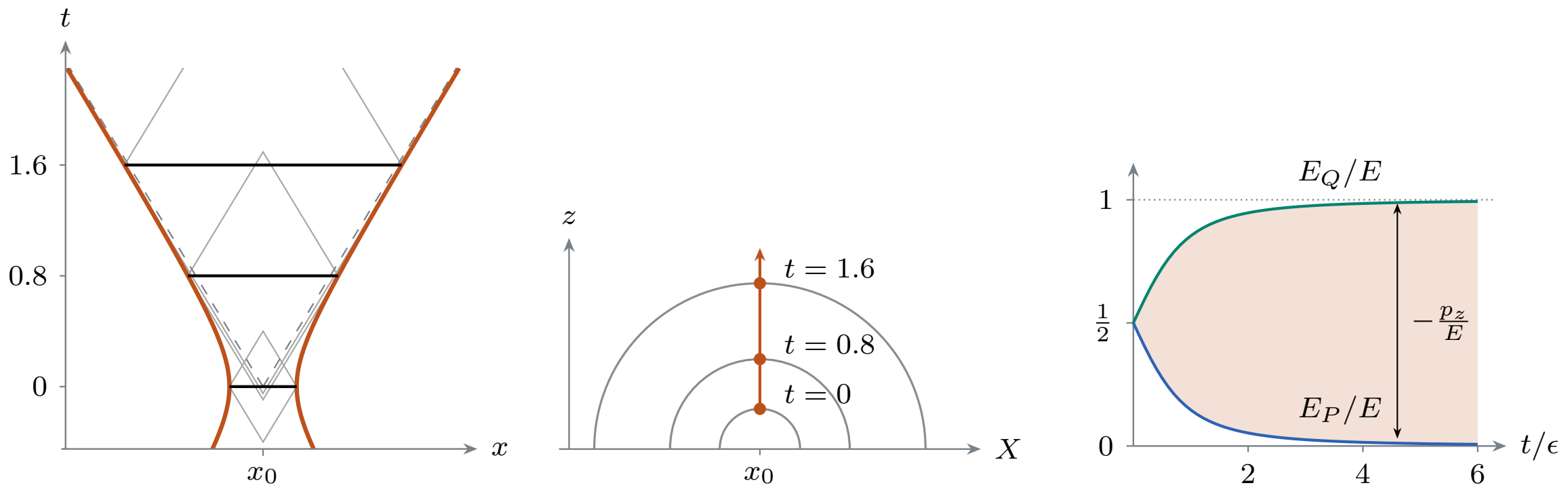

The corner energies \cref{eq:energyfrommomentum} are,
\begin{equation}
	E_P = \frac E2\pts*{1 - \frac tR},\qquad E_Q = \frac E2\pts*{1 + \frac tR}\,,\label{eq:quenchcornerenergies}
\end{equation}
and 
\begin{equation}
	2\sqrt{E_P E_Q} = \frac\Delta R\,.
\end{equation}
The corner energies add up to the energy of the state, and their geometric mean is fixed by the weight and it decreases as the bilocal grows. Since the sum is conserved, only their difference carries the time dependence. The momentum into the bulk is their difference, $-p_z = E_Q - E_P$, and 
\begin{equation}
	P_\rho = zp_z = -R(E_Q - E_P) = -Et,\qquad \dot C_K = -\frac{P_\rho }{\epsilon} = \frac{R}{\epsilon}(E_Q - E_P) = \frac{\Delta t}{\epsilon^2}\,.\label{eq:quenchline}
\end{equation}
The first equation is a property of the image. The second is the relation of~\cite{Caputa:2024sux}, and it expresses the rate of the complexity through boundary quantities, the half-size $R$ of the bilocal and the difference of the energies of the components with which its points move apart and approach each other. With $\sigma_{\rm mod}$ from \cref{eq:cornerrapidityQ}, which for this equal-time pair is the rapidity $\varsigma$ with which the image crosses its RT geodesic \cref{eq:geomformscalar},
\begin{equation}
	\sigma_{\rm mod} = \frac12\log\frac{E_Q}{E_P} = \operatorname{arcsinh} \frac{t}{\epsilon}\,.
\end{equation}
And the spread complexity expressed in terms of it is,
\begin{equation}
	C_K = \frac{\Delta}{2}\sinh^2 \sigma_{\rm mod}\,.
\end{equation}
\Cref{fig:quench} shows the bilocal, the RT geodesics with the particle at their tops, and the corner energies. 

\subsection{Bulk and boundary forms of the complexity}\label{subsec:quenchkilling}
Spread complexity itself is the value of a compact generator of the conformal algebra. On the boundary this value is a distance between charges and, in some sense, a \emph{size} of the bilocal, and in the bulk it is a Killing energy. Reference~\cite{Li:2025fqz} showed that for the state \cref{eq:quenchstate} the complexity is given by a hyperbolic distance $d$,
\begin{equation}
	C_K = \Delta(\cosh d -1)\,,
\end{equation}
and that $C_K + \Delta$ in the bulk is the energy of the particle measured by an observer, and that the rate of complexity is proportional to the radial momentum measured by the same observer.  We go through this derivation in our setup and indicate what the map contributes. We first derive the distance between the charges, and then the Killing energy. And finally we evaluate the same generator on the bilocal, where the complexity measures its size with each endpoint weighted by its energy. 

\subsubsection{Distance between charges}\label{subsubsec:quenchdistance}
By \cref{eq:CKgenerator}, complexity is the expectation value of a generator. The generators of one chiral sector correspond to vector fields on the line. For 
\begin{equation}
	\kappa(u)\equiv c_{-1} + c_0 u + c_1 u^2\,,
\end{equation}
let 
\begin{equation}
	L(\kappa) = c_{-1}L_{-1} + c_0L_0 + c_1L_1\,.
\end{equation}
On a bilocal $L(\kappa) = \sum_a k_a \kappa(u_a)$, and its flow moves the points along $\kappa$. The type of a generator is decided by the zeros of $\kappa$, which are the fixed points of its flow. $L_{-1}$, with $\kappa =1$ and a double zero at $u=\infty$, generates translations, and $L_0$, with $\kappa = u$ and zeros at $0$ and $\infty$, generates dilatations. A generator whose vector field has no real zero is compact. Its flow is a rotation about a point $\mathsf v$ of the upper half plane where $\kappa$ vanishes together with its complex conjugate. When normalized so that its flow has period $2\pi$ and 
\begin{equation}
	\kappa_{\mathsf v}(u) = \frac{\absv{u - \mathsf v}^2}{2\Im\mathsf v}\,,
\end{equation}
it is 
\begin{equation}
	\hat L_0[\mathsf v]  = L(\kappa_{\mathsf v}) = \frac{L_1 - 2(\Re \mathsf v)L_0 + \absv{\mathsf v}^2 L_{-1}}{2\Im\mathsf v}\,.\label{eq:compactgen}
\end{equation}
And 
\begin{equation}
	\hat L_0[i] = \frac12(L_1 + L_{-1})
\end{equation}
is the rotation about $i$.

For states \cref{eq:quenchstate}, $\hat h = \Delta$ and $\hat L_0$ is the compact element of the conformal algebra whose M\"obius action fixes the complexified insertion point in each lightcone coordinate. In one chiral sector a charge $(L_{-1}, L_0, L_1)$ with $L_{-1}L_1 - L^2_0 = h^2 > 0$ corresponds to the point 
\begin{equation}
	\mathsf u = \frac{L_0 + ih}{L_{-1}}\,,
\end{equation}
of the upper half plane. For the two sectors these are the points $\mathsf u_+$ and $\mathsf u_-$ of \cref{eq:chargeroots}. On the line \cref{eq:quenchcharges} gives 
\begin{equation}
	\mathsf u_\pm = \pm x_0 + i\epsilon = u^\pm_0\,.
\end{equation}
Conversely, 
\begin{equation}
	L_{-1} = \frac{h}{\Im\mathsf u},\qquad L_0 = \frac{h\Re \mathsf u}{\Im\mathsf u},\qquad L_1 = \frac{h\absv{\mathsf u}^2}{\Im \mathsf u}\,.
\end{equation}
We emphasize that $\mathsf u$ denotes the charges of a state, and $\mathsf v$ denotes a generator.  Inserting the charges into \cref{eq:compactgen} gives
\begin{equation}
	\hat L_0[\mathsf v] = \frac{h}{2\Im\mathsf u\Im\mathsf v}\sq*{\absv{\mathsf u}^2 - 2(\Re\mathsf u)(\Re\mathsf v) + \absv{\mathsf v}^2} = h\cosh d(\mathsf u, \mathsf v)\,,\label{eq:compactvalue}
\end{equation}
with $d$ denoting the hyperbolic distance between the two points. 

The complexity follows in four steps. First, the Krylov generator $\hat L_0$ \cref{eq:CKgenerator} is an element of the conformal algebra. The state $\ketv{\psi(0)}$ is the lowest-weight state, with eigenvalue $h + \bar h = \Delta = \hat h$ of the compact generator $\hat L_0[\mathsf u_+] + \hat{\bar L}_0[\mathsf u_-]$, whose labels are those of the charges of the state itself. Second, in the Heisenberg picture this generator evolves into 
\begin{equation}
	\hat L_0[\mathsf u_+] + \hat{\bar L}_0[\mathsf u_-]\longrightarrow \hat L_0[g_t\mathsf u_+] + \hat{\bar L}_0[g_t\mathsf u_-]\,,
\end{equation}
where $g_t$ is the M\"obius map of time evolution on a lightcone coordinate, because conjugation by $e^{iHt}$ moves the fixed points of the vector field. Third, the expectation value of a generator is linear in those of $L_{-1}$, $L_0$ and $L_1$, so $\braketv{\psi(0)}{\hat L_0[\mathsf v]}{\psi(0)}$ is \cref{eq:compactgen} evaluated on the charges \cref{eq:quenchcharges}, and no classical approximation is involved. And finally, the charges satisfy \cref{eq:avgCasimir}, and thus \cref{eq:compactvalue} follows. Hence
\begin{equation}
	C_K(t) = h\pts*{\cosh d(\mathsf u_+,g_t\mathsf u_+) - 1} + \bar h\pts*{\cosh d(\mathsf u_-,g_t\mathsf u_-) - 1} = \Delta(\cosh d_t - 1)\,,\label{eq:CKdistance}
\end{equation}
where $d_t$ is the common value of the two distances which are equal because both sectors have the same regulator. On the line $g_t$ is the translation by $t$, and 
\begin{equation}
	\cosh d_t - 1 = \frac{t^2}{2\epsilon^2}\,.
\end{equation}
At finite temperature, in the coordinate $u^+ = \frac{e^{\nu v^+}}{\nu}$, $g_t$ is the dilatation by $e^{\nu t}$ so
\begin{equation}
	\cosh d_t - 1 = \frac{2\sinh^2\frac{\nu t}{2}}{\sin^2 \nu \epsilon}\,.
\end{equation}
On the circle, in the coordinate $u^\pm = \tan \frac{v^\pm}{2}$, $g_t$ is the rotation about $i$ so 
\begin{equation}
	\cosh d_t - 1 = \frac{2\sin^2 \frac{t}{2}}{\sinh^2 \epsilon}\,.
\end{equation}
These agree with \cref{eq:lanczosdata}.

For a scalar operator \cref{eq:CKdistance} is the Krylov state distance of~\cite{Li:2025fqz} written here with the weights split between the two chiral sectors. The argument above uses only the equality of the six charges, and it applies to a coherent state in one irreducible representation of $SL(2,\bbR)\times SL(2,\bbR)$. For a general state, the position operator of the Krylov chain is \emph{not} a generator.

\subsubsection{Killing energy}\label{subsubsec:quenchkillingenergy}
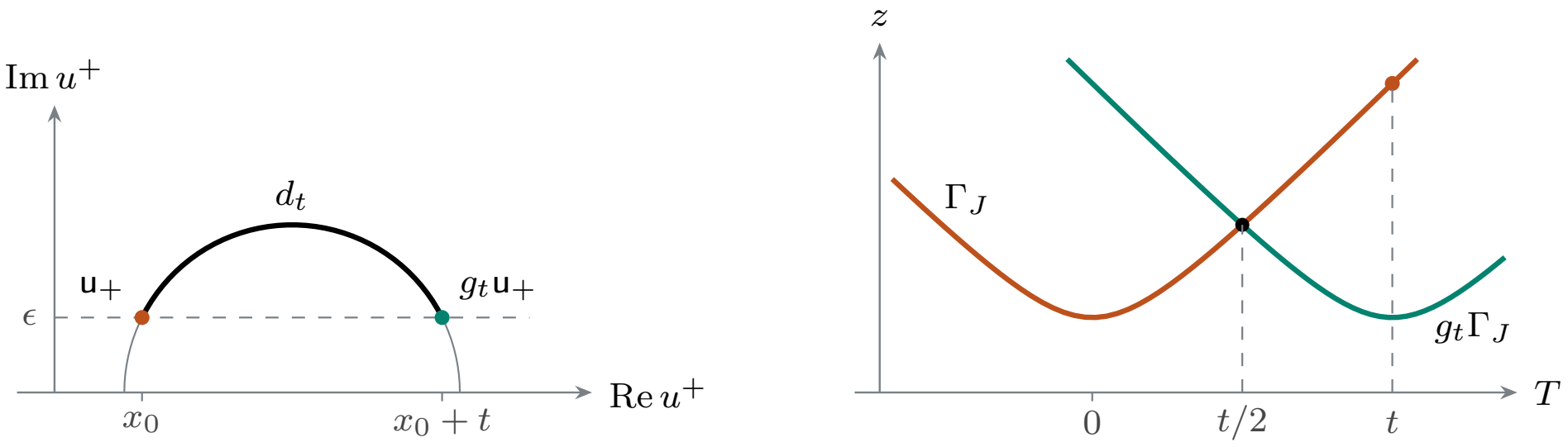
\begin{figure}[htbp]
	\centering
	\begin{tikzpicture}[scale=1.0]
		\begin{scope}
			\draw[figaxis] (-0.6,0)--(4.0,0) node[right,figlab]{$\Re u^+$};
			\draw[figaxis] (-0.3,0)--(-0.3,2.3) node[above,figlab]{$\Im u^+$};
			\draw[figaux,dashed] (-0.3,0.6)--(3.5,0.6);
			\draw[figG,line width=.4pt] plot[domain=0:180,samples=60] ({1.6+1.342*cos(\x)},{1.342*sin(\x)});
			\draw[very thick] plot[domain=26.6:153.4,samples=40] ({1.6+1.342*cos(\x)},{1.342*sin(\x)});
			\node[figdot] at (0.4,0.6) {}; \node[figlab,above left] at (0.4,0.6) {$\mathsf u_+$};
			\node[circle,fill=figT,inner sep=0pt,minimum size=3.4pt] at (2.8,0.6) {}; \node[figlab,above right] at (2.8,0.6) {$g_t\mathsf u_+$};
			\draw[figaux] (0.4,0)--(0.4,-0.07); \node[figlabg] at (0.4,-0.24) {$x_0$};
			\draw[figaux] (2.8,0)--(2.8,-0.07); \node[figlabg] at (2.8,-0.24) {$x_0+t$};
			\node[figlab] at (1.6,1.58) {$d_t$};
			\node[figlabg] at (-0.5,0.6) {$\epsilon$};
			\node at (1.6,-0.8) {\figpaneltext{a}{charges in the upper half plane}};
		\end{scope}
		\begin{scope}[shift={(8.0,0)}]
			\draw[figaxis] (-1.9,0)--(3.4,0) node[right,figlab]{$T$};
			\draw[figaxis] (-1.7,0)--(-1.7,2.8) node[above,figlab]{$z$};
			\draw[very thick,figO] plot[domain=-1.6:2.6,samples=50] ({\x},{sqrt(\x*\x+0.36)});
			\draw[very thick,figT] plot[domain=-0.2:3.3,samples=50] ({\x},{sqrt((\x-2.4)*(\x-2.4)+0.36)});
			\fill (1.2,1.342) circle (1.6pt);
			\node[figdot] at (2.4,2.474) {};
			\node[figlab] at (-1.0,1.55) {$\Gamma_J$};
			\node[figlab] at (3.05,0.52) {$g_t\Gamma_J$};
			\draw[figaux,dashed] (1.2,0)--(1.2,1.342); \node[figlabg] at (1.2,-0.24) {$t/2$};
			\draw[figaux,dashed] (2.4,0)--(2.4,2.474);
			\node[figlabg] at (2.4,-0.24) {$t$};
			\draw[figaux] (0,0)--(0,-0.07); \node[figlabg] at (0,-0.24) {$0$};
			\node at (0.8,-0.8) {\figpaneltext{b}{worldlines in the bulk}};
		\end{scope}
	\end{tikzpicture}
	\caption{The spread complexity as a distance and as a Killing energy, on the line, drawn for $t = 4\epsilon$. (a) The charges of one chiral sector of the state are the point $\mathsf u_+ = x_0 + i\epsilon$ of the upper half plane. Time evolution moves the reference point to $g_t\mathsf u_+$, and the complexity is given by the hyperbolic distance $d_t$ between the two points, \cref{eq:CKdistance}. (b) In the bulk the two points are two worldlines, that of the infalling particle, $\Gamma_J$ (orange; the orange dot is the particle at the time $t$), and its translate $g_t\Gamma_J$ (teal). They cross at $T = \frac t2$ (black dot), and $\cosh d_t$ is their relative Lorentz factor there, \cref{eq:killingenergy}.}
	\label{fig:killing}
\end{figure}

In the bulk these generators are the Killing charges of the probe. The pair $(\mathsf u_+, \mathsf u_-)$ labels its worldline $\Gamma_J$, the worldline of the charges \cref{eq:chargeworldline}, and the compact generator is the Killing vector of proper time along the translated worldline $g_t\Gamma_J$, a global-time rotation centred on that worldline. Therefore,
\begin{equation}
	C_K(t) + \Delta = m\cosh d_t\,,\label{eq:killingenergy}
\end{equation}
where 
\begin{equation}
	\cosh d_t = (X\cdot X_t)(V\cdot V_t) - (X\cdot V_t)(V\cdot X_t)\,.\label{eq:product}
\end{equation}
The tuple $(X, V)$ denotes a point and a unit velocity of $\Gamma_J$ and $(X_t, V_t)$ those of $g_t\Gamma_J$. The product is the inner product of the bivectors $X\wedge V$ and $X_t\wedge V_t$ of the two worldlines, and it does not depend on the points chosen. On the Poincar\'e patch (\cref{fig:killing}), $\Gamma_J$ is
\begin{equation}
	X = x_0,\qquad T^2 = z^2 - \epsilon^2\,,
\end{equation}
and $g_t\Gamma_J$ is
\begin{equation}
	X = x_0,\qquad (T-t)^2 = z^2 - \epsilon^2\,.
\end{equation}
The product in \cref{eq:product} then equals $1 + \frac{t^2}{2\epsilon^2}$. The spread complexity is the kinetic energy of the probe, \emph{i.e.} its Killing energy minus its rest mass, in the rest frame of a copy released at a time $t$ in the future. On the line this gives $C_K = \frac{\Delta t^2}{2\epsilon^2}$, as in \cref{eq:lanczosdata}. Like the other results of this section, it concerns a single primary and a classical probe. This is the statement of~\cite{Li:2025fqz} in which the frame is that of a bulk observer and the expectation values of the generators are related to the momentum of a bulk probe in the semiclassical limit. Here the particle and its charges are the image of a bilocal \cref{eq:quenchbilocalmap} under the covariant map.

On the line, the rate of complexity also follows from the generator itself. As $t$ grows, the centre $g_t \mathsf u_\pm$ of the compact generator moves, and differentiating its value gives
\begin{equation}
	\dot C_K = -\frac1\epsilon\pts*{L_0 - (t+x_0)L_{-1} + \bar L_0 - (t-x_0)\bar L_{-1}} = -\frac{zp_z}{\epsilon} = -\frac{P_\rho}{\epsilon}\,.
\end{equation}
Geometrically, the worldlines $\Gamma_J$ and $g_t\Gamma_J$ cross at $T = \frac t2$. There $X = X_t$ and the product \cref{eq:product} reduces to $-V \cdot V_t$, and $\cosh d_t$ is their relative Lorentz factor. On the line, 
\begin{equation}
	\cosh d_t - 1 = \frac{t^2}{2\epsilon^2} = \frac{1}{2}\sinh^2 \sigma_{\rm mod}\,.
\end{equation}
And thus \cref{eq:killingenergy} is equivalent to $C_K = \frac\Delta 2\sinh^2 \sigma_{\rm mod}$ of \cref{subsec:quenchimage}.
\subsubsection{Size of the bilocal}\label{subsubsec:quenchsize}
We have expressed the complexity through the charges with \cref{eq:CKdistance}. Evaluated on the bilocal \cref{eq:quenchbilocalmap} itself, the same generator gives a statement about its size. On a bilocal, the generator whose expectation value is $C_K + \Delta$ at time $t$ is
\begin{equation}
	\sum_a \sq*{k_{a\,+}\kappa^+_t(u^+_a) + k_{a\,-}\kappa^-_t(u^-_a)}\,,
\end{equation}
where on the line 
\begin{equation}
	\kappa^\pm_t(u) = \frac1{2\epsilon}\sq*{(u\mp x_0 - t)^2 + \epsilon^2}\,,
\end{equation}
are the vector fields of the compact generators that fix $g_t\mathsf u_\pm$. At a point of an equal-time bilocal, $u^\pm_a = t\pm x_a$, both vector fields take the same value $f(x_a - x_0)$, so that 
\begin{equation}
	C_K(t) + \Delta = \sum_a E_a f(x_a - x_0)\,,\label{eq:quenchsize}
\end{equation}
where $E_a = k_{a\,+} + k_{a\,-}$ and 
\begin{equation}
	f(x) = \frac{x^2 + \epsilon^2}{2\epsilon}\,.\label{eq:sizeforiginal}
\end{equation}
The complexity is a sum of the energy of the point times a function of its distance from the insertion point. Let 
\begin{equation}
	X_E = \frac{E_1 x_1 + E_2 x_2}{E}\,,
\end{equation}
be the energy-weighted centre and 
\begin{equation}
	\sigma^2_E = \frac{E_1 E_2(x_2 - x_1)^2}{E^2}
\end{equation}
be the squared width of the bilocal. Here $E_a$ denotes the energy of the endpoint $a$, and $E_P$ and $E_Q$ are the corner energies of \cref{eq:quenchcornerenergies}. Then \cref{eq:quenchsize} reads,
\begin{equation}
	C_K(t) = \frac{E}{2\epsilon}\sq*{(X_E - x_0)^2 + \sigma_E^2 - \epsilon^2}\,,\label{eq:sizedecomp}
\end{equation}
and for \cref{eq:quenchbilocalmap} one finds
\begin{equation}
	X_E - x_0 = \upsilon_E t,\qquad \sigma_E^2 = \epsilon^2 + (1-\upsilon_E^2)t^2\,,\label{eq:driftspread}
\end{equation}
where 
\begin{equation}
	\upsilon_E \equiv \frac{\bar h - h}{\bar h + h} = \frac{\bar h - h}{\Delta}\,.
\end{equation}
For a scalar operator the centre stays at $x_0$ and $\sigma_E = R$. The complexity is then the growth of the squared size of the bilocal in units of the smearing scale, 
\begin{equation}
	C_K(t) = \Delta\frac{R(t)^2 - \epsilon^2}{2\epsilon^2},\qquad (h = \bar h)\,.
\end{equation}
Since the image of the bilocal is at depth $z = R$, the size of the bilocal on the boundary is the radial position of the particle in the bulk, and this equation is equivalent to \cref{eq:CKdistance} written in terms of that position. For unequal weights $h, \bar h$, the two sectors carry different energies and the centre drifts with the velocity $\upsilon_E$ in the direction in which the sector with the larger weight moves. \Cref{eq:sizedecomp} splits the complexity into the contribution of the drift and that of the spreading, and one can see that their sum depends only on $\Delta$.

On the other backgrounds, \cref{eq:quenchsize} holds for the equal-time bilocals of \cref{subsec:quenchthermal}, with $E_a$ the energy in the boundary frame and $f$ the vector field of the compact generator written in terms of the coordinate of the boundary, 
\begin{equation}
	\begin{aligned}
		\text{(finite temperature)}\qquad f(x) &= \frac{\cosh \nu x - \cos \nu \epsilon}{\nu \sin\nu \epsilon}\,,\\
		\text{(circle)}\qquad f(x) &= \frac{\cosh \epsilon - \cos x}{\sinh\epsilon}\,.\label{eq:sizef}
	\end{aligned}
\end{equation}
Both reduce to \cref{eq:sizeforiginal} when $\nu x$ and $\nu \epsilon$ or $x$ and $\epsilon$ are small.

The same statement can be made for the energy density of the state without reference to the bilocal. A generator is the integral of the stress tensor against its vector field, so
\begin{equation}
	C_K(t) + \Delta = \int\dx x\; \mathcal T(x,t)f(x-x_0)\,,
\end{equation}
where $\mathcal T$ is the energy density
\begin{equation}
	\mathcal T = \avg{T_{++}} + \avg{T_{--}}\,.
\end{equation}
On the line $f$ is quadratic, so the complexity is $\frac1{2\epsilon}$ times the second moment of the energy density about the insertion point with its value at $t=0$ subtracted. On the circle and at finite temperature, $\mathcal T$ is the excess over the unperturbed state, and $f$ is the pullback of the vector field of the compact generator. At finite temperature the integral runs over both exteriors of the thermofield double, because the pulses of the two sectors, which in the Poincar\'e frame have the form \cref{eq:Tprofile}, extend to the half-lines $u^+<0$ and $u^->0$ that form the left boundary. On the left exterior, in the coordinate $\xi$ of \cref{eq:leftBTZ} at $t_L = -t$, the pullback is \cref{eq:sizef} with $\cos\nu\epsilon \to -\cos\nu\epsilon$. The two-point form \cref{eq:quenchsize}, which uses only the total charges, is exact with both points of the bilocal on the side of the insertion.\footnote{For a free nonrelativistic particle in flat space, the spread complexity of a Gaussian wave packet is proportional to $\sigma(t)^2 - \sigma(0)^2$, with $\sigma$ the width of the packet~\cite{Li:2026pdh}. The complexity there measures dispersive broadening. For the coherent states of $\operatorname{AdS}$ the packet does not disperse, and the complexity is governed by the classical motion of the particle. \Cref{eq:sizedecomp} has the same form as the flat-space relation, but on the boundary.} The particle falls into $\operatorname{AdS}$ without dispersing, and on the boundary its fall is the growth of the size of the bilocal. This size is \emph{not} the separation of the two pulses. At $t = 0$, the pulses coincide while the endpoints are $2\epsilon$ apart, and only for $t\gg \epsilon$ does $2\sqrt{t^2 + \epsilon^2}$ approach the separation $2\absv t$ of the pulses.

The three forms rest on the same data. The charges are expectation values in the state, the sums $\sum_a k_{a\,\pm} (u^{\pm}_a)^{n+1}$ on the bilocal and Killing charges in the bulk, with the Casimirs $h^2$ and $\bar h^2$ in each reading. Their labels $\mathsf{u}_\pm$ are the poles of the wavefunction \cref{eq:quenchbilocalwave}, the weighted mean plus $i$ times the weighted spread of the two points, and the worldline of the particle. A compact generator centred at $\mathsf v_\pm$ is a weighted sum over the two points on the bilocal and the energy conjugate to the proper time along the worldline labelled by $\mathsf v_\pm$ in the bulk, and for $\mathsf v_\pm = \mathsf u_\pm$ it is the position on the Krylov chain.

\subsection{Unified form of the relations}\label{subsec:quenchthermal}
The image of \cref{subsec:quenchimage} was found on the line, where time evolution acts on each lightcone coordinate as a translation. At finite temperature it acts as a dilatation and on the circle as a rotation. The sign of $\hat\omega^2$ in \cref{eq:lanczosdata} distinguishes the three cases. The complexity therefore grows exponentially at finite temperature and returns to zero with period $2\pi$ on the circle. We construct the bilocal and its image in these two cases. The rate of the complexity is then proportional to the proper radial momentum of the particle without approximation, and the three cases take a common form. 

Consider a scalar operator, $h = \bar h$. In the rest of this section $E_P$ and $E_Q$ denote the corner energies of the boundary-frame momenta $\ell_{a\,\pm}$ of \cref{subsec:transport}. The momenta are positive and the lift \cref{eq:boundarylift} preserves their signs. The bilocal is
\begin{equation}
\ell_{2\,+} = \ell_{1\,-} = \frac12 E_P,\qquad	\ell_{1\,+} = \ell_{2\,-} = \frac12 E_Q\,,\label{eq:thermalbilocal}
\end{equation}
so its corner momenta are at rest in the boundary frame,
\begin{equation}
	y_{\rm frame}\equiv \frac12\log\absv*{\frac{\ell_{2\,-}}{\ell_{1\,+}}} = 0\,.
\end{equation}
This should not be confused with the Poincar\'e rapidity $y$ of \cref{eq:cornerrapidityQ}, which is a different, frame-dependent quantity. At finite temperature, $y = \nu(t -\xi_0)$, and the mean corner rapidity of \cref{eq:meanrapidity} is $\bar y = -\nu\xi_0$. On the circle $y$ vanishes identically only for an insertion at the centre of the Poincar\'e patch $x_0 = 0$. The half-size of the bilocal is given in closed form by
\begin{equation}
	R = \sqrt{t^2 + \epsilon^2},\qquad \sinh\nu\xi_0 = \frac{\sqrt{\cosh^2 \nu t - \cos^2 \nu\epsilon}}{\cos \nu\epsilon},\qquad \cos\Theta = \frac{\cos t}{\cosh\epsilon}\,,\label{eq:quenchsizes}
\end{equation}
on the line, at finite temperature and on the circle respectively. Here $\xi_0$ is the half-length in the thermal frame and $\Theta \in (0, \pi)$ is the half-opening angle on the circle which exceeds $\frac\pi 2$ while the particle is on the far side of the centre, for $\frac\pi 2 < t < \frac{3\pi}{2}$, where $\tanh\rho_s = \cos\Theta$ is negative. With these sizes the bilocal carries the six charges of the state at every $t$ (\cref{app:quenchdetails}). The particle sits at the top of the corresponding RT geodesic in the radial coordinate of the boundary frame,
\begin{equation}
	\begin{aligned}
		\text{(finite temperature)}:\qquad &\sinh\rho(t)\sinh\nu\xi_0 = 1\,,\\
		\text{(circle)}:\qquad&\tanh\rho_s(t) = \cos\Theta\,.
	\end{aligned}\label{eq:quenchtops}
\end{equation}
The corresponding Poincar\'e point is in general not the top of the Poincar\'e semicircle. The transported covariant map of \cref{subsec:transport} sends the bilocal \cref{eq:thermalbilocal} with the sizes \cref{eq:quenchsizes} to the phase-space point of the particle.

To make the momentum relation exact we fix the starting point of the particle by its energy rather than by its position. The particle energy is set equal to the exact energy $a_0 = \hat \gamma\Delta$, which gives
\begin{equation}
	\begin{aligned}
		\text{(finite temperature)}:\qquad &\sinh\rho_\Lambda = \cot\nu\epsilon\,,\\
		\text{(circle)}:\qquad &\cosh\rho_\Lambda = \coth\epsilon\,.
	\end{aligned}\label{eq:rhoLambda}
\end{equation}
These equations give $e^{\rho_{\Lambda}} = \cot\frac{\nu\epsilon}{2}$ in BTZ and $e^{\rho_\Lambda} = \coth\frac\epsilon 2$ on the circle respectively. Their $\epsilon\ll 1$ limits are $\frac{\beta_T}{\pi\epsilon}$ and $\frac2\epsilon = \frac{L}{\pi\epsilon}$ (where $L=2\pi$ on the circle). The proper momenta are then exactly,
\begin{equation}
	P_\rho = -\frac{\Delta t}{\epsilon},\qquad P_\rho = -\frac{\Delta\sinh\nu t}{\sin \nu\epsilon},\qquad P_\rho = -\frac{\Delta \sin t}{\sinh\epsilon}\,,\label{eq:quenchPrho}
\end{equation}
on the line, at finite temperature and on the circle respectively, where the last expression is the momentum conjugate to $\rho_s$ and holds for the full period. Comparison with \cref{eq:lanczosdata} gives in all three cases and without approximation
\begin{equation}
	\dot C_K = -2\hat \alpha P_\rho\,,\label{eq:exactrelation}
\end{equation}
with $\hat \alpha$ the hopping scale of the Lanczos coefficients. In the thermal and the circle frames $2\epsilon\hat\alpha\to 1$ as $\epsilon\to 0$, and \cref{eq:exactrelation} reduces to the relation given in~\cite{Caputa:2024sux}. On the chain 
\begin{equation}
	\dot C_K = i\avg{[H, \hat L_0]} = 2\hat \alpha\avg{\hat L_b}\,,
\end{equation}
with the boost
\begin{equation}
	\hat L_b = \frac i2(\hat L_- - \hat L_+)\,.
\end{equation}
\Cref{eq:exactrelation} therefore says that the bulk charge of $\hat L_b$ is $-P_\rho$. This explains the coefficient $2\hat\alpha$, and why the relation is exact once the energy of the particle is matched to $a_0$. Matching the energy is equivalent to matching the charges, which is carried out by the bilocal map.   

The three cases take a common form. Let $\mathcal S$ be the size factor of the bilocal, with units of length,
\begin{equation}
	\mathcal S = \begin{cases}
		R,\qquad &\text{(line)}\,,\\
		\frac{\sinh\nu\xi_0}{\nu},\qquad&\text{(finite temperature)}\,,\\
		\sin\Theta,\qquad&\text{(circle)}.
	\end{cases}\label{eq:sizefactor}
\end{equation}
Since the particle sits at the top of the geodesic, $\mathcal S$ is also the inverse of the redshift factor $\sqrt{-g_{tt}}$ there, so $\mathcal S$ times the boundary energy is the energy measured at the particle. In the three cases the corner energies of the bilocal of the quench obey
\begin{equation}
	E = E_P + E_Q,\qquad 2\mathcal S\sqrt{E_PE_Q} = \Delta,\qquad P_\rho = -\mathcal S(E_Q - E_P)\,.\label{eq:universal}
\end{equation}
The first equation is the charge conjugate to the boundary time. The second is the Casimir written in the boundary frame. The third is then the mass shell of a radially moving particle of energy $E$ and mass $\Delta$ at a point where $\mathcal S = \frac{1}{\sqrt{-g_{tt}}}$. The mass shell fixes $P_\rho$ up to a sign, which follows from the radial momenta \cref{eq:globalradialET,eq:BTZradialET} of an equal-time pair. At the top of the geodesic the component of the momentum along the proper radial coordinate, with the momenta of \cref{subsec:signs}, is $\mathcal S(E_Q - E_P)$, and $P_\rho$ is minus this component, as on the Poincar\'e patch. With $\rho_s$ this holds on the circle for the full period. The energy difference $E_Q - E_P$ itself is
\begin{equation}
	\begin{aligned}
		\text{(line)}:\qquad &\frac{Et}{R}\,,\\
		\text{(finite temperature)}:\qquad&\frac{E\sinh\nu t}{\sqrt{\cosh^2\nu t -\cos^2\nu\epsilon}}\,,\\
		\text{(circle)}:\qquad&\frac{E\sin t}{\sqrt{\cosh^2\epsilon - \cos^2 t}}\,.\label{eq:Ediff}
	\end{aligned}
\end{equation}
Together with \cref{eq:exactrelation} these relations give the main result of this section.
\begin{resultframe}
On the line, on the circle and at finite temperature, the bilocal of the quench has corner momenta of energies $E_Q = \ell_{1\,+} + \ell_{2\,-}$ and $E_P = \ell_{2\,+} + \ell_{1\,-}$, which add up to the energy of the state. Its image falls into the bulk with the proper radial momentum
\begin{equation}
	P_\rho = -\frac{E_Q - E_P}{\sqrt{-g_{tt}}}\bigg\rvert_{\text{particle}} = -\Delta\sinh\sigma_{\rm mod}\,,\qquad \sigma_{\rm mod} = \frac12\log\frac{E_Q}{E_P}\,,
\end{equation}
the difference of the corner energies measured at the particle. The rate of the spread complexity is, without approximation,
\begin{equation}
	\dot C_K = -2\hat\alpha P_\rho = 2\hat \alpha\Delta\sinh\sigma_{\rm mod}\,,
\end{equation}
where $\hat\alpha$ is the hopping scale of the Lanczos coefficients $b_n = \hat\alpha\sqrt{n(n-1+2\Delta)}$.
\end{resultframe}
On the line, where $\sqrt{-g_{tt}} = \frac1z$, the coordinate momentum into the bulk is the difference itself, $-p_z = E_Q - E_P$. This is the boundary quantity that plays the role of the radial momentum, and the trajectory and its local momentum are also those of the maximum of the exact bulk wavefunction of a scalar operator. The parameter $\sigma_{\rm mod}$ is the coordinate on which the modular flow of the diamond of the bilocal acts by translation \cref{eq:1psubgroups}. As $t$ grows, $\frac{E_P}{E_Q} = \frac{\epsilon^2}{(R+t)^2} \to 0$ on the line. The bilocal approaches an on-shell bilocal of the type (L,R) with $K_P = 0$, and $P_\rho$ is dominated by the outgoing corner $Q$. The overall scale of the momenta, which the cutoff \cref{eq:cutoffs} on the corner Lorentz factor leaves free, is fixed here by the state. 

The exact statements of this section rest on two assumptions. The state is a coherent state in a single irreducible representation of $SL(2,\bbR)\times SL(2,\bbR)$, and the Hamiltonian is an element of the algebra. For a general state, the position operator of the Krylov chain is not a generator. And the two chiral sectors have a common regulator $\epsilon$, which the diagonal $SL(2,\bbR)$ Krylov chain requires. Regulators that differ between the two sectors are considered in~\cite{Fatemiabhari:2026eem}, and particles with general initial data, for which the relation between the rate and the radial momentum fails in general, in~\cite{Qian:2026xjq}. Under these assumptions the derivation of \cref{subsubsec:quenchdistance} uses only the equality of the six charges, which is the correspondence between $SL(2,\bbR)$ coherent states and geodesics~\cite{Caputa:2021sib, Li:2025fqz}. The bilocal map realizes this correspondence by a canonical transformation that does not depend on the state, and it gives the labels $\mathsf u_\pm$ a meaning on the boundary, as the weighted mean and spread of the two points. For an operator with spin, $S(t)$ still depends only on $\Delta$. The Krylov chain is then the representation of weight $\Delta$ of the diagonal $SL(2,\bbR)$ inside the product of the two chiral chains, and $C_K = C_+ + C_-$, with $C_\pm$ the complexities of the two sectors (\cref{eq:CKdistance}). The equivariant point of the image lies on the same worldline, and the proper radial momentum does not depend on the spin (\cref{app:spinningquench}). 
%%%%%%%%%%%%%%%%%%%%%%%%%%%%%%%%%%%%%%%%%%%%%%%%%%%%%%%%%%%
%%%%%%%%%%%%%%%%%%%%%%%%%%%%%%%%%%%%%%%%%%%%%%%%%%%%%%%%%%%
\section{Discussion}
\label{sec:discussion}
%%%%%%%%%%%%%%%%%%%%%%%%%%%%%%%%%%%%%%%%%%%%%%%%%%%%%%%%%%%
The change of variables of bilocal holography for a two-dimensional boundary uses only the conformal group, and this paper has drawn two consequences. The change of variables that reconstructs the bulk field on the Poincar\'e patch can also be carried to global $\operatorname{AdS}_3$, to conical defects, to the BTZ black hole and to the other patches of $\operatorname{dS}_3$, where the horizon and the defect are images of bilocals at the fixed points of the identification. And applied to the state created by a local operator, it turns the infalling particle of the momentum/complexity correspondence into the image of a bilocal, with a momentum that is a difference of boundary energies. We now discuss what in these results is kinematical, and what would require the dynamics of the collective theory.

The transport of the maps is kinematical. For global $\operatorname{AdS}_3$ and for the planar black hole, the vacuum on the cylinder and the thermal state on the line are conformal to the vacuum on the line, so the collective background and the propagator of the fluctuation are carried along with the map, and the statements hold for the bilocal field of the vector model. For the conical defect and for the compact black hole the images are obtained from the covering space, but the bilocal field on the quotient is not the field of the vacuum. For the compact black hole the Euclidean boundary is a torus, and a bilocal map onto a black hole in the proper sense requires a bilocal dynamics whose thermal saddle is BTZ. The same holds for a black hole formed by collapse. The images also do not decide which surface computes an entropy. In compact BTZ the bilocal at the endpoints of a large interval goes to the connected geodesic, while the Ryu--Takayanagi surface is the geodesic of the complement together with the horizon, and the choice is made by homology and minimization. In Schwarzschild--de Sitter space the map gives a section of length $\pi$ in the covering space and gives the bifurcation circle of length $2\pi a$ only for the bilocal at the fixed points, and which of the two gives the real part of a pseudo entropy is a question about the saddle.

The statements about the horizon are statements about wave packets. The images of one-sided bilocals reach the horizon at definite values of their momenta and continue across it, and the image of a two-sided pair passes through the interior. A reconstruction of the bulk field behind the horizon from the bilocal field requires the transform \cref{eq:mapkernel} in position space, including the sign sectors with imaginary roots, in which a choice of contour is needed. With that kernel one could ask which bilocals of the two boundaries are needed for a bulk field at a point of the interior, the analogue for the black hole of the filling of the entanglement wedge by the bilocals of a diamond in the companion paper~\cite{PaperI}.

For the local quench the exact statements rest on the symmetry of the state. The complexity is then the expectation value of a generator, and the map identifies its three forms. For a state excited by the bilocal fluctuation itself, whose propagator contains the whole tower of higher-spin currents, the position operator of the Krylov chain is not a generator, and the extension of the results of \cref{sec:spreadcomplexity} to this case, together with its $\frac1N$ corrections, is open. A second open point concerns the wavefunction. For free fermions the bilocal wavefunction of the quench state is supported on the sector $k_{1\,-}=k_{2\,+}=0$, where the covariant map is not regular, and the image was defined through the six charges. For a scalar operator this image follows the maximum of the exact bulk wavefunction. A definition of the transform on this sector, as a distribution or through the on-shell map, would turn the comparison of charges into a map of wavefunctions for every family.

Finally, the relation between the complexity and the size of the bilocal is a statement about the boundary theory alone. On the line the spread complexity of the quench is, up to a factor $\frac1{2\epsilon}$ and a constant, the second moment of the energy density about the insertion point, and on the bilocal it is the squared distance of the two points from that point weighted by their energies. Whether the complexity keeps such a meaning in the interacting collective theory, where a bilocal can split into two through the cubic vertex of order $\frac1{\sqrt N}$, is a question for the dynamics.

\acknowledgments

J.Y. was supported by the National Research Foundation of Korea (NRF) grant funded by the Korean government (MSIT) (RS-2022-NR069038) and by the Brain Pool program funded by the Ministry of Science and ICT through the National Research Foundation of Korea (RS-2025-25457100). E.J. was supported by the National Research Foundation of Korea (NRF) grant funded by the Korean government (MSIT) (RS-2025-00564305). K.L. was supported by a KIAS Individual Grant (PG096201) at Korea Institute for Advanced Study. Parts of this work were presented by J.Y. at the Seoul String Series.

\appendix
\addtocontents{toc}{\protect\setcounter{tocdepth}{1}}

\section{Worldline of the charges}\label{app:worldline}
The charges $L_n$ define the quadratic polynomial
\begin{equation}
	L(v) = L_1 - 2L_0 v + L_{-1}v^2 = \sum_a k_{a\,+}\pts*{u^+_a - v}^2\,,
\end{equation}
and the charges $\bar L_n$ define $\bar L(v)$ in the same way. Since $L_{-1}L_1 - L^2_0 = h^2$ and $\bar L_{-1}\bar L_1 - \bar L^2_0 = \bar h^2$, for real charges and real weights the roots of $L(v)$ are $\mathsf u_+$ and $\mathsf u_+^\ast$ and those of $\bar L(v)$ are $\mathsf u_-$ and $\mathsf u_-^\ast$, with $\mathsf u_\pm$ of \cref{eq:chargeroots}. The worldline of the charges \cref{eq:chargeworldline} is the null-intersection geodesic \cref{eq:nullgeodesic} of the complex boundary point $(\mathsf u_+,\mathsf u_-^\ast)$ and of its complex conjugate. A real point that solves one of the two equations in \cref{eq:chargeworldline} solves the other. For a spacelike pair with momenta of a common sign the charges and the weights are real, and $\Gamma_J$ is a real timelike geodesic. It depends only on the charges and the weights. The point $X_c$ of \cref{eq:Xc} lies on $\Gamma_J$ and on $G(P,Q)$, so it is the crossing of the two geodesics. At the canonical position
\begin{equation}
	z^2 - (x^+ - \mathsf u_+)(x^- - \mathsf u_-^\ast) = \frac{p_\theta\pts*{p_\theta - 2ip_zz}}{4p_+p_-}\,,\label{eq:canonicaloffset}
\end{equation}
so the canonical position lies on $\Gamma_J$ only at $p_\theta = 0$.

A boundary conformal map 
\begin{equation}
    u^\pm \to M_\pm(u^\pm) = \frac{A_\pm u^\pm + B_\pm}{C_\pm u^\pm + D_\pm}\,,
\end{equation}
with $A_\pm D_\pm - B_\pm C_\pm = 1$ acts on the momenta as $k_{a\,\pm}\to \pts*{C_\pm u^\pm_a + D_\pm}^2k_{a\,\pm}$. We continue the roots along the map as $\sqrt{k_{a\,\pm}} \to \pts*{C_\pm u^\pm_a + D_\pm}\sqrt{k_{a\,\pm}}$, with the signed factor and not its absolute value. Then
\begin{equation}
	L'\pts*{M_+(v)} = \frac{L(v)}{\pts*{C_+ v + D_+}^2}\,,
\end{equation}
the weights $h$ and $\bar h$ are invariant, and $\mathsf u_\pm$ go to $M_\pm(\mathsf u_\pm)$. The induced isometry maps the lightcone of a boundary point $y$ to the lightcone of $\pts*{M_+(y^+), M_-(y^-)}$, also for complex $y$. It therefore carries $\Gamma_J$ to the worldline of the transformed charges, and $X_c$ to the point $X_c$ of the transformed bilocal. With the principal roots instead, a map whose pole $u^+ = -\frac{D_+}{C_+}$ lies between $u^+_1$ and $u^+_2$ reverses the sign of $h$ and replaces $\mathsf u_+$ by $\mathsf u_+^\ast$, which gives a different geodesic.

At every spin an identification of the bulk by an isometry thus relates the worldlines $\Gamma_J$ of a bilocal and of its image, and their points $X_c$.

\subsection{The AdS M\o ller bound}\label{app:moller}
Let $d$ denote the transverse spacelike geodesic distance
from the canonical position to $\Gamma_J$. On the
positive-weight branch with $p_\pm>0$, define
$\sigma_s=\frac s m$ and $q=\frac{p_z}W$, where $m=Wz$ and $s=p_\theta$.
The isometric change of coordinates
\begin{equation}
    \widetilde x^\pm
    =\frac{x^\pm-\mathcal X^\pm}{\Lambda_\pm},
    \qquad
    \widetilde z=\frac{z}{\sqrt{\Lambda_+\Lambda_-}},
    \qquad
    \Lambda_+=\frac{h}{p_+},\quad
    \Lambda_-=\frac{\bar h}{p_-}
\end{equation}
brings the worldline \cref{eq:chargeworldline} to
$\widetilde X=0$, $\widetilde z^2-\widetilde T^2=1$.
At the canonical point,
\begin{equation}
    \widetilde x^\pm=-\frac{q}{1\pm\sigma_s},
    \qquad
    \widetilde z^2=\frac{1+q^2}{1-\sigma_s^2}.
\end{equation}
The transverse distance follows from the orthogonal
projection onto the embedding plane of $\Gamma_J$,
\begin{equation}
    \sinh^2 d
    =(\widetilde X^1)^2+(\widetilde X^2)^2
    =\frac{\sigma_s^2}{1-\sigma_s^2}
     \frac{q^2+\frac14\sigma_s^2}{1+q^2}.
    \label{eq:FMollerDistance}
\end{equation}
Since the last factor is strictly smaller than unity
for $0<|\sigma_s|<1$ and finite $q$, we obtain
\begin{equation}
    \tanh d<\frac{|s|}{m}
    \quad (0<|s|<m),
    \qquad d=0\quad(s=0).
    \label{eq:FMollerBound}
\end{equation}
This is the AdS analogue of the M\o ller bound.
The upper bound is approached as $\absv*{\frac{p_z}{W}}\to\infty$.

\subsection{A timelike counterexample}
For a spacelike pair with momenta of a common sign, $G(P,Q)$ is the geodesic that ends at the two points, so by entanglement wedge nesting the crossing $X_c$ of $\Gamma_J$ and $G(P,Q)$ lies in the entanglement wedge of an interval $A$ when both points lie in $D(A)$, and on the positive-weight branch the bound \cref{eq:FMollerBound} holds. The following timelike pair shows that both statements can fail outside this case. Consider $A=[-2,2]$ at $t=0$ and the bilocal
$u_{1,2}=(\mp1,0)$ with
\begin{equation}
    (k_{1\,+},k_{2\,+})=(2,8),\qquad
    (k_{1\,-},k_{2\,-})=(1,4).
\end{equation}
Both points lie in $D(A)$.
The absolute weights are $(|h|,|\bar h|)=(8,4)$,
and \cref{eq:chargeroots} on the positive-weight
branch gives $\mathsf u_+=\mathsf u_-=\frac{3+4i}5$. Consequently,
\begin{equation}
\begin{gathered}
    \Gamma_J:\quad X=0,\quad
    z^2-\pts*{T-\frac35}^2=\frac{16}{25},\\
    G(P,Q):\quad X=0,\quad T^2-z^2=1,\\
    \Gamma_J\cap G(P,Q):\quad (T,X,z)=\pts*{\frac53,0,\frac43}.
\end{gathered}
    \label{eq:FtimelikeIntersection}
\end{equation}
Since $|T|+z=3>2$, this crossing lies outside the
entanglement wedge of $A$.

The covariant map $\mathsf M$ gives signed weights $(8,-4)$
and the canonical position $(T,X,z)=\pts*{\frac35,0,\frac{\sqrt{2}}5}$.
Its transverse distance to $\Gamma_J$ therefore satisfies
\begin{equation}
    d=\log(2\sqrt{2}),\qquad
    \tanh d=\frac79>\frac13=\frac{|s|}{m},
    \label{eq:FtimelikeViolation}
\end{equation}
where $m=12$ and $s=4$ are defined by the absolute
weights. Moreover, \cref{eq:Xc} gives $z_c^2=-\frac{16}{25}$.
By contrast, reversing the root $\gamma$ yields
$\mathsf M'$ with weights $(8,4)$ and
canonical position $\pts*{\frac95,-\frac25,\sqrt{2}}$, for which
\cref{eq:Xc} reproduces
\cref{eq:FtimelikeIntersection}.
Thus the reality of the equivariant image and the
M\o ller bound depend on the weight branch.

\section{Operators with spin in the local quench}
\label{app:spinningquench}
We consider the local quench created by a primary operator with unequal weights $h,\bar h>0$, with spin $s=h-\bar h$ and dimension $\Delta=h+\bar h>\absv s$. With a common regulator the return amplitude depends only on $\Delta$, so the spread complexity is that of a scalar operator of the same dimension.

For the equal-time bilocal \cref{eq:quenchbilocalmap} the corner rapidity \cref{eq:cornerrapidityQ} does not depend on time,
\begin{equation}
	y=\frac12\log\frac{k_{2\,-}}{k_{1\,+}}=\frac12\log\frac{\bar h}{h}\,.\label{eq:spinningquenchrapidity}
\end{equation}
The total momenta and the weighted means \cref{eq:chiralcentre} of the two sectors are
\begin{equation}
	p_+=\frac{h}{\epsilon},\qquad p_-=\frac{\bar h}{\epsilon},\qquad \mathcal X^\pm=\pm x_0\,,
\end{equation}
and the angles \cref{eq:bAngles} are equal,
\begin{equation}
	\tan b_+=\tan b_-=\sqrt{\frac{R-t}{R+t}},\qquad R=\sqrt{t^2+\epsilon^2}\,.
\end{equation}
Hence $\theta=0$ and $\varphi=2b_+$, with $\cos\varphi=\frac tR$ and $\sin\varphi=\frac\epsilon R$. The weights of the bilocal are those of the operator, since $k_{1\,+}k_{2\,+}\pts{\Delta^+}^2 = h^2$ and $k_{1\,-}k_{2\,-}\pts{\Delta^-}^2 = \bar h^2$ in \cref{eq:casimireigenvalues}. \Cref{eq:angleparametrization,eq:bulkweights} then give
\begin{equation}
	W=\frac{2\sqrt{h\bar h}}{R},\qquad p_z=-\frac{2\sqrt{h\bar h}\,t}{\epsilon R},\qquad p_\theta=s,\qquad Wz=\Delta\,.\label{eq:spinningquenchmap}
\end{equation}
The spin drops out of the proper radial momentum,
\begin{equation}
	P_\rho=zp_z=-\Delta\cot\varphi=-\frac{\Delta t}{\epsilon}\,,
\end{equation}
and since $C_K(t)=\frac{\Delta t^2}{2\epsilon^2}$, the relation
\begin{equation}
	\dot C_K=-\frac{P_\rho}{\epsilon}\label{eq:spinningquenchcomplexity}
\end{equation}
holds for the image with spin as well.

The canonical position follows from \cref{eq:chiralcentre}, which gives $x^+ = x_0 + \frac{\Delta t}{2h}$ and $x^- = -x_0 + \frac{\Delta t}{2\bar h}$. With $\Delta^2-s^2=4h\bar h$,
\begin{equation}
	T-t=\frac{s^2t}{\Delta^2-s^2},\qquad X-x_0=-\frac{s\Delta t}{\Delta^2-s^2},\qquad z=\frac{\Delta R}{\sqrt{\Delta^2-s^2}}\,.\label{eq:spinningquenchcanonical}
\end{equation}
The displacement from the scalar image reflects the fact that at nonzero spin the canonical position is not a covariant point (\cref{subsec:mapstructure}). With $\frac{p_z}{W} = -\cot\varphi = -\frac t\epsilon$, the equivariant point \cref{eq:Xc} is
\begin{equation}
	x_c^\pm=t\pm x_0,\qquad z_c^2=\frac{\Delta^2-s^2}{W^2}=R^2\,,
\end{equation}
that is
\begin{equation}
	X_c=\pts*{T=t,\ X=x_0,\ z=\sqrt{t^2+\epsilon^2}}\,.\label{eq:spinningquenchcovariant}
\end{equation}
The normalized charges in \cref{eq:chargeroots} give
$\mathsf u_\pm=\pm x_0+i\epsilon$, independently of the
weights. Hence the equivariant image lies on the
spin-independent worldline \cref{eq:chargeworldline},
\begin{equation}
    \Gamma_J:\quad X=x_0,\qquad z^2-T^2=\epsilon^2,
\end{equation}
and the canonical image stays within the distance from it allowed by the M\o ller bound (\cref{app:moller}). A geodesic probe of mass $\Delta$ on
this worldline has radial momentum
\begin{equation}
    p_z^{\rm probe}=-\frac{\Delta t}{\epsilon R}\,.
\end{equation}
Using \cref{eq:spinningquenchmap,eq:spinningquenchcovariant},
we obtain
\begin{equation}
    zp_z=z_cp_z^{\rm probe}=-\frac{\Delta t}{\epsilon},
    \qquad
    z_cp_z=-\frac{2\sqrt{h\bar h}\,t}{\epsilon}.
    \label{eq:FprobeMomentum}
\end{equation}
The equality of proper radial momenta does not imply
an identification of the coordinate momenta.
Geodesics in locally $\operatorname{AdS}_3$ constitute
a class of solutions of the spinning worldline equations
\cite{Castro:2014tta}, but whether the geometry created by a heavy operator with spin has its defect on this worldline remains to be established.

At fixed $\Delta$ the chiral limit $\absv s\to\Delta$ gives $W\to0$ and $z\to\infty$, where the map ceases to be regular. On the boundary \cref{eq:driftspread} holds with
\begin{equation}
	\upsilon_E=-\frac{s}{\Delta}\,.
\end{equation}
In the chiral limit $\absv{\upsilon_E}\to1$ and the spreading term vanishes, so the energy distribution moves without increasing its width.

\section{Derivations for the local quench}\label{app:quenchdetails}
Here we provide derivations for some statements of  \cref{sec:spreadcomplexity}.

For the states \cref{eq:quenchstate} the return amplitude is the two-point function $\avg{O^\dagger O}$ at the Euclidean time separation $2\epsilon - it$, normalized at $t=0$. For the thermofield double, $H = H_R - H_L$ annihilates the state, so $e^{-(2\epsilon - it)H}O_R$ acts on it as the Heisenberg-evolved operator, and the amplitude is the thermal two-point function. In the three cases
\begin{equation}
	\begin{aligned}
		\text{line:}\qquad &S(t) = \pts*{1 - \frac{it}{2\epsilon}}^{-2\Delta}\,,\\
		\text{thermal:}\qquad &S(t) = \sq*{\frac{\sin\nu\epsilon}{\sin\nu\pts*{\epsilon - \frac{it}{2}}}}^{2\Delta} = \sq*{\cosh\frac{\nu t}{2} - i\cot\nu\epsilon\,\sinh\frac{\nu t}{2}}^{-2\Delta}\,,\\
		\text{circle:}\qquad &S(t) = \sq*{\frac{\sinh\epsilon}{\sinh\pts*{\epsilon - \frac{it}{2}}}}^{2\Delta} = \sq*{\cos\frac t2 - i\coth\epsilon\,\sin\frac t2}^{-2\Delta}\,,
	\end{aligned}\label{eq:quenchamplitudes}
\end{equation}
and comparison with \cref{eq:sl2amplitude} gives the coefficients \cref{eq:lanczosdata}.

For a radial geodesic of mass $m$ and energy $E$ in a static metric with redshift factor $\sqrt{-g_{tt}}$ and proper radial coordinate $\rho$, the mass shell is
\begin{equation}
	P_\rho^2 = \frac{E^2}{-g_{tt}} - m^2\,.\label{eq:radialshell}
\end{equation}
In planar BTZ $-g_{tt} = \nu^2\sinh^2\rho$, and the trajectory \cref{eq:infall} starts at rest at $\rho_\Lambda$, so
\begin{equation}
 E = m\nu\sinh\rho_\Lambda\,.   
\end{equation}
Along it
\begin{equation}
    \frac{\sinh^2\rho_\Lambda}{\sinh^2\rho} - 1 = \cosh^2\rho_\Lambda\sinh^2\nu t\,,
\end{equation}
so $P_\rho = -m\cosh\rho_\Lambda\sinh\nu t$. In global $\operatorname{AdS}_3$, $-g_{tt} = \cosh^2\rho_s$ and
\begin{equation}
 E = m\cosh\rho_\Lambda\,,   
\end{equation}
and similarly $P_\rho = -m\sinh\rho_\Lambda\sin t$ for the momentum conjugate to $\rho_s$. Setting $E$ equal to $a_0 = \hat\gamma\Delta$ with $m = \Delta$ gives \cref{eq:rhoLambda}, and then \cref{eq:quenchPrho}.

For $h=\bar h$ the state is symmetric under the reflection about the insertion point, which exchanges the two points and the two chiralities. We therefore take an equal-time pair centred at the insertion point with symmetric boundary-frame momenta, \cref{eq:thermalbilocal}, and the sizes \cref{eq:quenchsizes}. With 
\begin{equation}
    \ell_{2\,+} = \ell_{1\,-} = \frac12E_P,\qquad \ell_{1\,+} = \ell_{2\,-} = \frac12E_Q\,,
\end{equation}
the weights \cref{eq:BTZweights,eq:globalweights} give 
\begin{equation}
    h = \mathcal S\sqrt{E_QE_P}\,,
\end{equation}
with $\mathcal S$ of \cref{eq:sizefactor}, which is the second relation of \cref{eq:universal}. The bilocal carries all six charges of the state, and not only the energy and the Casimir. In the Minkowski frame of the Poincar\'e patch the charges of each sector are those of a pulse centred at the image $u^\pm_\ast = f_\pm(\pm x_0 + i\epsilon)$ of the complex insertion point, \emph{i.e.}
\begin{equation}
    L_{-1} = \frac{h}{\Im u_\ast},\qquad L_0 = \frac{h\Re u_\ast}{\Im u_\ast},\qquad L_1 = \frac{h\absv{u_\ast}^2}{\Im u_\ast}\,,
\end{equation}
as in \cref{eq:quenchcharges}. The cotangent lift \cref{eq:boundarylift} of the bilocal reproduces them at every $t$, because by \cref{eq:quenchsizes,eq:Ediff}
\begin{equation}
    E \cosh\nu\xi_0 \pm (E_Q - E_P)\sinh\nu\xi_0 = \frac{\Delta\nu e^{\pm \nu t}}{\sin \nu\epsilon},\qquad E\cos\Theta - i(E_Q - E_P)\sin\Theta = \frac{\Delta e^{-it}}{\sinh\epsilon}\,,
\end{equation}
at finite temperature and on the circle respectively.

\bibliographystyle{JHEP}
\bibliography{paper2}

@article{PaperI,
    author = "Garg, Vatsal and Joung, Euihun and Lee, Kyung-Sun and Myung, Nohhyun and Yoon, Junggi",
    title = "{Emergent Spacetime from Bilocal Fields in AdS$_3$ and dS$_3$}",
    eprint = "2612.28664",
    archivePrefix = "arXiv",
    primaryClass = "hep-th",
    month = "12",
    year = "2026"
}

@article{Jevicki:1979mb,
    author = "Jevicki, A. and Sakita, B.",
    editor = "Kikkawa, K. and Virasoro, M. and Wadia, S. R.",
    title = "{The Quantum Collective Field Method and Its Application to the Planar Limit}",
    reportNumber = "BROWN HET-397",
    doi = "10.1016/0550-3213(80)90046-2",
    journal = "Nucl. Phys. B",
    volume = "165",
    pages = "511",
    year = "1980"
}

@article{Das:2003vw,
    author = "Das, Sumit R. and Jevicki, Antal",
    title = "{Large N collective fields and holography}",
    eprint = "hep-th/0304093",
    archivePrefix = "arXiv",
    reportNumber = "UK-03-04, BROWN-HET-1350",
    doi = "10.1103/PhysRevD.68.044011",
    journal = "Phys. Rev. D",
    volume = "68",
    pages = "044011",
    year = "2003"
}

@article{deMelloKoch:2010wdf,
    author = "de Mello Koch, Robert and Jevicki, Antal and Jin, Kewang and Rodrigues, Joao P.",
    title = "{$AdS_4/CFT_3$ Construction from Collective Fields}",
    eprint = "1008.0633",
    archivePrefix = "arXiv",
    primaryClass = "hep-th",
    reportNumber = "BROWN-HET-1606, WITS-CTP-56",
    doi = "10.1103/PhysRevD.83.025006",
    journal = "Phys. Rev. D",
    volume = "83",
    pages = "025006",
    year = "2011"
}

@article{deMelloKoch:2012vc,
    author = "de Mello Koch, Robert and Jevicki, Antal and Jin, Kewang and Rodrigues, Joao P. and Ye, Qibin",
    title = "{S=1 in O(N)/HS duality}",
    eprint = "1205.4117",
    archivePrefix = "arXiv",
    primaryClass = "hep-th",
    reportNumber = "BROWN-HET-1629, WITS-CTP-096",
    doi = "10.1088/0264-9381/30/10/104005",
    journal = "Class. Quant. Grav.",
    volume = "30",
    pages = "104005",
    year = "2013"
}

@article{Das:2012dt,
    author = "Das, Diptarka and Das, Sumit R. and Jevicki, Antal and Ye, Qibin",
    title = "{Bi-local Construction of Sp(2N)/dS Higher Spin Correspondence}",
    eprint = "1205.5776",
    archivePrefix = "arXiv",
    primaryClass = "hep-th",
    reportNumber = "UK-12-04, BROWN-HET-1635",
    doi = "10.1007/JHEP01(2013)107",
    journal = "JHEP",
    volume = "01",
    pages = "107",
    year = "2013"
}

@article{deMelloKoch:2014mos,
    author = "de Mello Koch, Robert and Jevicki, Antal and Rodrigues, Joao P. and Yoon, Junggi",
    title = "{Holography as a Gauge Phenomenon in Higher Spin Duality}",
    eprint = "1408.1255",
    archivePrefix = "arXiv",
    primaryClass = "hep-th",
    reportNumber = "BROWN-HET-1658, WITS-CTP-138",
    doi = "10.1007/JHEP01(2015)055",
    journal = "JHEP",
    volume = "01",
    pages = "055",
    year = "2015"
}

@article{deMelloKoch:2014vnt,
    author = "de Mello Koch, Robert and Jevicki, Antal and Rodrigues, Jo{\~a}o P. and Yoon, Junggi",
    title = "{Canonical Formulation of $O(N)$ Vector/Higher Spin Correspondence}",
    eprint = "1408.4800",
    archivePrefix = "arXiv",
    primaryClass = "hep-th",
    reportNumber = "BROWN-HET-1659, WITS-CTP-146",
    doi = "10.1088/1751-8113/48/10/105403",
    journal = "J. Phys. A",
    volume = "48",
    number = "10",
    pages = "105403",
    year = "2015"
}

@article{Jevicki:2015sla,
    author = "Jevicki, Antal and Yoon, Junggi",
    title = "{Bulk from Bi-locals in Thermo Field CFT}",
    eprint = "1503.08484",
    archivePrefix = "arXiv",
    primaryClass = "hep-th",
    reportNumber = "BROWN-HET-1672, BROWN-HET-1680",
    doi = "10.1007/JHEP02(2016)090",
    journal = "JHEP",
    volume = "02",
    pages = "090",
    year = "2016"
}

@article{Jevicki:2015pza,
    author = "Jevicki, Antal and Suzuki, Kenta",
    title = "{Thermofield Duality for Higher Spin Rindler Gravity}",
    eprint = "1508.07956",
    archivePrefix = "arXiv",
    primaryClass = "hep-th",
    doi = "10.1007/JHEP02(2016)094",
    journal = "JHEP",
    volume = "02",
    pages = "094",
    year = "2016"
}

@article{deMelloKoch:2018ivk,
    author = "de Mello Koch, Robert and Jevicki, Antal and Suzuki, Kenta and Yoon, Junggi",
    title = "{AdS Maps and Diagrams of Bi-local Holography}",
    eprint = "1810.02332",
    archivePrefix = "arXiv",
    primaryClass = "hep-th",
    reportNumber = "BROWN-HET-1769, KIAS-P18094",
    doi = "10.1007/JHEP03(2019)133",
    journal = "JHEP",
    volume = "03",
    pages = "133",
    year = "2019"
}

@article{Aharony:2020omh,
    author = "Aharony, Ofer and Chester, Shai M. and Urbach, Erez Y.",
    title = "{A Derivation of AdS/CFT for Vector Models}",
    eprint = "2011.06328",
    archivePrefix = "arXiv",
    primaryClass = "hep-th",
    doi = "10.1007/JHEP03(2021)208",
    journal = "JHEP",
    volume = "03",
    pages = "208",
    year = "2021"
}

@article{deMelloKoch:2021cni,
    author = "de Mello Koch, Robert and Gandote, Eunice and Tahiridimbisoa, Nirina Hasina and Van Zyl, Hendrik J. R.",
    title = "{Quantum error correction and holographic information from bilocal holography}",
    eprint = "2106.00349",
    archivePrefix = "arXiv",
    primaryClass = "hep-th",
    doi = "10.1007/JHEP11(2021)192",
    journal = "JHEP",
    volume = "11",
    pages = "192",
    year = "2021"
}

@article{deMelloKoch:2023ngh,
    author = "de Mello Koch, Robert",
    title = "{Microscopic entanglement wedges}",
    eprint = "2307.05032",
    archivePrefix = "arXiv",
    primaryClass = "hep-th",
    doi = "10.1007/JHEP08(2023)056",
    journal = "JHEP",
    volume = "08",
    pages = "056",
    year = "2023"
}

@article{deMelloKoch:2024juz,
    author = "de Mello Koch, Robert and Kemp, Garreth and Van Zyl, Hendrik J. R.",
    title = "{Bilocal holography and locality in the bulk}",
    eprint = "2403.07606",
    archivePrefix = "arXiv",
    primaryClass = "hep-th",
    doi = "10.1007/JHEP04(2024)079",
    journal = "JHEP",
    volume = "04",
    pages = "079",
    year = "2024"
}

@article{deMelloKoch:2024nfj,
    author = "de Mello Koch, Robert and Van Zyl, Hendrik J. R.",
    title = "{Constructive holography}",
    eprint = "2406.18248",
    archivePrefix = "arXiv",
    primaryClass = "hep-th",
    doi = "10.1007/JHEP09(2024)022",
    journal = "JHEP",
    volume = "09",
    pages = "022",
    year = "2024"
}

@article{deMelloKoch:2026csf,
    author = "de Mello Koch, Robert and Ghosh, Animik and Kim, Minkyoo and Rudra, Anik",
    title = "{Bulk Reconstruction in Bilocal Holography}",
    eprint = "2604.27425",
    archivePrefix = "arXiv",
    primaryClass = "hep-th",
    month = "4",
    year = "2026"
}

@article{Banados:1992wn,
    author = "Banados, Maximo and Teitelboim, Claudio and Zanelli, Jorge",
    title = "{The Black hole in three-dimensional space-time}",
    eprint = "hep-th/9204099",
    archivePrefix = "arXiv",
    reportNumber = "PRINT-92-0151 (CHILE), IASSNS-HEP-92-29",
    doi = "10.1103/PhysRevLett.69.1849",
    journal = "Phys. Rev. Lett.",
    volume = "69",
    pages = "1849--1851",
    year = "1992"
}

@article{Banados:1992gq,
    author = "Banados, Maximo and Henneaux, Marc and Teitelboim, Claudio and Zanelli, Jorge",
    title = "{Geometry of the (2+1) black hole}",
    eprint = "gr-qc/9302012",
    archivePrefix = "arXiv",
    reportNumber = "IASSNS-HEP-92-81",
    doi = "10.1103/PhysRevD.48.1506",
    journal = "Phys. Rev. D",
    volume = "48",
    pages = "1506--1525",
    year = "1993",
    note = "[Erratum: Phys.Rev.D 88, 069902 (2013)]"
}

@article{Doi:2022iyj,
    author = "Doi, Kazuki and Harper, Jonathan and Mollabashi, Ali and Takayanagi, Tadashi and Taki, Yusuke",
    title = "{Pseudoentropy in dS/CFT and Timelike Entanglement Entropy}",
    eprint = "2210.09457",
    archivePrefix = "arXiv",
    primaryClass = "hep-th",
    reportNumber = "YITP-22-121, IMPU22-0052",
    doi = "10.1103/PhysRevLett.130.031601",
    journal = "Phys. Rev. Lett.",
    volume = "130",
    number = "3",
    pages = "031601",
    year = "2023"
}

@article{Doi:2023zaf,
    author = "Doi, Kazuki and Harper, Jonathan and Mollabashi, Ali and Takayanagi, Tadashi and Taki, Yusuke",
    title = "{Timelike entanglement entropy}",
    eprint = "2302.11695",
    archivePrefix = "arXiv",
    primaryClass = "hep-th",
    reportNumber = "YITP-23-22",
    doi = "10.1007/JHEP05(2023)052",
    journal = "JHEP",
    volume = "05",
    pages = "052",
    year = "2023"
}

@article{Maldacena:2001kr,
    author = "Maldacena, Juan Martin",
    title = "{Eternal black holes in anti-de Sitter}",
    eprint = "hep-th/0106112",
    archivePrefix = "arXiv",
    reportNumber = "NSF-ITP-01-59",
    doi = "10.1088/1126-6708/2003/04/021",
    journal = "JHEP",
    volume = "04",
    pages = "021",
    year = "2003"
}

@article{Hartman:2013qma,
    author = "Hartman, Thomas and Maldacena, Juan",
    title = "{Time Evolution of Entanglement Entropy from Black Hole Interiors}",
    eprint = "1303.1080",
    archivePrefix = "arXiv",
    primaryClass = "hep-th",
    doi = "10.1007/JHEP05(2013)014",
    journal = "JHEP",
    volume = "05",
    pages = "014",
    year = "2013"
}

@article{Deser:1983nh,
    author = "Deser, Stanley and Jackiw, R.",
    title = "{Three-Dimensional Cosmological Gravity: Dynamics of Constant Curvature}",
    reportNumber = "MIT-CTP-1106",
    doi = "10.1016/0003-4916(84)90025-3",
    journal = "Annals Phys.",
    volume = "153",
    pages = "405--416",
    year = "1984"
}

@article{Jevicki:2021ddf,
    author = "Jevicki, Antal and Liu, Xianlong and Yoon, Junggi and Zheng, Junjie",
    title = "{Dynamical Symmetry and the Thermofield State at Large N}",
    eprint = "2109.13381",
    archivePrefix = "arXiv",
    primaryClass = "hep-th",
    doi = "10.3390/universe8020114",
    journal = "Universe",
    volume = "8",
    number = "2",
    pages = "114",
    year = "2022"
}

@article{Castro:2011iw,
    author = "Castro, Alejandra and Gopakumar, Rajesh and Gutperle, Michael and Raeymaekers, Joris",
    title = "{Conical Defects in Higher Spin Theories}",
    eprint = "1111.3381",
    archivePrefix = "arXiv",
    primaryClass = "hep-th",
    reportNumber = "NSF-KITP-11-222",
    doi = "10.1007/JHEP02(2012)096",
    journal = "JHEP",
    volume = "02",
    pages = "096",
    year = "2012"
}

@article{Gutperle:2011kf,
    author = "Gutperle, Michael and Kraus, Per",
    title = "{Higher Spin Black Holes}",
    eprint = "1103.4304",
    archivePrefix = "arXiv",
    primaryClass = "hep-th",
    doi = "10.1007/JHEP05(2011)022",
    journal = "JHEP",
    volume = "05",
    pages = "022",
    year = "2011"
}

@article{Cresswell:2017mbk,
    author = "Cresswell, Jesse C. and Peet, Amanda W.",
    title = "{Kinematic space for conical defects}",
    eprint = "1708.09838",
    archivePrefix = "arXiv",
    primaryClass = "hep-th",
    doi = "10.1007/JHEP11(2017)155",
    journal = "JHEP",
    volume = "11",
    pages = "155",
    year = "2017"
}

@article{Nozaki:2013wia,
    author = "Nozaki, Masahiro and Numasawa, Tokiro and Takayanagi, Tadashi",
    title = "{Holographic Local Quenches and Entanglement Density}",
    eprint = "1302.5703",
    archivePrefix = "arXiv",
    primaryClass = "hep-th",
    reportNumber = "YITP-13-14, IPMU-13-0045, YITP-13-14, IPMU-13-0045",
    doi = "10.1007/JHEP05(2013)080",
    journal = "JHEP",
    volume = "05",
    pages = "080",
    year = "2013"
}

@article{Susskind:2018tei,
    author = "Susskind, Leonard",
    title = "{Why do Things Fall?}",
    eprint = "1802.01198",
    archivePrefix = "arXiv",
    primaryClass = "hep-th",
    month = "2",
    year = "2018"
}

@article{Balasubramanian:2022tpr,
    author = "Balasubramanian, Vijay and Caputa, Pawel and Magan, Javier M. and Wu, Qingyue",
    title = "{Quantum chaos and the complexity of spread of states}",
    eprint = "2202.06957",
    archivePrefix = "arXiv",
    primaryClass = "hep-th",
    doi = "10.1103/PhysRevD.106.046007",
    journal = "Phys. Rev. D",
    volume = "106",
    number = "4",
    pages = "046007",
    year = "2022"
}

@article{Parker:2018yvk,
    author = "Parker, Daniel E. and Cao, Xiangyu and Avdoshkin, Alexander and Scaffidi, Thomas and Altman, Ehud",
    title = "{A Universal Operator Growth Hypothesis}",
    eprint = "1812.08657",
    archivePrefix = "arXiv",
    primaryClass = "cond-mat.stat-mech",
    doi = "10.1103/PhysRevX.9.041017",
    journal = "Phys. Rev. X",
    volume = "9",
    number = "4",
    pages = "041017",
    year = "2019"
}

@article{Caputa:2024sux,
    author = "Caputa, Pawel and Chen, Bowen and McDonald, Ross W. and Sim{\'o}n, Joan and Strittmatter, Benjamin",
    title = "{Spread complexity rate as proper momentum}",
    eprint = "2410.23334",
    archivePrefix = "arXiv",
    primaryClass = "hep-th",
    reportNumber = "YITP-24-137",
    doi = "10.1103/7zs8-9zpg",
    journal = "Phys. Rev. D",
    volume = "113",
    number = "4",
    pages = "L041901",
    year = "2026"
}

@article{Li:2025fqz,
    author = "Li, Zhehan and Tian, Jia",
    title = "{The holography of spread complexity. A story of observers}",
    eprint = "2506.13481",
    archivePrefix = "arXiv",
    primaryClass = "hep-th",
    doi = "10.1007/JHEP07(2026)187",
    journal = "JHEP",
    volume = "07",
    pages = "187",
    year = "2026"
}

@article{Caputa:2021sib,
    author = "Caputa, Pawel and Magan, Javier M. and Patramanis, Dimitrios",
    title = "{Geometry of Krylov complexity}",
    eprint = "2109.03824",
    archivePrefix = "arXiv",
    primaryClass = "hep-th",
    doi = "10.1103/PhysRevResearch.4.013041",
    journal = "Phys. Rev. Res.",
    volume = "4",
    number = "1",
    pages = "013041",
    year = "2022"
}

@article{Ryu:2006bv,
    author = "Ryu, Shinsei and Takayanagi, Tadashi",
    title = "{Holographic derivation of entanglement entropy from AdS/CFT}",
    eprint = "hep-th/0603001",
    archivePrefix = "arXiv",
    reportNumber = "NSF-KITP-06-11, NSF-KITP-06-11",
    doi = "10.1103/PhysRevLett.96.181602",
    journal = "Phys. Rev. Lett.",
    volume = "96",
    pages = "181602",
    year = "2006"
}

@article{Hubeny:2012wa,
    author = "Hubeny, Veronika E. and Rangamani, Mukund",
    title = "{Causal Holographic Information}",
    eprint = "1204.1698",
    archivePrefix = "arXiv",
    primaryClass = "hep-th",
    reportNumber = "DCPT-12-21",
    doi = "10.1007/JHEP06(2012)114",
    journal = "JHEP",
    volume = "06",
    pages = "114",
    year = "2012"
}

@article{Czech:2016xec,
    author = "Czech, Bartlomiej and Lamprou, Lampros and McCandlish, Samuel and Mosk, Benjamin and Sully, James",
    title = "{A Stereoscopic Look into the Bulk}",
    eprint = "1604.03110",
    archivePrefix = "arXiv",
    primaryClass = "hep-th",
    reportNumber = "SU-ITP-16-07",
    doi = "10.1007/JHEP07(2016)129",
    journal = "JHEP",
    volume = "07",
    pages = "129",
    year = "2016"
}

@article{Hamilton:2006az,
    author = "Hamilton, Alex and Kabat, Daniel N. and Lifschytz, Gilad and Lowe, David A.",
    title = "{Holographic representation of local bulk operators}",
    eprint = "hep-th/0606141",
    archivePrefix = "arXiv",
    reportNumber = "CU-TP-1149",
    doi = "10.1103/PhysRevD.74.066009",
    journal = "Phys. Rev. D",
    volume = "74",
    pages = "066009",
    year = "2006"
}

@article{Hubeny:2007xt,
    author = "Hubeny, Veronika E. and Rangamani, Mukund and Takayanagi, Tadashi",
    title = "{A Covariant holographic entanglement entropy proposal}",
    eprint = "0705.0016",
    archivePrefix = "arXiv",
    primaryClass = "hep-th",
    reportNumber = "DCPT-07-13, KUNS-2069",
    doi = "10.1088/1126-6708/2007/07/062",
    journal = "JHEP",
    volume = "07",
    pages = "062",
    year = "2007"
}

@article{Wall:2012uf,
    author = "Wall, Aron C.",
    title = "{Maximin Surfaces, and the Strong Subadditivity of the Covariant Holographic Entanglement Entropy}",
    eprint = "1211.3494",
    archivePrefix = "arXiv",
    primaryClass = "hep-th",
    doi = "10.1088/0264-9381/31/22/225007",
    journal = "Class. Quant. Grav.",
    volume = "31",
    number = "22",
    pages = "225007",
    year = "2014"
}

@article{Strominger:2001pn,
    author = "Strominger, Andrew",
    title = "{The dS / CFT correspondence}",
    eprint = "hep-th/0106113",
    archivePrefix = "arXiv",
    doi = "10.1088/1126-6708/2001/10/034",
    journal = "JHEP",
    volume = "10",
    pages = "034",
    year = "2001"
}

@article{Gibbons:1977mu,
    author = "Gibbons, G. W. and Hawking, S. W.",
    title = "{Cosmological Event Horizons, Thermodynamics, and Particle Creation}",
    doi = "10.1103/PhysRevD.15.2738",
    journal = "Phys. Rev. D",
    volume = "15",
    pages = "2738--2751",
    year = "1977"
}

@article{Li:2026pdh,
    author = "Li, Zhehan and Tian, Jia",
    title = "{Comments on holographic spread complexity}",
    eprint = "2607.18024",
    archivePrefix = "arXiv",
    primaryClass = "hep-th",
    month = "7",
    year = "2026"
}

@article{Fatemiabhari:2026eem,
    author = "Fatemiabhari, Ali",
    title = "{Spread Complexity for Local Operator Quenches with Conserved Momentum}",
    eprint = "2609.31867",
    archivePrefix = "arXiv",
    primaryClass = "hep-th",
    month = "9",
    year = "2026"
}

@article{Qian:2026xjq,
    author = "Qian, Zekun and Li, Zhehan and Tian, Jia",
    title = "{Holographic Spread Complexity of a Probe Particle with General Initial Data}",
    eprint = "2611.32427",
    archivePrefix = "arXiv",
    primaryClass = "hep-th",
    month = "11",
    year = "2026"
}

@article{Castro:2014tta,
    author = "Castro, Alejandra and Detournay, Stephane and Iqbal, Nabil and Perlmutter, Eric",
    title = "{Holographic entanglement entropy and gravitational anomalies}",
    eprint = "1405.2792",
    archivePrefix = "arXiv",
    primaryClass = "hep-th",
    doi = "10.1007/JHEP07(2014)114",
    journal = "JHEP",
    volume = "07",
    pages = "114",
    year = "2014"
}

\end{document}